\documentclass[a4paper,USenglish,cleveref,autoref,thm-restate,nolineno,authorcolumns]{socg-lipics-v2021}
\def\authorcolumnsMin{3}

\newcommand{\mpar}[1]{\vspace{0.5em}\noindent{\bfseries#1.}\quad}
\newcommand{\DualCube}{DualCube\xspace}
\newcommand{\M}{\mathcal{M}}
\newcommand{\V}{\mathcal{V}}
\newcommand{\K}{\mathcal{K}}
\newcommand{\OK}{\K^\bot}
\newcommand{\LS}{\mathcal{L}}
\newcommand{\Q}{Q}
\newcommand{\Reals}{\mathbb{R}}

\newcommand{\axes}{\{+X, -X, +Y, -Y, +Z, -Z\}}
\newcommand{\xyz}{\{X, Y, Z\}}
\newcommand{\labeling}{\lambda}
\usepackage{booktabs}
\usepackage{subcaption}
\usepackage{xspace}
\usepackage{float}
\usepackage{colortbl}
\usepackage{tabularx}
\usepackage{graphicx}
\usepackage{tikz}
\usetikzlibrary{shapes.geometric}
\usepackage{pgfplots}
\pgfplotsset{compat=1.18}
\newcommand{\cubeIcon}{
  \tikz[baseline=0pt, x=0.8ex, y=0.8ex, line width=0.07ex, line join=round, line cap=round]{%
    \draw (0,2) -- (0.866,1.5) -- (0.866,0.5) -- (0,0)
          -- (-0.866,0.5) -- (-0.866,1.5) -- cycle;
    \draw (-0.866,1.5) -- (0,1) -- (0.866,1.5);
    \draw (0,1) -- (0,0);
  }
}
\newcommand{\cylinderIcon}{
  \tikz[baseline=0pt, x=0.8ex, y=0.8ex, line width=0.07ex, line join=round, line cap=round]{%
    \draw (0,1.75) ellipse[x radius=0.7, y radius=0.25];
    \draw (-0.7,1.75) -- (-0.7,0.25)
          arc[start angle=180, 
          end angle=360, x radius=0.7, y radius=0.25]
          -- (0.7,1.75);
  }
}
\newcommand{\cube}{\cubeIcon}
\newcommand{\tube}{\cylinderIcon}

\hideLIPIcs  

\title{A Robust Pipeline for Polycube Segmentation\texorpdfstring{\\}{ } of Meshes with Arbitrary Genus}
\titlerunning{Pipeline for Polycube Segmentation}

\author{Bas Paardekooper}{Netherlands Aerospace Centre \and TU Eindhoven, The Netherlands}{bas.paardekooper@nlr.nl}{}{}
\author{Maxim Snoep}{TU Eindhoven, The Netherlands}{m.snoep@tue.nl}{}{}
\author{Bettina Speckmann}{TU Eindhoven, The Netherlands}{b.speckmann@tue.nl}{}{}
\author{Kevin Verbeek}{TU Eindhoven, The Netherlands}{k.a.b.verbeek@tue.nl}{}{}

\authorrunning{B. Paardekooper, M. Snoep, K. Verbeek, B. Speckmann}

\usepackage{etoolbox}
\makeatletter
\patchcmd{\endabstract}{\subjclassHeading}{\iffalse}{}{}
\patchcmd{\endabstract}{\@keywords\fi}{\@keywords\fi\fi}{}{}
\makeatother

\EventEditors{John Q. Open and Joan R. Access}
\EventNoEds{2}
\EventLongTitle{42nd Conference on Very Important Topics (CVIT 2016)}
\EventShortTitle{CVIT 2016}
\EventAcronym{CVIT}
\EventYear{2016}
\EventDate{December 24--27, 2016}
\EventLocation{Little Whinging, United Kingdom}
\EventLogo{}
\SeriesVolume{42}
\ArticleNo{23}

\begin{document}

\maketitle

\begin{figure}[H]
    \centering
    \hfill
    \includegraphics[width=0.24\textwidth]{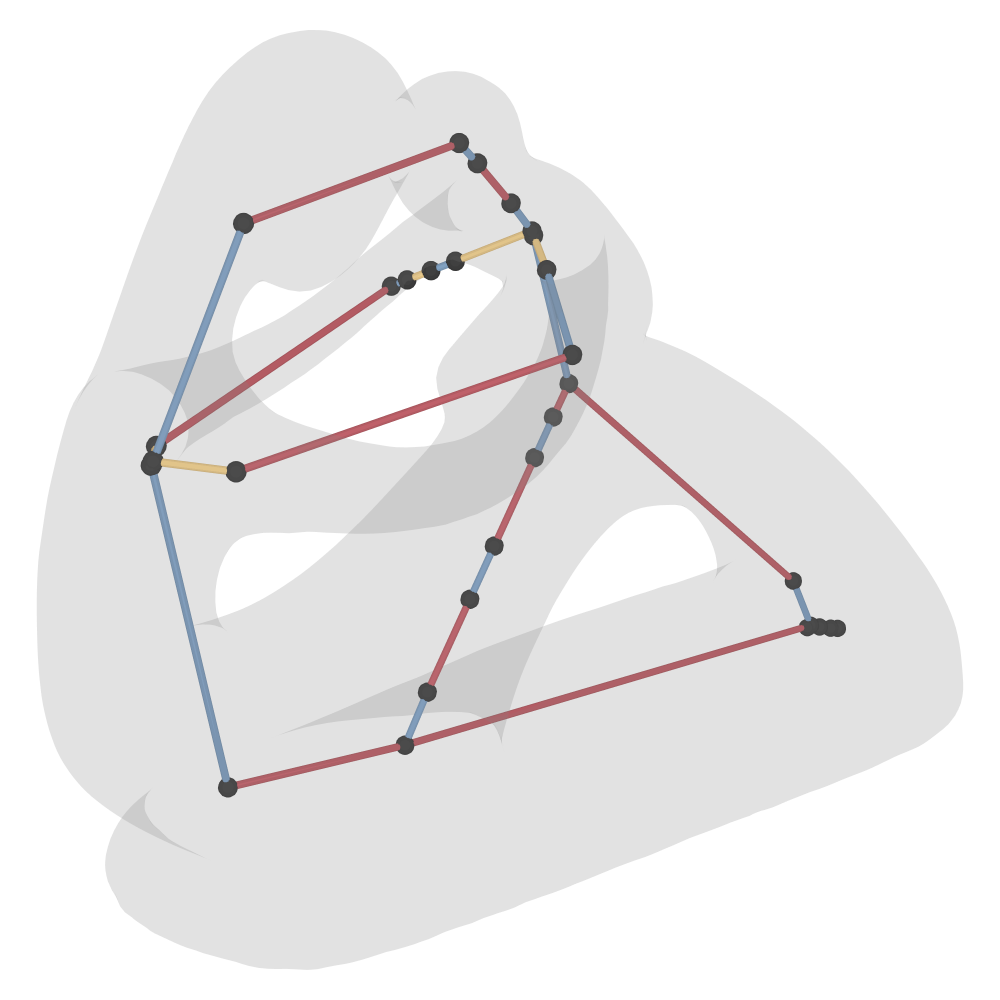}\hfill
    \includegraphics[width=0.24\textwidth]{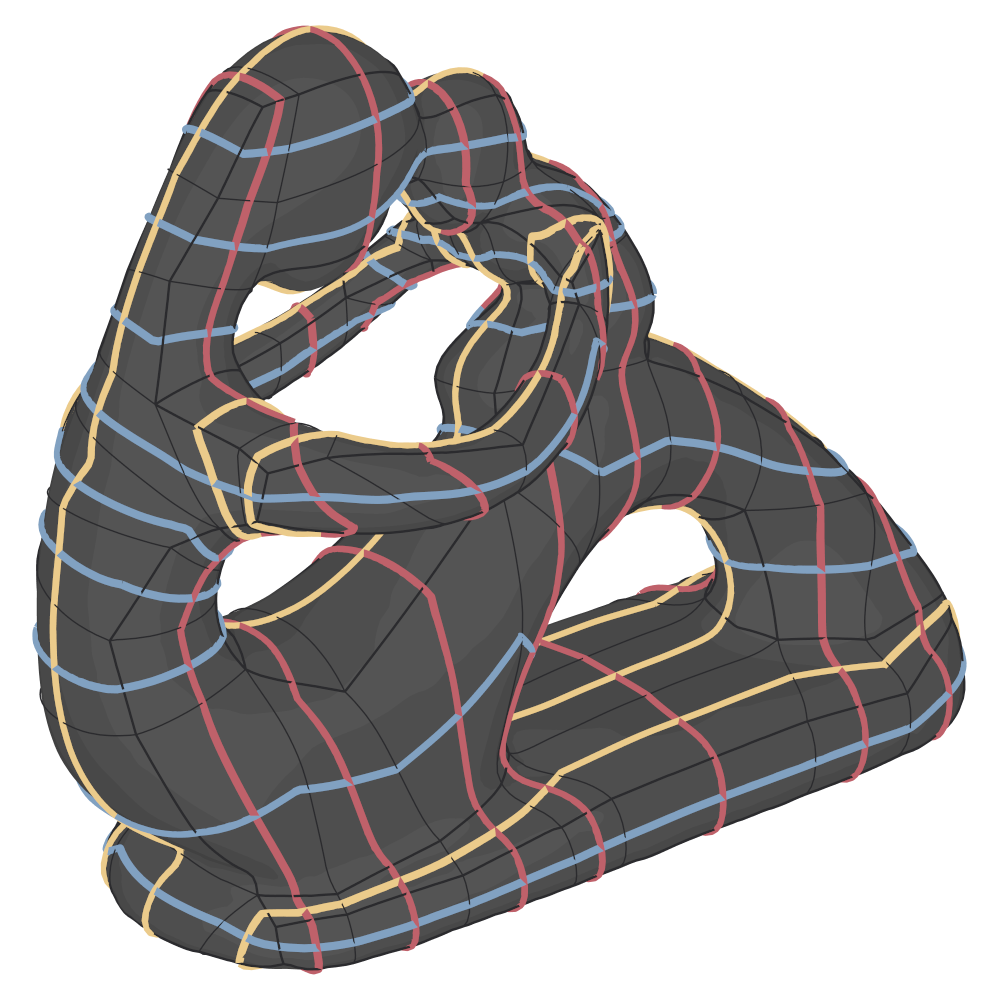}\hfill
    \includegraphics[width=0.24\textwidth]{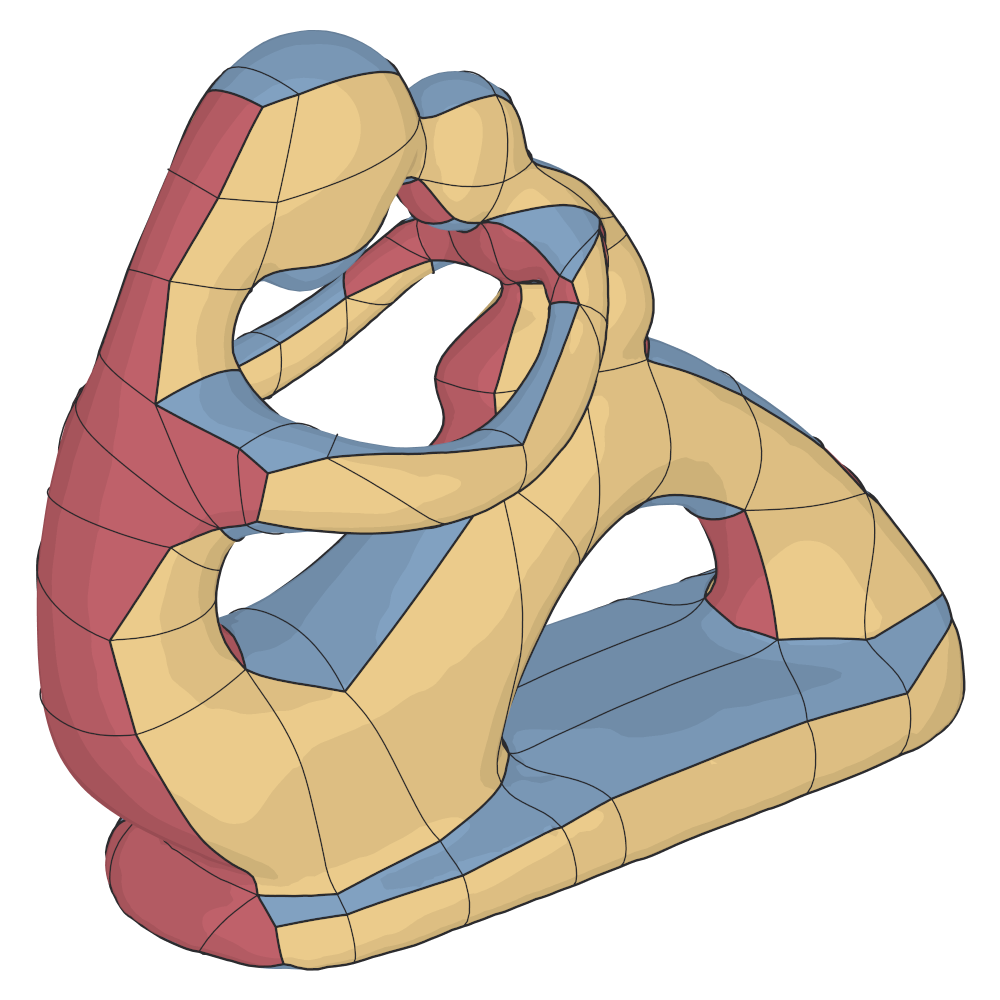}\hfill
    \includegraphics[width=0.24\textwidth]{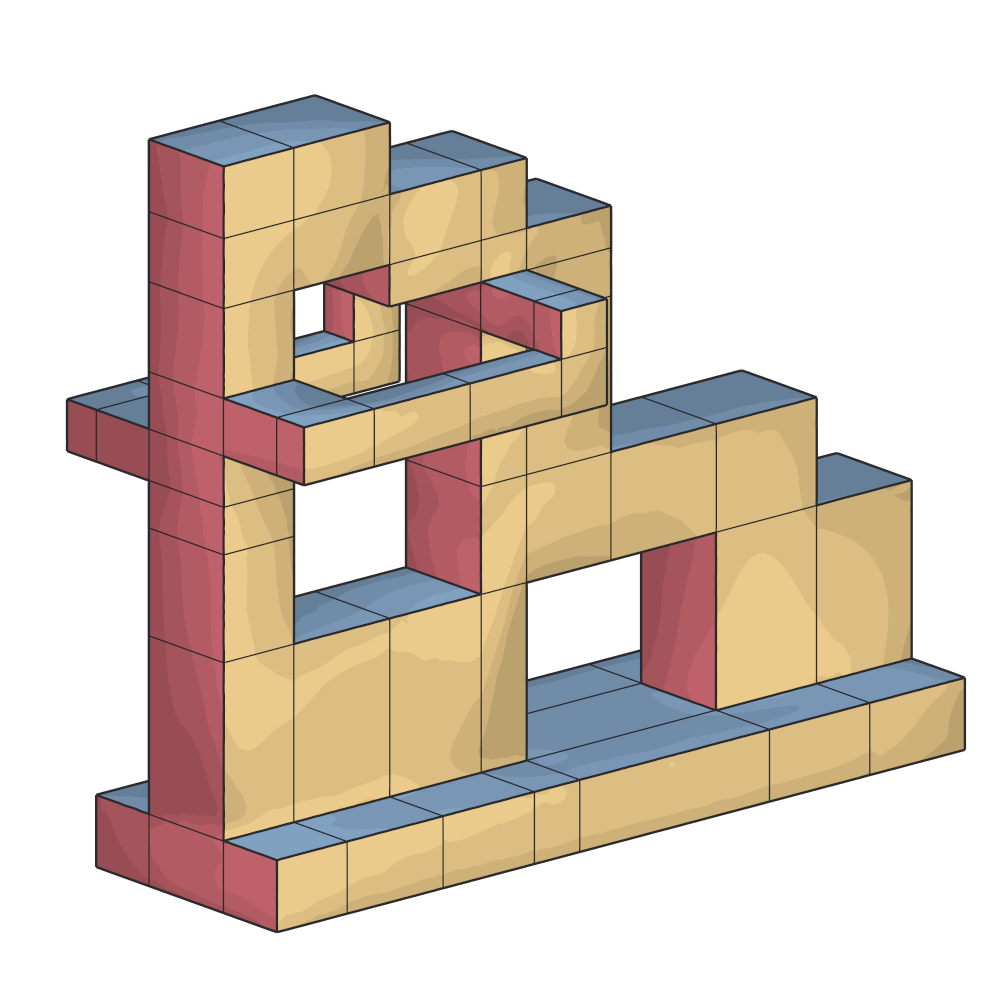}
    \hfill\hfill
    \caption{Our pipeline uses a skeleton of the input mesh to construct a valid polycube segmentation}
    \label{fig:cover}
\end{figure}

\begin{abstract}
A polycube is a closed quadrilateral mesh whose faces are axis-aligned rectangles. A polycube segmentation of a closed connected surface $\M$ (a mesh) is a partition of $\M$ into patches which are labeled with one of the six signed axis directions and map to the faces of a polycube. Polycube maps are used in applications such as texture mapping, hexahedral meshing, and multi-block grid generation. Until recently, polycube segmentations were constructed in a heuristic manner without validity guarantees. [Snoep, Speckmann, \& Verbeek, 2025] introduced the first complete combinatorial characterization of polycubes via their dual loop structure. Their algorithm \DualCube uses loop additions and removals to navigate the space of valid polycubes of a given genus. For genus zero, it is easy to construct a polycube segmentation that corresponds to a single cube as a valid initial solution; DualCube can then iteratively improve the resolution and quality of the polycube segmentation. For higher genus, constructing a valid initial solution was left as an open problem.

In this paper we present a pipeline that constructs valid polycube segmentations for meshes of arbitrary genus. At its core lies a skeleton of the mesh, which captures its topology. This skeleton acts as the conduit between the mesh and the polycube; it allows us to impose the global geometric constraints required of a valid polycube, while respecting local geometry. We experimentally compare our pipeline to the state-of-the-art and establish that we produce valid polycube segmentations for at least $20\%$ more meshes than the next method.
\end{abstract}

\section{Introduction}

Polycube segmentations are a common tool in geometry processing and computer graphics to solve problems involving a closed connected surface (a mesh); examples include texture mapping~\cite{tarini_polycube-maps_2004}, hexahedral meshing~\cite{pietroni_hex-mesh_2023}, and multi-block grid generation~\cite{snoep_multi-block_2026}.
A \emph{polycube segmentation} of a mesh $\M$ is a partition of $\M$ into patches which are labeled with one of the six signed axis directions. These patches must obey the geometric structure of a \emph{polycube}: a closed quadrilateral mesh whose faces are axis-aligned rectangles~\cite{tarini_polycube-maps_2004}. Specifically, for each polycube segmentation there must exist a polycube $Q$ such that each patch of the polycube segmentation maps one-to-one to a quadrilateral face of $Q$. It is generally much easier to compute texture maps or hexahedral meshes for polycubes than for general shapes; via a polycube map these solutions can be transferred to the input mesh. 

It is important to note that polycubes are a surface structure and do not describe a volume. Their faces can have arbitrary side lengths and they may self-intersect. Specifically, the polycubes in the meshing literature are not the three-dimensional analogue of the polyominoes~\cite{barequet_polyominoes_2017} or animals~\cite{orourke_computational_1988} studied in computational geometry, as these structures are the union of cubes which are joined together face-to-face. Furthermore, also in the meshing literature the term polycube is not unique; it may also refer to the net of an orthogonal polyhedron which has rectilinear, not necessarily quadrilateral, faces. There is currently no complete characterization of polycubes with rectilinear faces. 

Finding a valid, high-quality polycube segmentation of a mesh of arbitrary genus is a challenging problem and has been studied extensively. The quality of a polycube segmentation is determined by two conflicting objectives:  
the patches of the segmentation should be flat to ensure that the polycube map does not introduce too much distortion, and the size of the polycube segmentation should be small to support efficient computations.

Most existing methods employ heuristic approaches which frequently do not result in a valid polycube segmentation. The earliest algorithms decompose the input mesh along salient topological features and then attempt to assemble a polycube and the matching segmentation from the parts~\cite{he_divide-and-conquer_2009,lin_automatic_2008}. Later methods locally deform the input mesh towards an axis-aligned shape~\cite{fu_efficient_2016,gregson_all-hex_2011,huang_l1-based_2014}, guided by the surface normals~\cite{livesu_polycut_2013}. Recent methods~\cite{dumery_evocube_2022,mestrallet_validity-first_2025} use more sophisticated schemes to assign one of the six signed axis directions to each face of the mesh in a consistent manner, but can still not guarantee validity. Related methods first deform and then voxelize the input shape~\cite{yang_computing_2019,yu_optimizing_2014}. Voxelization can in principle guarantee a valid solution, however, depending on the feature resolution of the mesh, the number of voxels needed for a valid solution can be forbiddingly large. At the same time, low resolution voxelizations may violate the topology of the mesh. 

An assignment of axis labels to triangles induces a segmentation of the input surface. If this segmentation has rectilinear faces, then it is not known how to decide if it is a polycube segmentation. Eppstein and Mumford~\cite{eppstein_steinitz_2010} characterize those graphs which are the nets of simple orthogonal polyhedra. The meshing community has attempted to use this characterization to test if a surface segmentation is a polycube segmentation. However, it is neither necessary nor sufficient~\cite{mestrallet_limits_2023,snoep_polycubes_2025,sokolov_fixing_2015}. First, the characterization uses unlabeled graphs and does not incorporate the labels (face directions) of an existing segmentation; hence a graph (edges of the segmentation) might be identified as the net of a polyhedron, but not of a polyhedron with the specified face labels. Second, the characterization excludes vertices of degree $5$ and $6$ and is restricted to meshes of genus zero. Two later extensions~\cite{he_high-connectivity_2026,zhao_polycube_2019} relax the restrictions on genus and vertex degree, but also do not take the labels into account.

The situation is different for polycubes with quadrilateral faces, which are the polycubes we consider in this paper. Such quad meshes have a dual structure that consists of a collection of \emph{dual loops} that run in each of the three axis directions. The intersection patterns of these loops capture global properties and can be used to certify the validity of a polycube. For polycubes of genus zero, a characterization via dual loops was first proposed by Biedl and Gen\c{c}~\cite{biedl_when_2004,biedl_cauchys_2009}. Baumeister and Kobbelt~\cite{baumeister_how_2023} nearly 20 years later rediscovered essentially the same results. However, neither characterization is fully complete for polycubes. Snoep, Speckmann, and Verbeek~\cite{snoep_polycubes_2025} gave the first complete characterization of polycubes of arbitrary genus using dual loops. In the next section we review the necessary background from their work.

The same authors also presented \DualCube~\cite{snoep_robust_2025}, an algorithm that can navigate the space of valid polycubes of a given genus. \DualCube takes as input a valid polycube segmentation and iteratively improves upon its quality by adding and removing loops. For meshes of genus 0 it is straightforward to construct a polycube segmentation that corresponds to a single cube as a valid initial solution. The \DualCube paper experimentally shows that the final results after iterative improvement are highly competitive with the state-of-the-art; by design, \DualCube always returns a valid polycube segmentation. The paper also showcases results for polycubes of higher genus; the initial segmentations for these examples were constructed manually and automation was left as an open problem. 

\begin{figure}[t]
    \centering
    \begin{subfigure}[t]{0.19\textwidth}
        \centering
        {\small skeletonization}\\[4pt]
        \includegraphics[width=\linewidth]{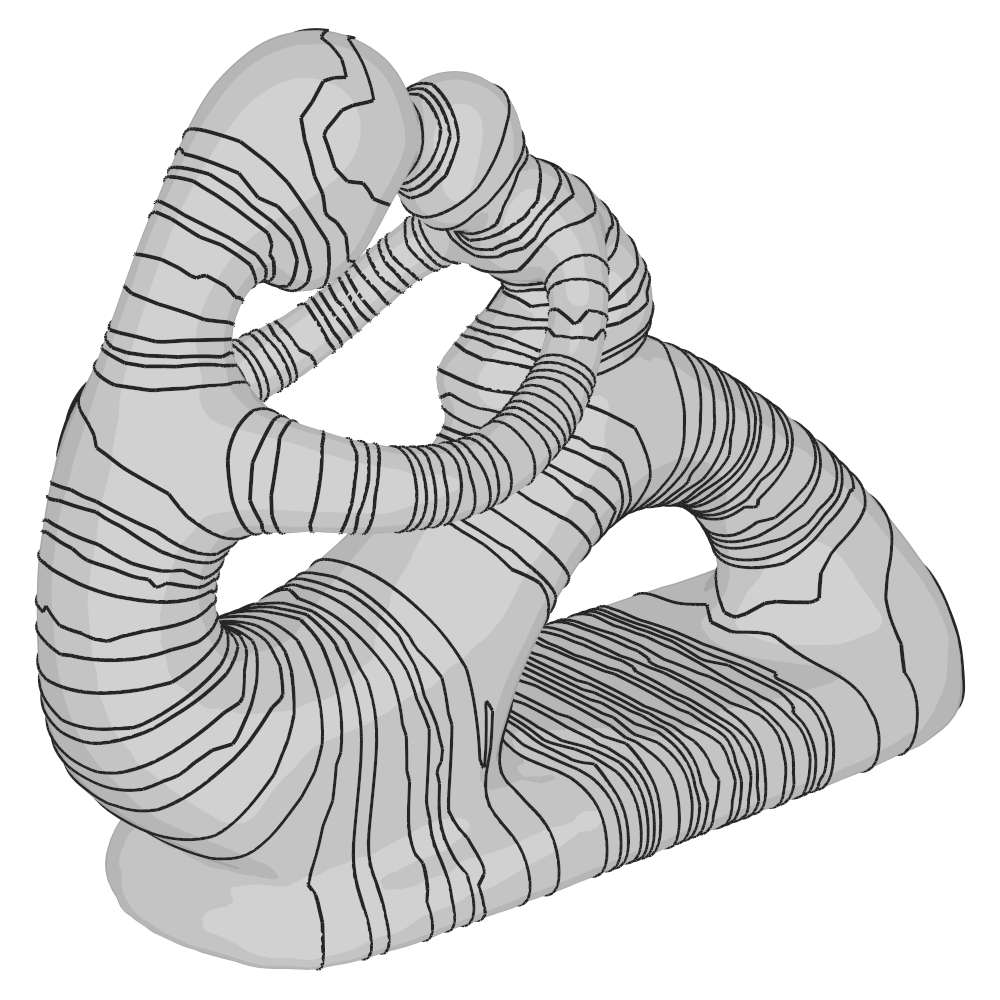}\\
        \includegraphics[width=\linewidth]{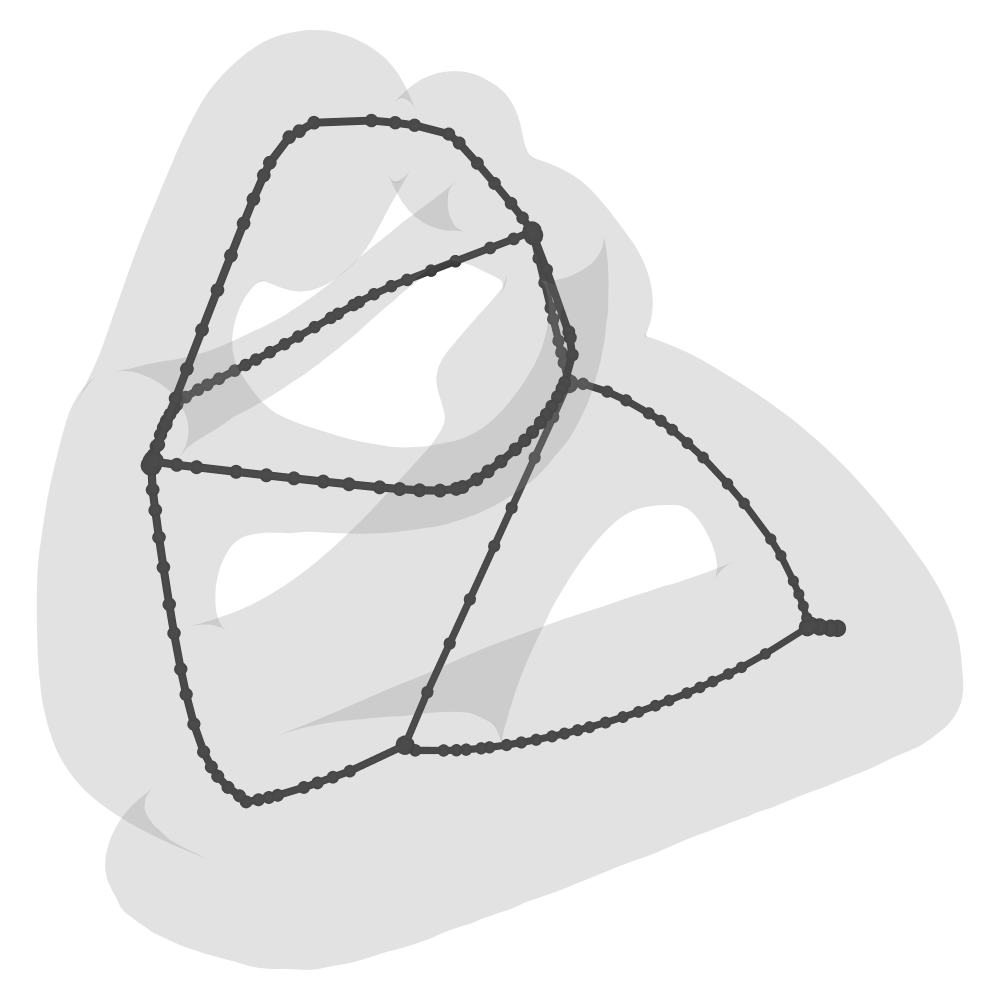}
    \end{subfigure}\hfill
    \begin{subfigure}[t]{0.19\textwidth}
        \centering
        {\small labeling}\\[4pt]
        \includegraphics[width=\linewidth]{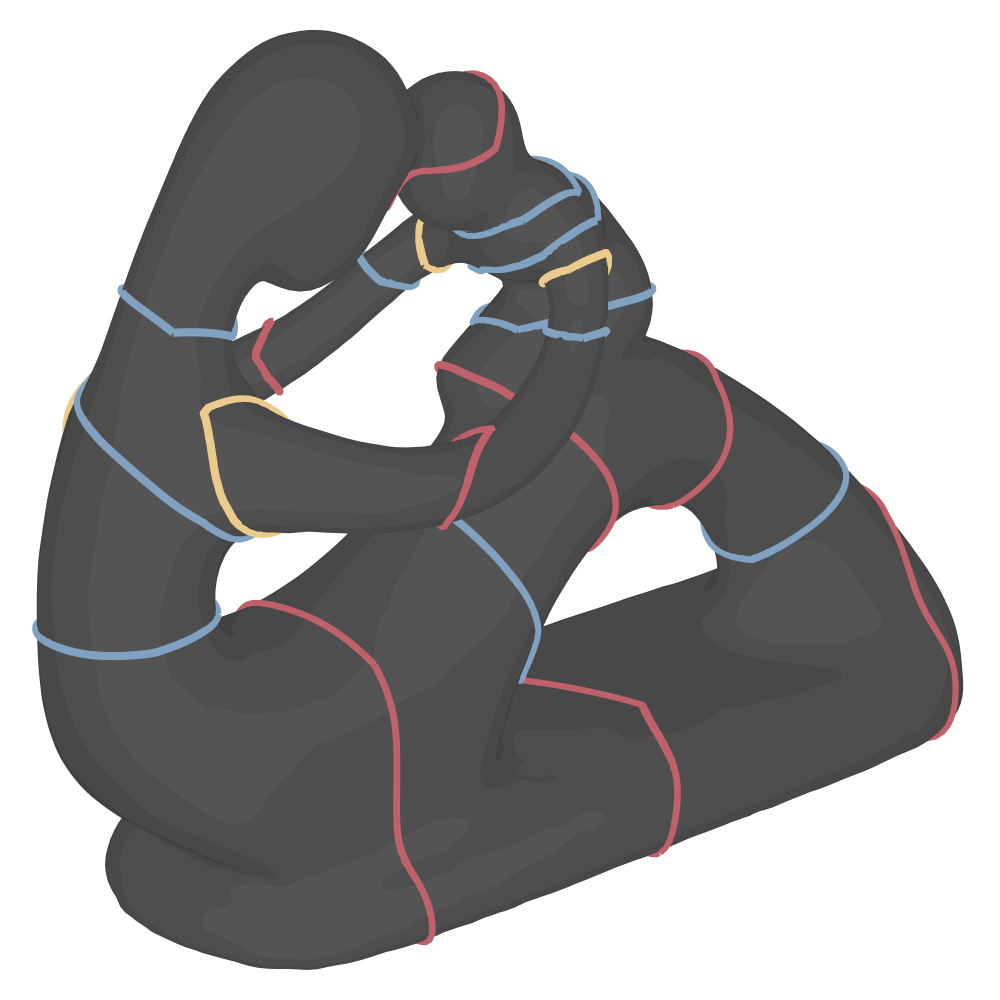}\\
        \includegraphics[width=\linewidth]{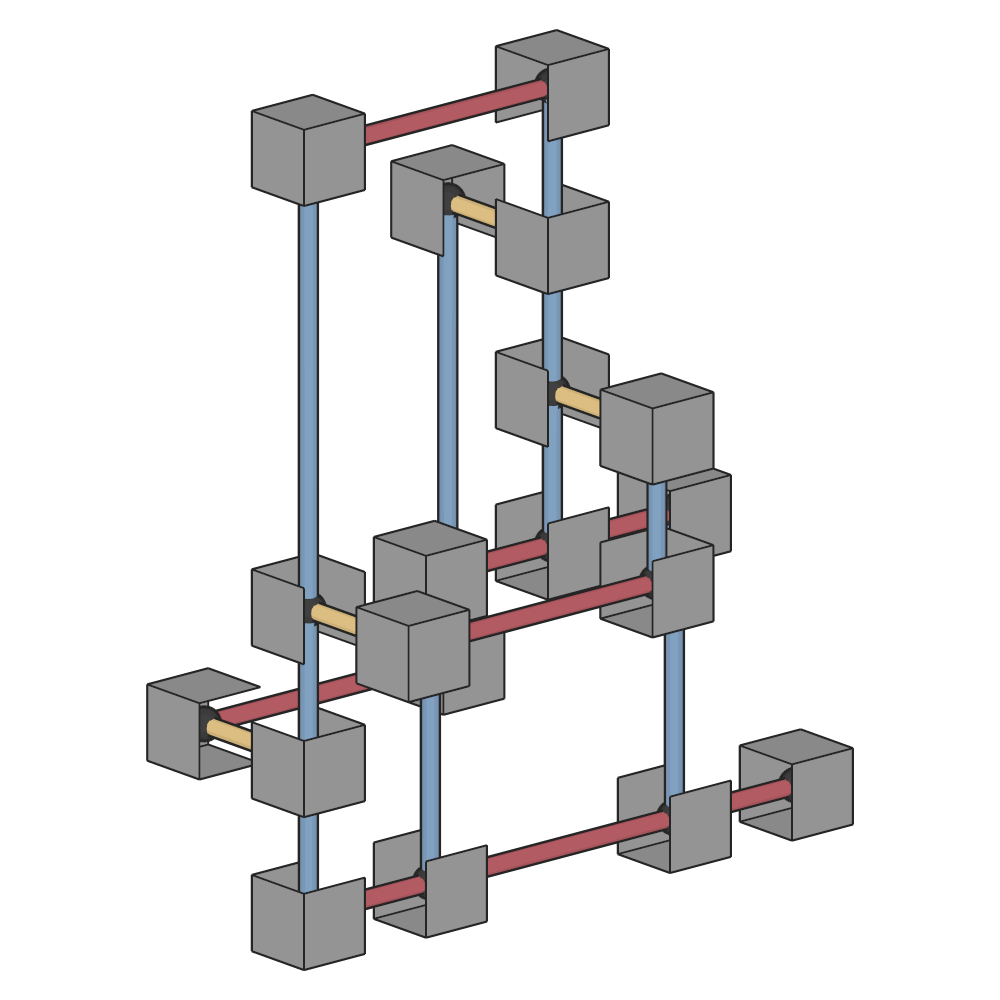}
    \end{subfigure}\hfill
    \begin{subfigure}[t]{0.19\textwidth}
        \centering
        {\small completion}\\[4pt]
        \includegraphics[width=\linewidth]{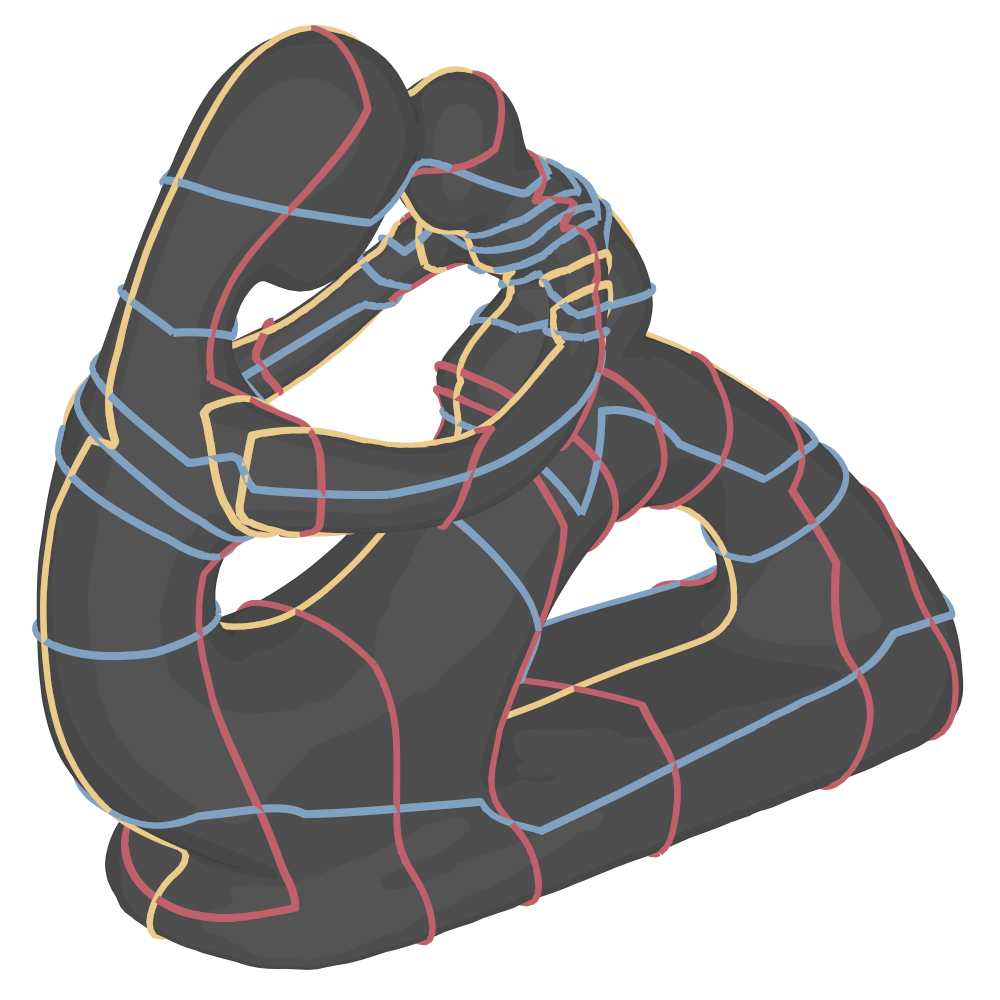}\\
        \includegraphics[width=\linewidth]{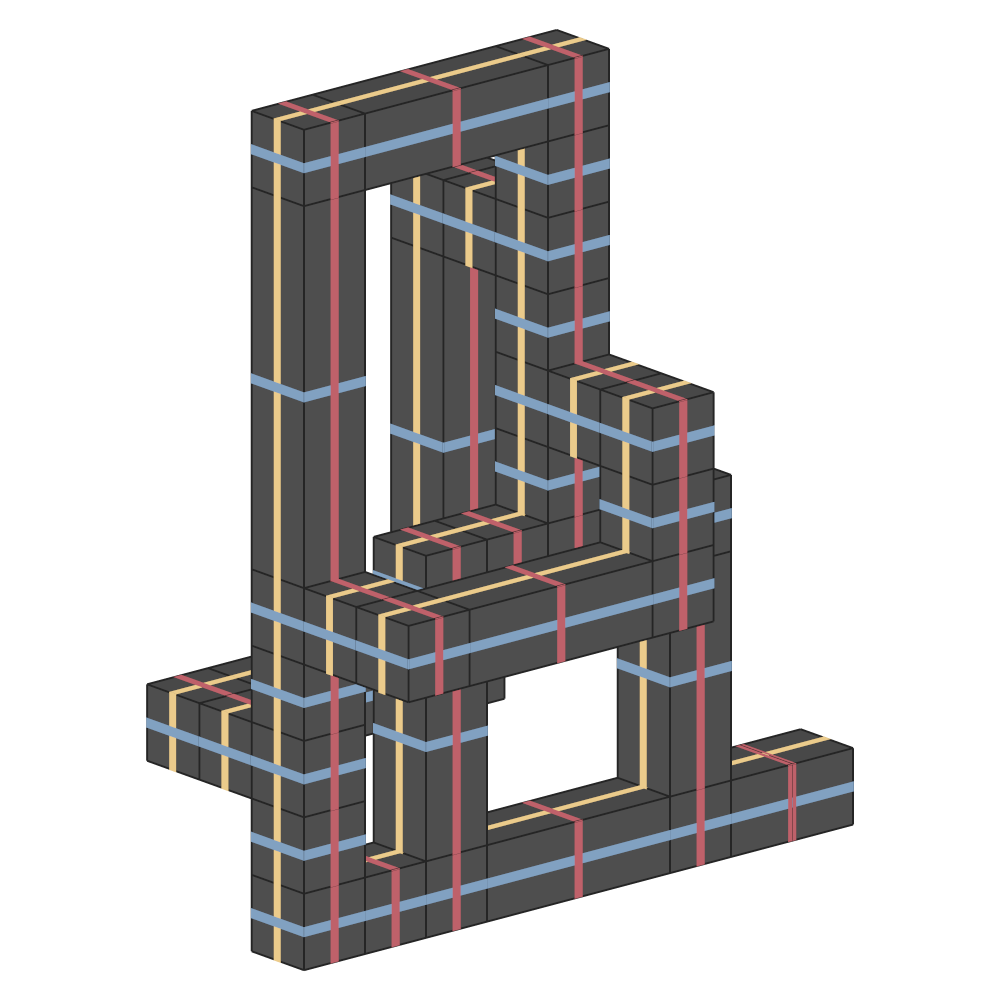}
    \end{subfigure}\hfill
    \begin{subfigure}[t]{0.19\textwidth}
        \centering
        {\small primalization}\\[4pt]
        \includegraphics[width=\linewidth]{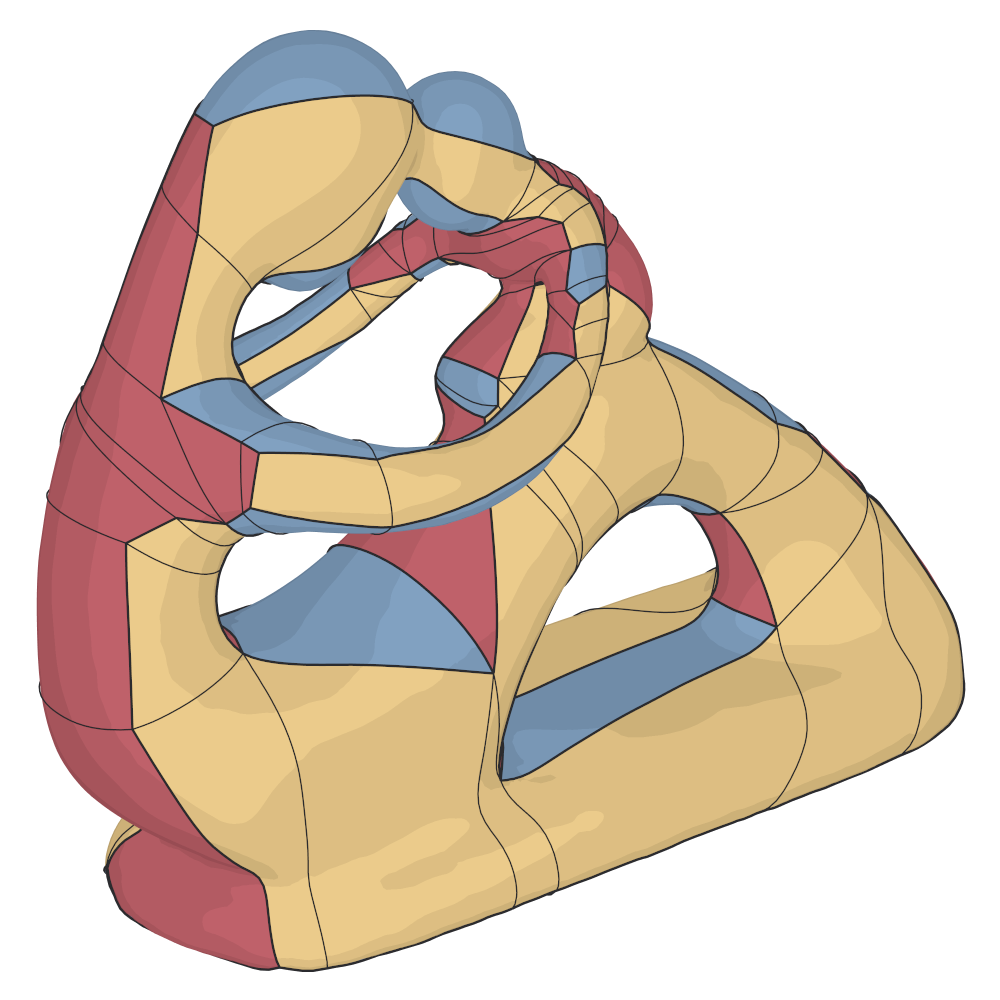}\\
        \includegraphics[width=\linewidth]{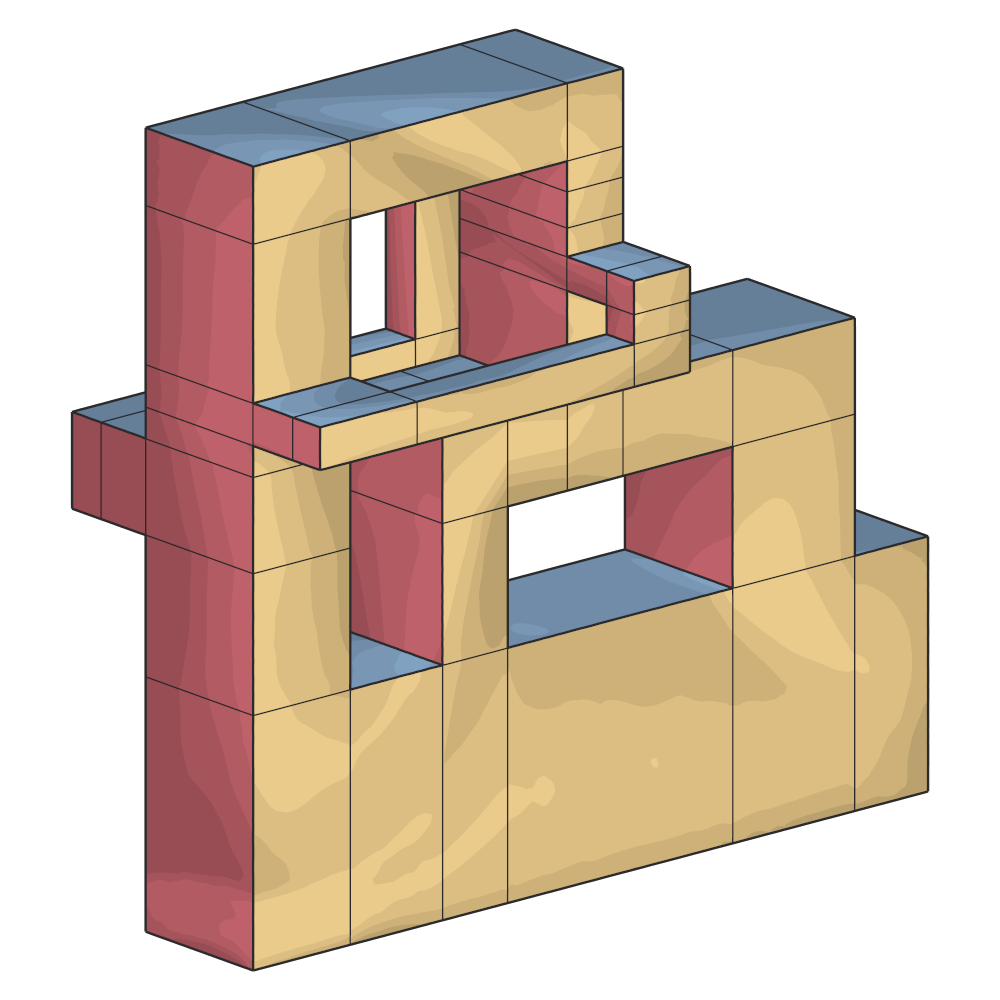}
    \end{subfigure}\hfill
    \begin{subfigure}[t]{0.19\textwidth}
        \centering
        {\small post-processing}\\[4pt]
        \includegraphics[width=\linewidth]{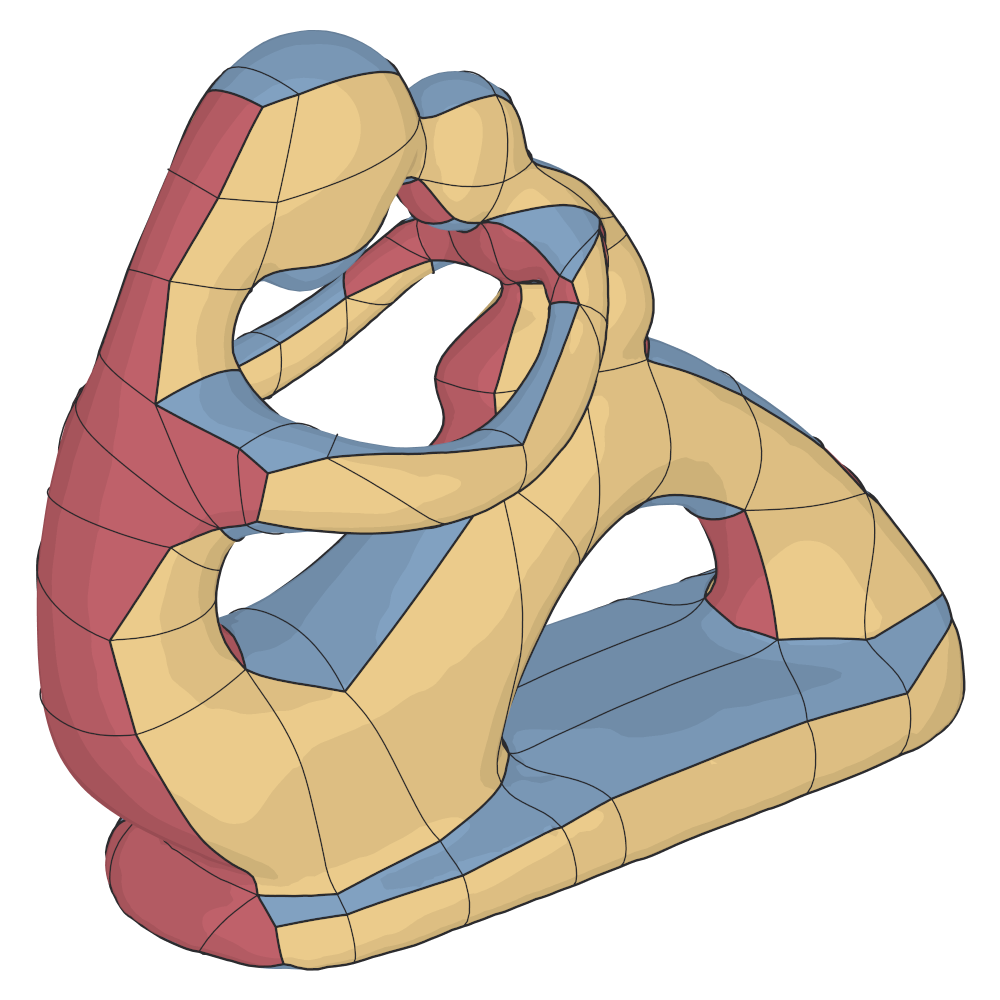}\\
        \includegraphics[width=\linewidth]{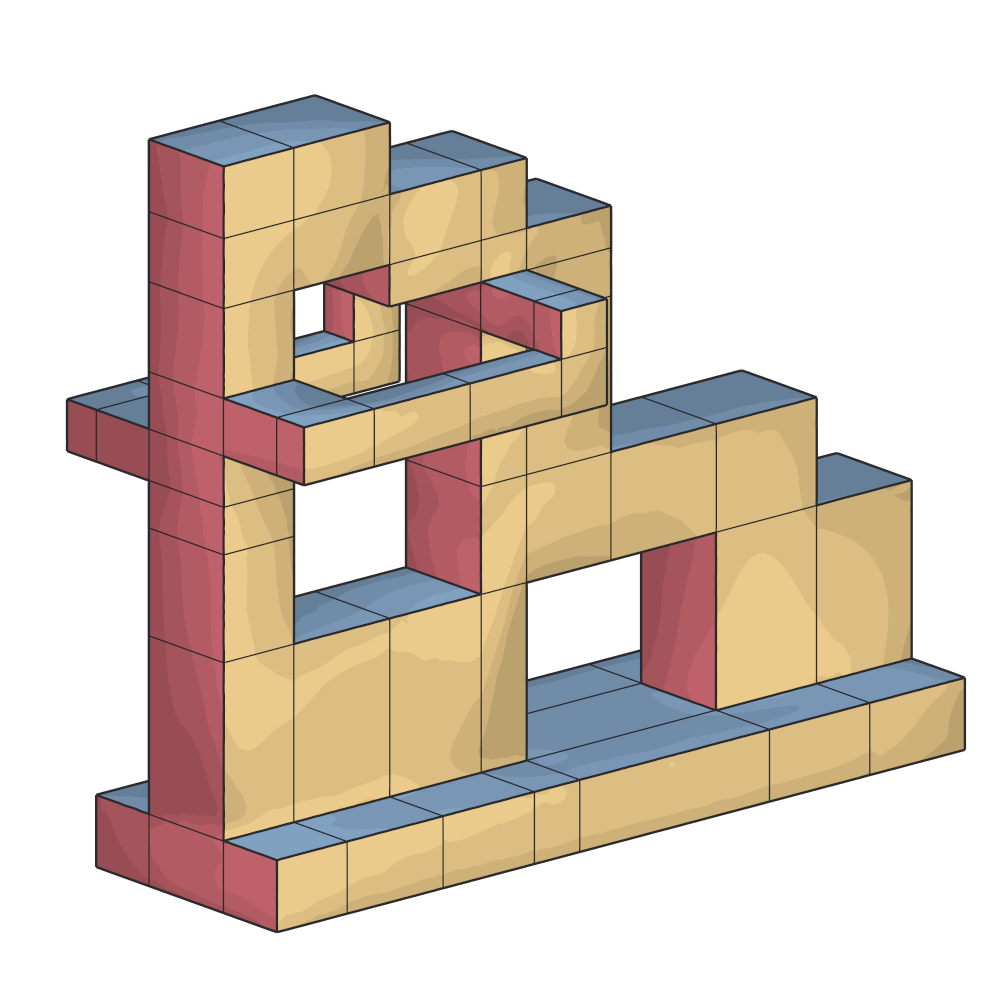}
    \end{subfigure}
    \caption{Our pipeline for polycube segmentations of shapes with arbitrary genus}
    \label{fig:pipeline-overview}
\end{figure}

It is easy to construct a polycube of genus $g$: simply attach $g$ copies of a torus to each other. It is also theoretically possible to map the corresponding loops to a mesh of genus $g$. However, it is unclear how to efficiently compute a mapping that respects the geometry of the mesh and has low distortion. In this paper we present a pipeline which is built upon a different approach, namely a skeleton of the mesh. A skeleton captures the topology of the mesh together with a coarse summary of its geometry; it can act as a conduit between mesh and polycube and allows us to impose the global geometric constraints required of a valid polycube, while respecting local geometry.

\mpar{Organization and results}
Our main contribution is a pipeline that is guaranteed to compute a valid polycube segmentation of a given input mesh $\M$ of arbitrary genus. This pipeline has the following steps (see Figure~\ref{fig:pipeline-overview}):

\begin{description}
    \item[Skeletonization (Section~\ref{sec:skeletonization})] We compute a skeleton loop structure $\K$ on $\M$: pairwise disjoint volume-contractible loops, that cut $\M$ into planar surfaces.
    \item[Labeling (Section~\ref{sec:labeling})] We refine $\K$ and assign an axis label and an orientation to every edge of its skeleton $S$ such that the labeling is valid. This turns the skeleton loop structure $\K$ into an \emph{orthogonal skeleton loop structure} $\OK$.
    \item[Completion (Section~\ref{sec:completion})] We construct a polycube $\Q$ that is compatible with $\OK$. We then extend $\OK$ to a polycube loop structure $\LS$ by routing the remaining loops of $\Q$ on $\M$. 
\end{description}

\noindent
The polycube loop structures computed by our pipeline can be primalized into a polycube segmentation using \DualCube (\href{https://github.com/tue-alga/DualCube}{github.com/tue-alga/DualCube}). 
We implemented our pipeline and experimentally compare it against the state-of-the-art in Section~\ref{sec:results}. Our experiments show that our pipeline computes valid polycube segmentations for significantly more meshes than existing methods.
We close with a discussion and future work in Section~\ref{sec:conclusion}. 
Omitted proofs can be found in the appendix.

\section{Preliminaries}
\label{sec:preliminaries}
Our input consists of a closed, connected $2$-dimensional surface of genus~$g$ embedded in $\mathbb{R}^3$, represented by a $2$-manifold triangle mesh $\M$. That is, $\M$ is a simplicial complex in $\mathbb{R}^3$ consisting of vertices, edges, and triangles, where every edge is incident to exactly two triangles. Since $\M$ is embedded in $\mathbb{R}^3$, it is orientable and it bounds a compact volume $\V$ such that $\M = \partial \V$. We assume that $\V$ is a \emph{handlebody} of genus~$g$, that is, the boundary connected sum of a ball and $g$ solid tori. 

\begin{figure}[b]
    \centering
    \includegraphics[width=0.24\textwidth]{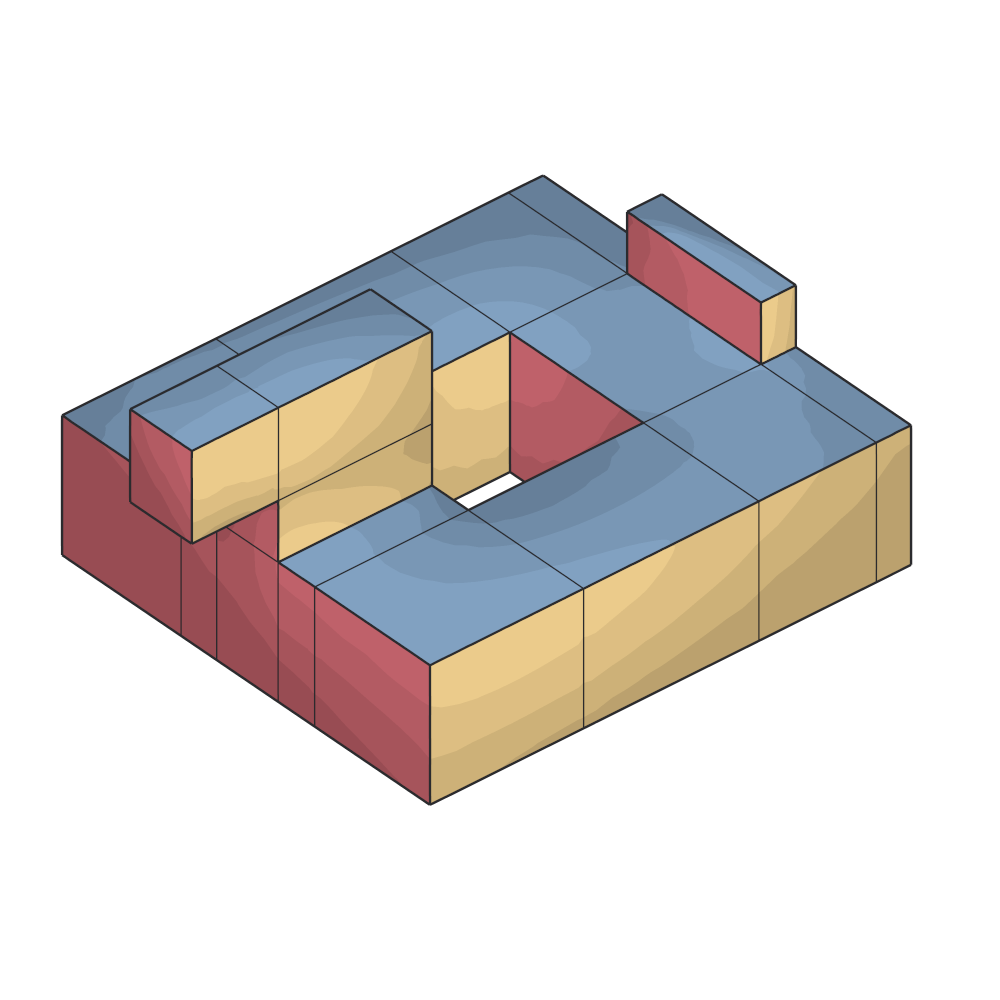}
    \includegraphics[width=0.24\textwidth]{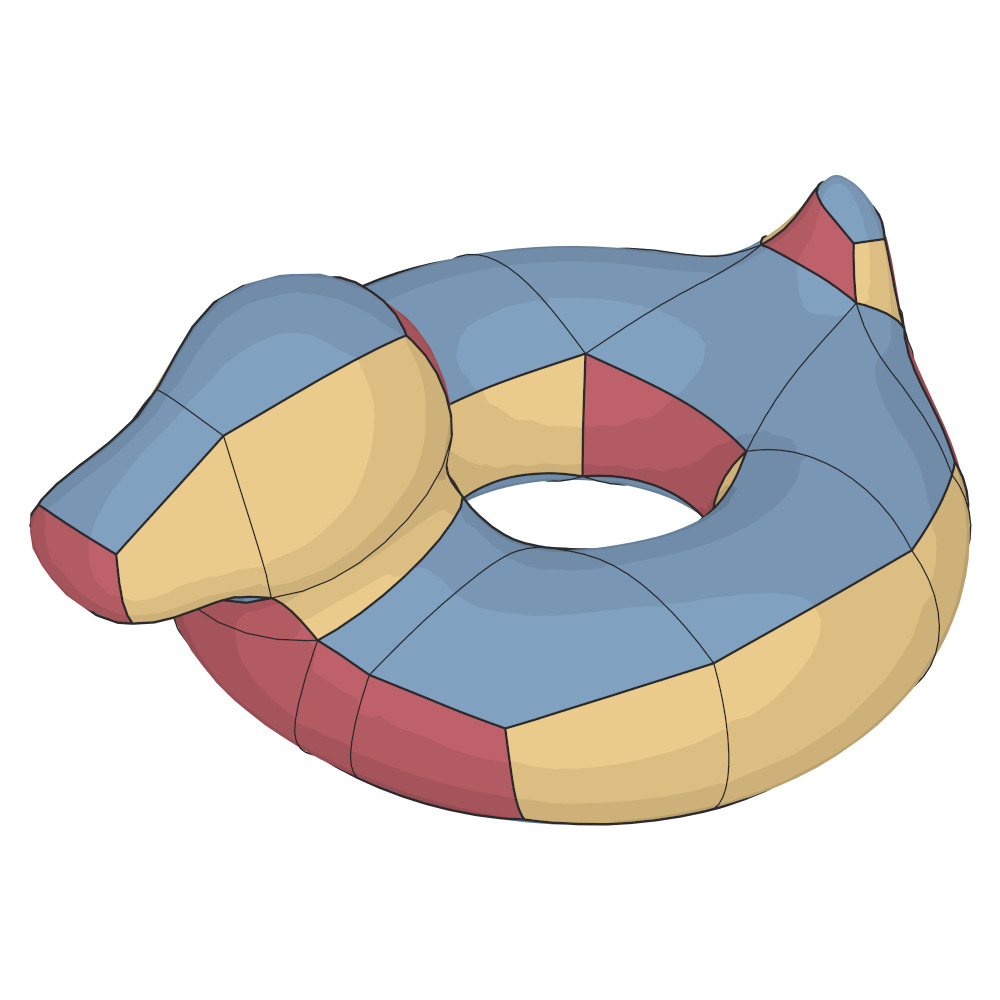}
    \includegraphics[width=0.24\textwidth]{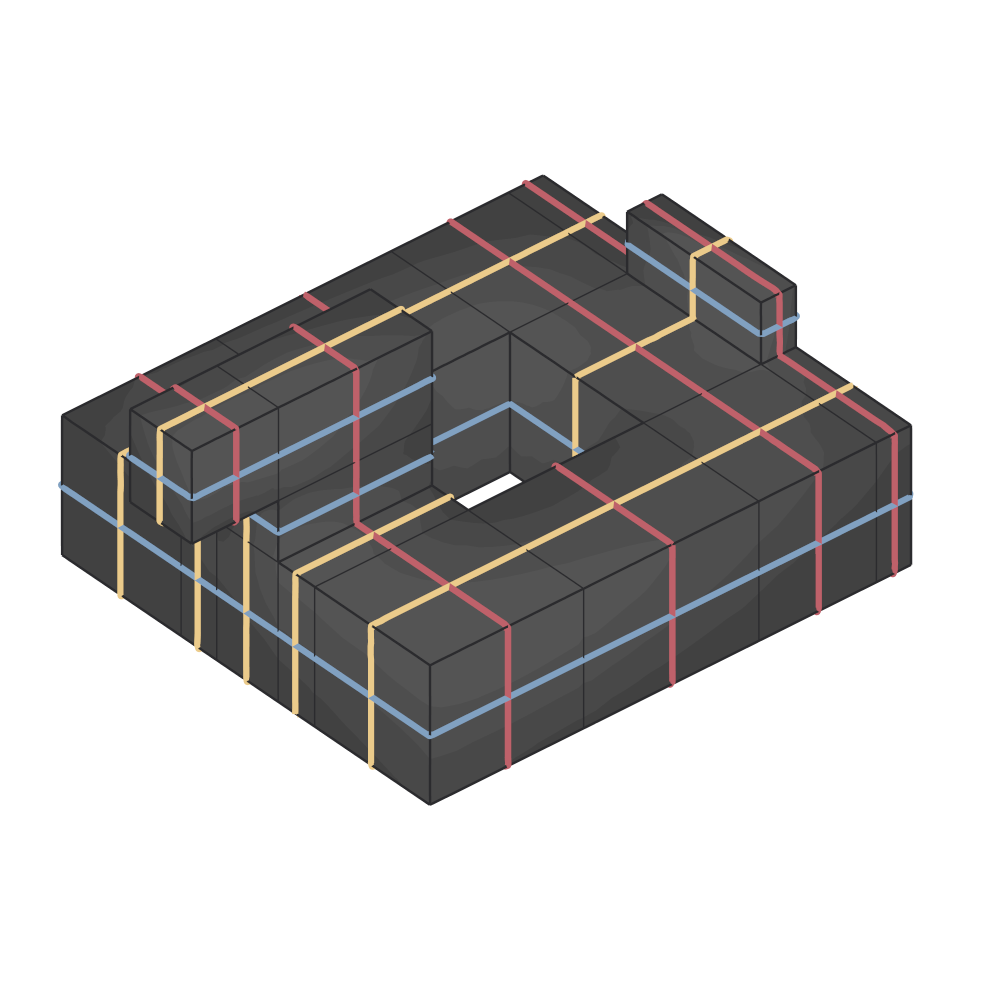}
    \includegraphics[width=0.24\textwidth]{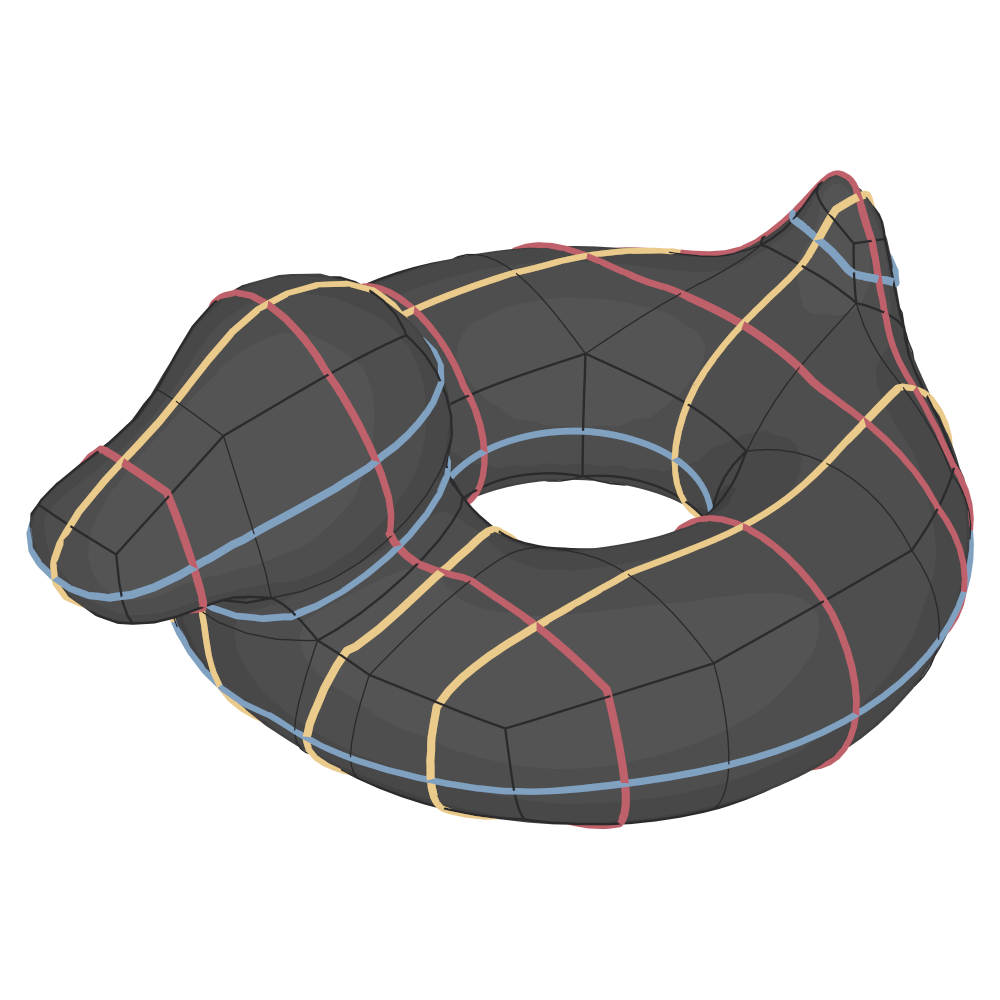}
    \caption{A polycube $Q$, its polycube segmentation on $\M$, and the corresponding dual loop structure~$\LS$, drawn on $Q$ and on $\M$}
    \label{fig:polycube-loops-example}
\end{figure}

A \emph{polycube} $\Q$ is a polyhedron with axis-aligned rectangular faces. We represent a polycube as a closed 2-manifold \emph{quad mesh}: a 2-dimensional cubical cell complex consisting of vertices, edges, and quadrilateral faces (or \emph{quads} for short), where every edge bounds exactly $2$ quads. Specifically, we follow the definitions of Snoep, Speckmann, and Verbeek~\cite{snoep_polycubes_2025}:

\begin{definition}[\cite{snoep_polycubes_2025}]\label{def:polycube}
    A \emph{polycube} $\Q$ is a closed, connected, orientable quad mesh such that
    \begin{enumerate}
        \item each vertex $v$ has a position $p(v) \in \mathbb{Z}^3$,
        \item each vertex has degree at least $3$,
        \item the positions of adjacent vertices differ in exactly one coordinate, and
        \item edges incident to the same vertex cannot overlap.
    \end{enumerate}
\end{definition}

Observe that this definition technically allows non-manifold vertices in a polycube. However, further statements in~\cite{snoep_polycubes_2025} suggest that this is not intended. In this paper, we explicitly assume that all considered meshes have only manifold vertices and edges. 

The positions $p(v)$ extend to a piecewise linear (continuous) map $p$ from the underlying quad mesh (as an abstract cell complex) to $\Reals^3$. The map $p$ is not necessarily injective, and thus the polycube $\Q$ can globally self-intersect when mapped to $\Reals^3$. However, the local conditions ensure that $p$ is an immersion. A \emph{polycube map} $f$ is a homeomorphism between a polycube $\Q$ of genus $g$ and a closed 2-dimensional surface $\M$ of the same genus. Here, $\Q$ should be interpreted as the underlying quad mesh instead of its immersion in $\Reals^3$. The edges of $\Q$ mapped onto $\M$ via $f$ define a segmentation of $\M$ into patches, where each patch corresponds to a face of $\Q$ (see Figure~\ref{fig:polycube-loops-example}). This segmentation is called the \emph{polycube segmentation} of $f$ onto $\M$. Given an arbitrary segmentation of $\M$ into patches, where each patch is labeled with a signed axis direction $\axes$, we say that this segmentation is a \emph{valid polycube segmentation} if there exists a polycube $\Q$ and polycube map $f$ between $\Q$ and $\M$, such that the polycube segmentation of $f$ onto $\M$ agrees with the given segmentation, and that the label of each patch in $\M$ matches the normal of the corresponding face in $\Q$.

We refer to a simple closed curve on $\M$ as a \emph{loop}, which is not restricted to follow the edges of $\M$, but can pass through the inside of its triangles. A \emph{loop structure} $\LS$ on $\M$ is an arrangement of loops on $\M$. We refer to a part of a loop between two consecutive loop intersections as a \emph{loop segment}, and to a face in $\LS$ as a \emph{loop region}. 

In the context of polycubes, we can label loops in a loop structure $\LS$ with one of the principal axes $\xyz$, resulting in $X$-, $Y$-, and $Z$-loops. The purpose of such a labeled loop structure is to establish a correspondence between the underlying surface $\M$ and a polycube $\Q$. An $X$-loop should be interpreted as a loop that has a fixed $x$-coordinate in the corresponding polycube $\Q$ (see Figure~\ref{fig:polycube-loops-example}). Additionally, we can orient the loops, so that each loop has a clearly defined positive and negative side, which indicates in which direction the respective coordinate increases. Thus, each loop segment has a well-defined \emph{side label} ($+$ or $-$) inside each incident loop region. We call the resulting loop structure with axis and side labels an \emph{orthogonal loop structure}. If we cut $\M$ along the $X$-loops of an orthogonal loop structure $\LS$, then we refer to the resulting connected pieces as the \emph{$X$-zones}. The \emph{$X$-level graph} consists of a node for each $X$-zone and a directed edge for each $X$-loop between the nodes corresponding to the $X$-zones bounded by this loop, where the direction is determined by the side labels (from $-$ to $+$). The $Y$- and $Z$-level graphs are defined analogously.

\begin{definition}[\cite{snoep_polycubes_2025}]
    An orthogonal loop structure $\LS$ is a \emph{polycube loop structure} if:
    \begin{enumerate}
        \item No three loops intersect at a single point.
        \item Each loop region is bounded by at least three loop segments.
        \item Within each loop region boundary, no two loop segments have the same axis \emph{and} side label.
        \item Each loop region has the topology of a disk.
        \item The level graphs are acyclic.
    \end{enumerate}
\end{definition}

\noindent
The authors of \cite{snoep_polycubes_2025} prove that a polycube loop structure on a surface $\M$ always corresponds to a class of order-equivalent polycubes, and that one can easily construct a valid polycube segmentation of $\M$ given a polycube loop structure on $\M$.

\section{Skeleton loop structures}
\label{sec:skeletons}

The core concept of our pipeline is a skeleton loop structure. The aim of this loop structure is to partition $\M$ into connected surfaces of genus $0$, with boundaries. We call such a surface a \emph{planar surface}. Recall that $\M$ has genus $g$ and bounds a handlebody $\V$ in $\Reals^3$. A loop $\ell$ on $\M$ is \emph{volume-contractible} if it bounds a disk in $\V$.

\begin{definition}
    A \emph{skeleton loop structure} on $\M=\partial \V$ is a loop structure $\K$ of pairwise disjoint loops, called \emph{skeleton loops}, such that every skeleton loop is volume-contractible in $\V$ and every loop region is a planar surface.
\end{definition}

\begin{figure}[b]
    \centering
    \begin{subfigure}[b]{0.22\textwidth}
        \includegraphics[width=\linewidth]{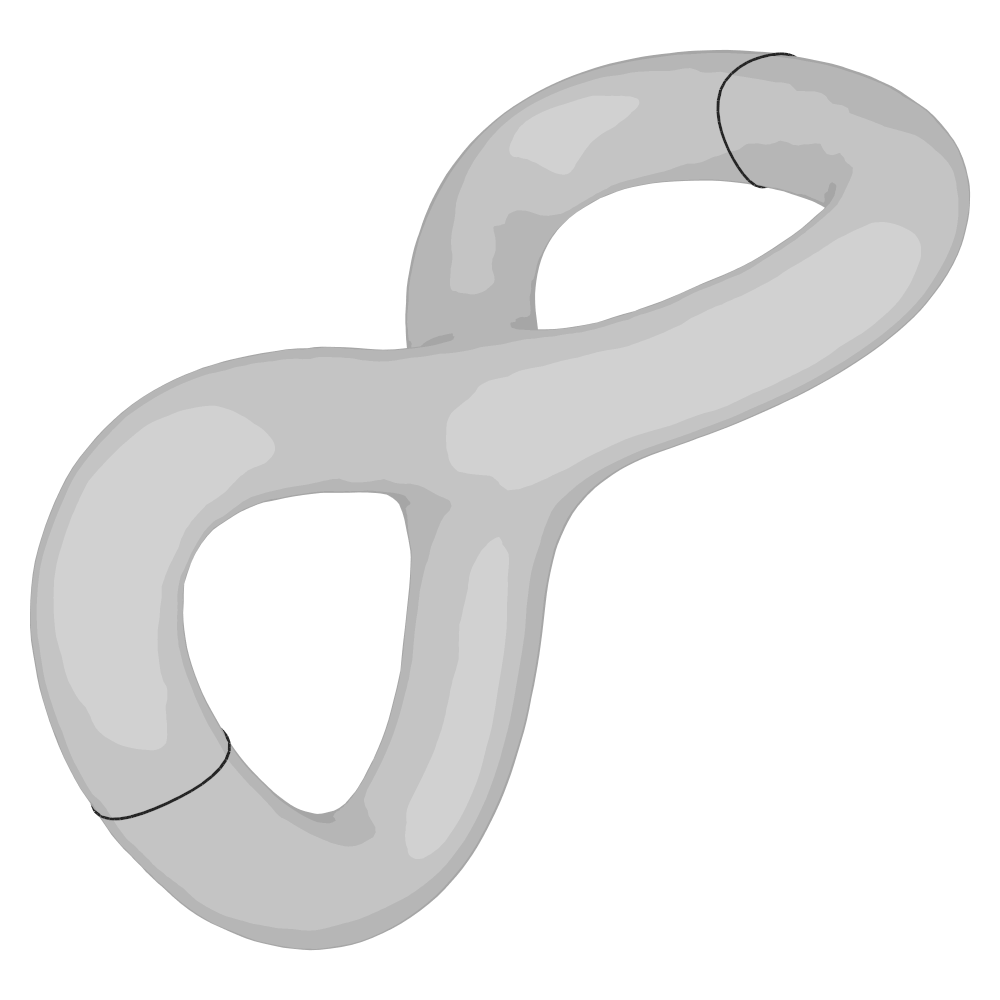}
    \end{subfigure}
    \begin{subfigure}[b]{0.22\textwidth}
        \includegraphics[width=\linewidth]{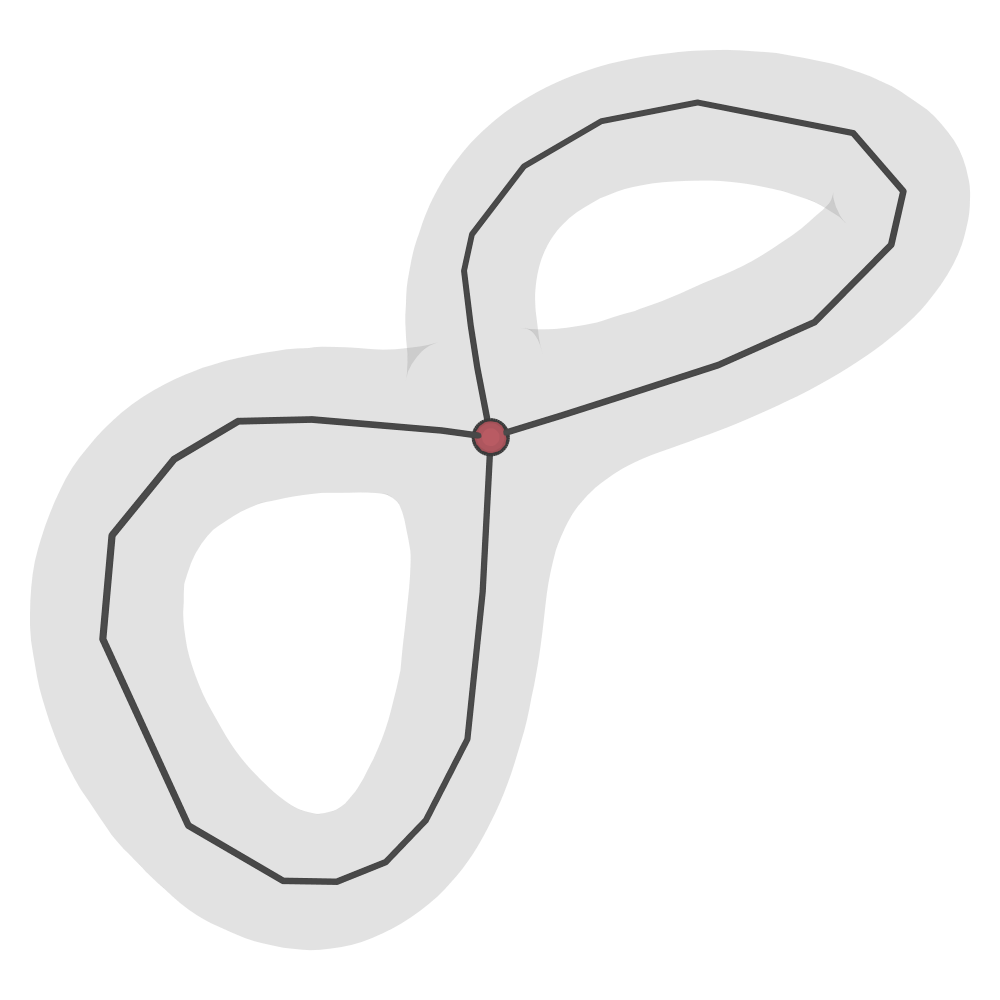}
    \end{subfigure}
    \hfill
    \begin{subfigure}[b]{0.22\textwidth}
        \includegraphics[width=\linewidth]{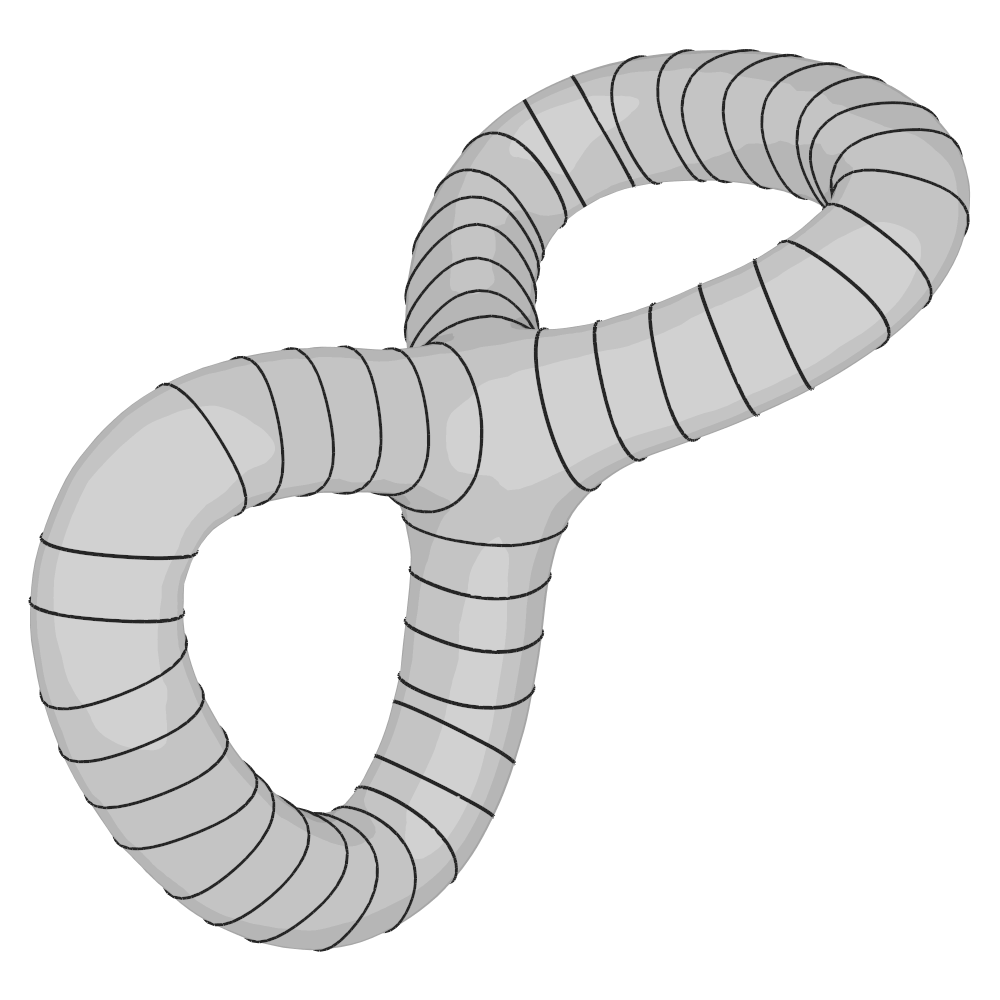}
    \end{subfigure}
    \begin{subfigure}[b]{0.22\textwidth}
        \includegraphics[width=\linewidth]{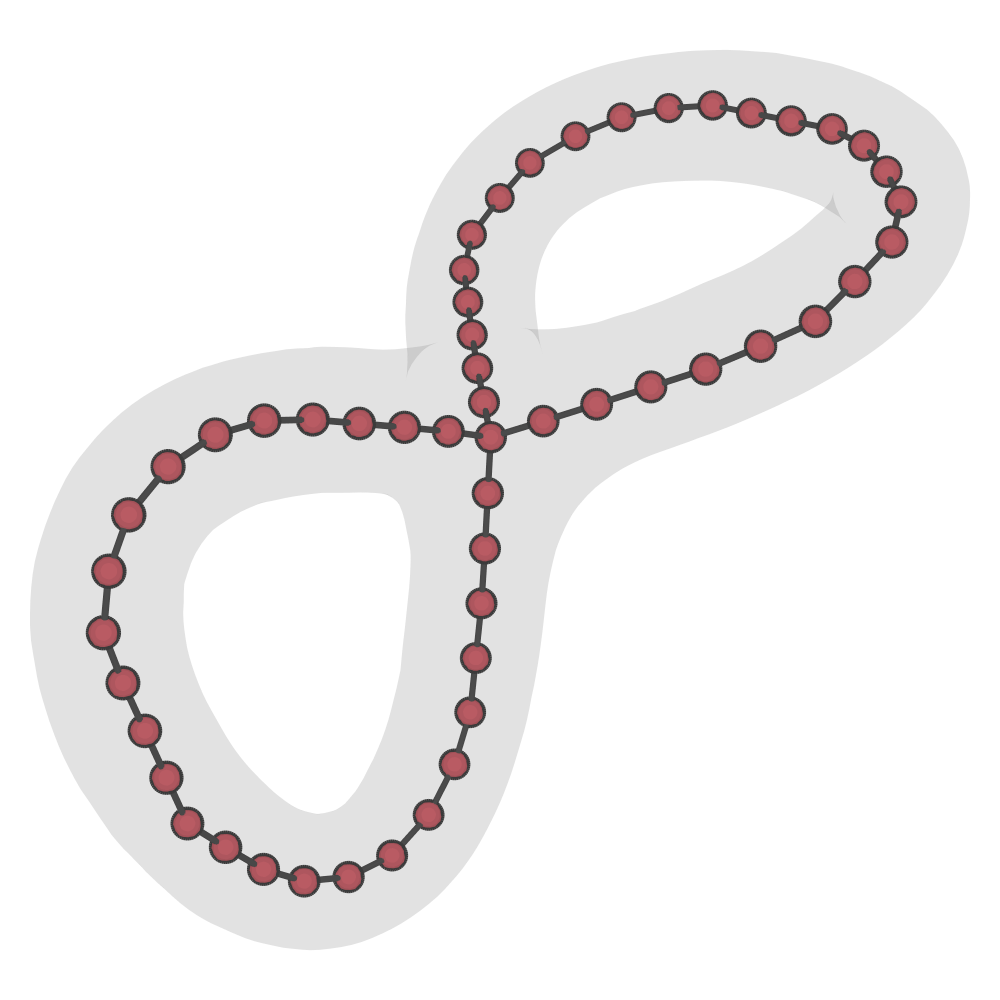}
    \end{subfigure}
    \caption{Left: a cut system and its skeleton. Right: a skeleton loop structure and its skeleton.}
    \label{fig:skeleton-loop-structure-definition}
\end{figure}

A \emph{cut system} of $\M$ is a set of $g$ pairwise disjoint loops on $\M$ such that cutting $\M$ along these loops yields a single planar surface, with $2g$ boundaries. Note that a skeleton loop structure is similar to a cut system, but differs in two aspects: (1) every loop must be volume-contractible, and (2) the surface may be partitioned into multiple connected pieces. Thus, a skeleton loop structure $\K$ must always contain a cut system of $\M$. Furthermore, the first aspect implies that $\K$ also contains a cut system of the volume $\V$, by extending the skeleton loops to pairwise disjoint topological disks inside $\V$. These disks cut $\V$ into a topological ball with $2g$ disk-shaped boundaries.

A skeleton loop structure induces a graph on the loop regions, similar to the level graphs of polycube loop structures. We call this graph the \emph{skeleton} (see Figure~\ref{fig:skeleton-loop-structure-definition}).

\begin{definition}
    The \emph{skeleton} $S$ of a skeleton loop structure $\K$ is its dual graph $(V(S), E(S))$: a node $v \in V(S)$ for every loop region $R_v$ and an edge $e \in E(S)$ for every skeleton loop $\ell_e$, connecting the regions on either side of $\ell_e$.
\end{definition}

Note that a skeleton loop can have the same loop region on both sides. In that case, the skeleton loop corresponds to a self-loop in the skeleton. In fact, if the skeleton loop structure is a cut system, then the corresponding skeleton is a single node with $g$ self-loops. For the degree $\deg(v)$ of a node $v$ in the skeleton, a self-loop at $v$ contributes twice to $\deg(v)$. 

\begin{restatable}{lemma}{cyclerank}\label{lemma:cyclerank}
    Let $\K$ be a skeleton loop structure on a connected surface $\M$ of genus $g$, and let $S$ be the corresponding skeleton. Then $S$ is connected and the cycle rank of $S$ is $g$.
\end{restatable}

\begin{figure}[t]
    \centering
    \includegraphics[scale=1.2]{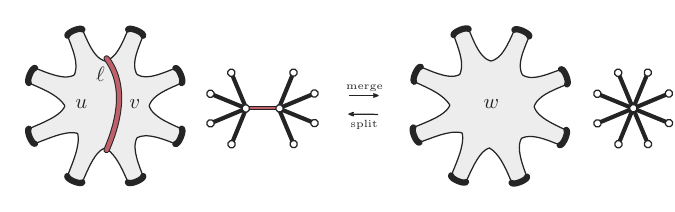}
    \caption{Split and merge}
    \label{fig:splitting-nodes}
\end{figure}

\mpar{Local modifications}
In order to modify skeleton loop structures to improve quality or to enforce additional properties, we define two operations that can either simplify or refine a given skeleton loop structure $\K$ (Figure~\ref{fig:splitting-nodes}):
\smallskip
\begin{description}
    \item[Merge:] We remove a loop $\ell$ from $\K$ between two regions $u$ and $v$. This operation contracts edge $e=(u,v)$ in $S$, and is only possible when $e$ is not a self-loop in $S$.
    \item[Split:] We add a loop $\ell$ to $\K$ within a region $w$. The loop $\ell$ must be disjoint from any other loop in $\K$. This operation splits node $w$ in $S$ into two nodes $u$ and $v$, where the edges incident to $w$ are distributed over $u$ and $v$, and $\ell$ corresponds to the new edge.
\end{description}
\smallskip
A special case of a split is a \emph{subdivision}, where the loop $\ell$ is simply a parallel copy of an existing loop, resulting in a subdivision in $S$. In Lemmas~\ref{lemma:split} and \ref{lemma:merge} in Appendix~\ref{app:proofs} we prove the validity of the split and merge operations on a skeleton loop structure.

\section{Skeletonization}
\label{sec:skeletonization}

In the first step of the pipeline, we compute a skeleton loop structure $\K$ on $\M$. The main goal of this step is to capture the topology of the input mesh. We typically add more loops to $\K$ than is necessary to also capture some of the geometric features of $\M$.

As explained in Section~\ref{sec:skeletons}, the skeleton loop structure $\K$ contains a cut system of the bounded handlebody $\V$. Finding a cut system is computationally difficult, and no worst-case polynomial-time algorithms are known. In fact, deciding whether a single loop is volume-contractible in $\V$ is already as hard as unknot recognition for arbitrary solids~\cite{chambers_algorithms_2023}. Whether unknot recognition can be solved in polynomial time is a long-standing open problem~\cite{hass_computational_1999,lackenby_efficient_2021}. Even for handlebodies, the disk bounded by such a loop may have complexity exponential in the number of edges of the loop: there are unknotted polygons whose spanning disks all require exponentially many triangles~\cite{hass_size_2003}, and the exterior of such a polygon is a solid torus.

Nevertheless, we can use heuristics to efficiently compute skeleton loop structures for most input meshes encountered in practice. Specifically, we can adapt existing mesh skeletonization methods from literature to compute not only a skeleton, but also a skeleton loop structure. However, these methods may fail to produce a valid skeleton loop structure. In our pipeline, we first try a heuristic approach. If it fails, we fall back to an exponential-time algorithm that will always compute a valid skeleton loop structure. Below, we first briefly explain the exponential-time algorithm. After that we show how we can adapt the curve-skeleton method of \cite{au_skeleton_2008} to efficiently compute skeleton loop structures.

\mpar{Exponential-time algorithm}
This algorithm is based on the results of Jaco and Tollefson~\cite{jaco_algorithms_1995}. First, we compute a tetrahedralization of $\V$ whose boundary is $\M$, in polynomial time~\cite{chazelle_triangulating_1990}. For such a tetrahedralization, there is a finite set of candidate surfaces in $\V$, the \emph{vertex normal surfaces}, which can be enumerated. We enumerate vertex normal surfaces until we find one that is a properly embedded nonseparating disk, that is, cutting along this disk keeps $\V$ and $\M$ connected. As long as $g > 0$, such a surface must exist~\cite[Theorem~6.2]{jaco_algorithms_1995}. We then cut $\V$ (and $\M$) along this disk and retriangulate. The resulting mesh has genus $g-1$. We can repeat this approach until the genus becomes zero. If a candidate cutting disk intersects a previous cutting disk, we can easily ``shift'' it to the rim of the previous cutting disk to become disjoint. The boundaries of the computed cutting disks are then disjoint volume-contractible loops, and hence form a valid skeleton loop structure. This method may take exponential time in the complexity of $\M$ and ignores geometric features.

\begin{figure}[b]
    \centering
    \begin{subfigure}[b]{0.16\textwidth}
        \includegraphics[width=\linewidth]{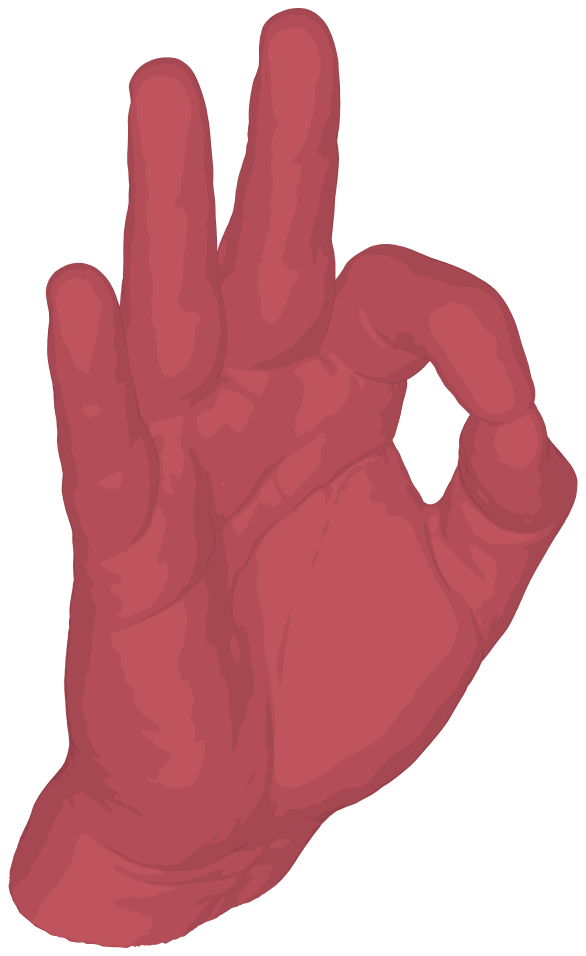}
    \end{subfigure}\hfill
    \begin{subfigure}[b]{0.16\textwidth}
        \includegraphics[width=\linewidth]{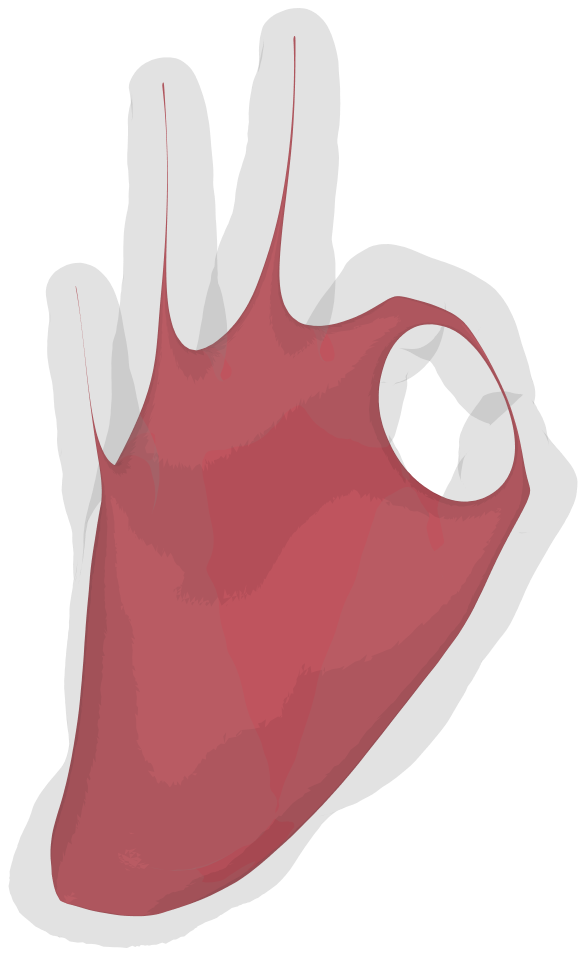}
    \end{subfigure}\hfill
    \begin{subfigure}[b]{0.16\textwidth}
        \includegraphics[width=\linewidth]{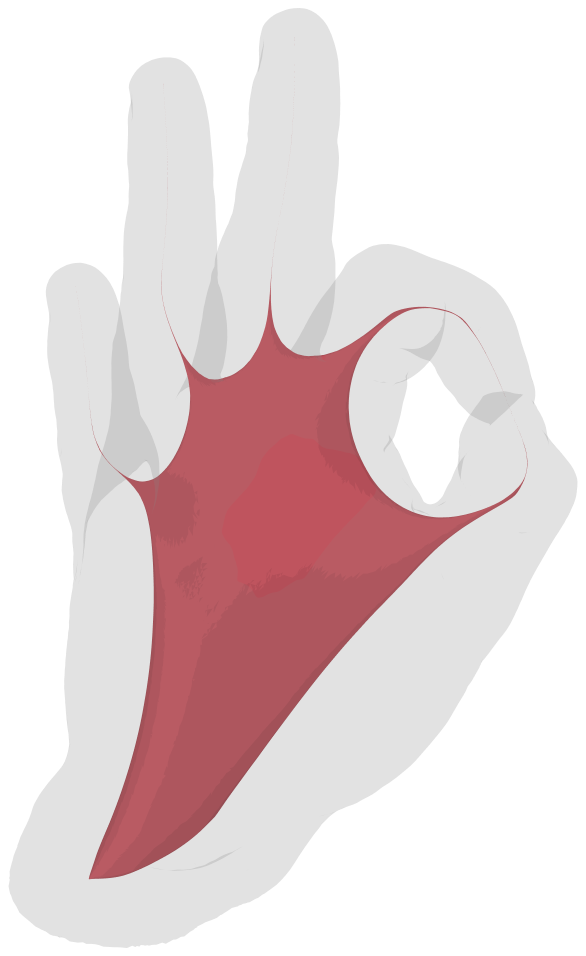}
    \end{subfigure}\hfill
    \begin{subfigure}[b]{0.16\textwidth}
        \includegraphics[width=\linewidth]{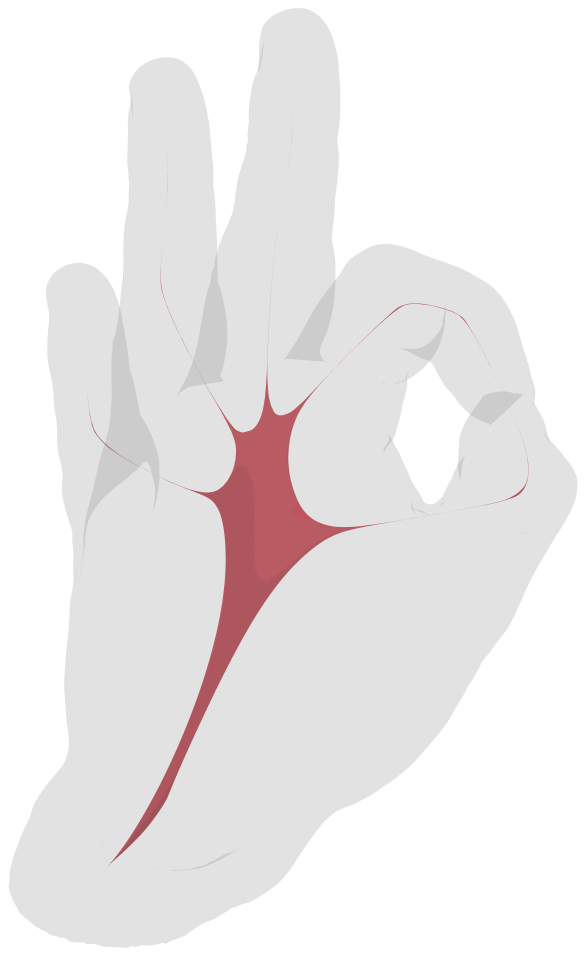}
    \end{subfigure}\hfill
    \begin{subfigure}[b]{0.16\textwidth}
        \includegraphics[width=\linewidth]{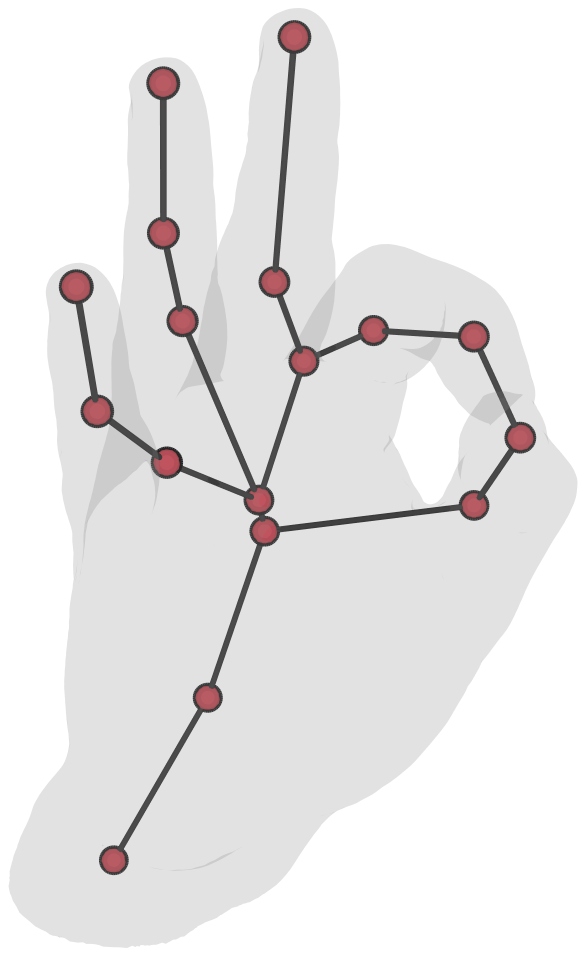}
    \end{subfigure}\hfill
    \begin{subfigure}[b]{0.16\textwidth}
        \includegraphics[width=\linewidth]{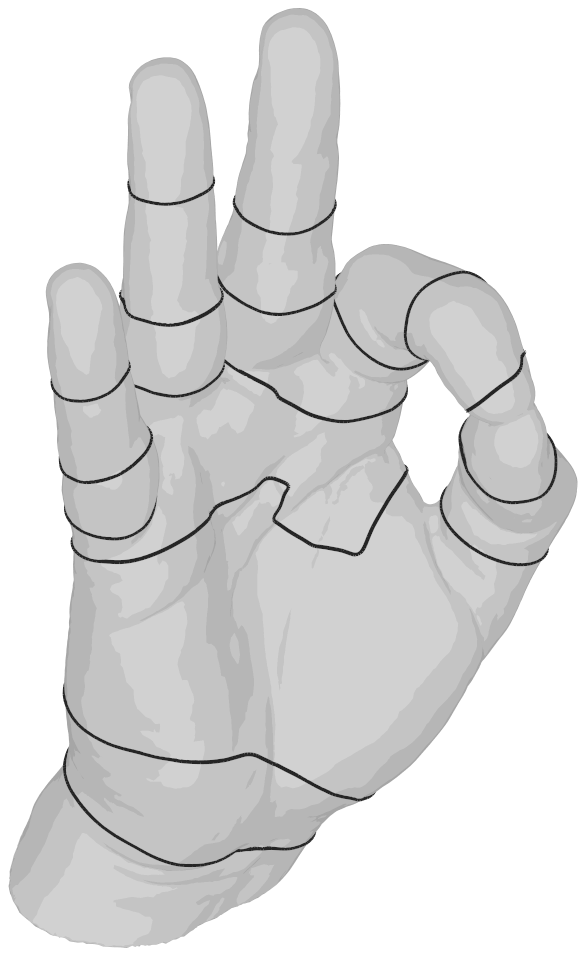}
    \end{subfigure}
    \caption{Mesh contraction~\cite{au_skeleton_2008}: the mesh, three contraction steps, the skeleton, and its loops}
    \label{fig:au-skeletons}
\end{figure}

\mpar{Mesh skeletonization algorithm}
There exist various mesh skeletonization methods in the literature, but not all methods are suitable for computing skeleton loop structures: (1) some methods do not preserve the topology of the input mesh, and (2) some methods do not establish a direct relation between the skeleton (graph) and the input mesh~\cite{cornea_curve-skeleton_2007,tagliasacchi_3d_2016}. We build on the method of \cite{au_skeleton_2008}, since it contracts the input mesh $\M$ itself, so that each node in the skeleton corresponds to a well-defined subsurface of $\M$ (see Figure~\ref{fig:au-skeletons}) and the topology is preserved. The \emph{contraction} step applies constrained Laplacian smoothing, which pulls every mesh vertex towards the center of its neighbors, until the volume of $\M$ is a small fraction of the original. They then obtain the skeleton via a \emph{connectivity surgery process}, which essentially collapses edges (equivalent to an edge contraction) on $\M$ until no faces remain. To preserve the topology of $\M$, an edge $(u, v)$ is collapsed only if for every vertex $w$ that is adjacent to both $u$ and $v$, the face $(u, v, w)$ is also in $\M$. However, this condition is overly restrictive: if we preserve the topology of $\M$, then we can never reach a graph-like skeleton if $g > 0$. Instead, we should aim to preserve the topology of $\V$. Hence, we modify the connectivity surgery process by also allowing collapses that eliminate empty triangular loops that are volume-contractible in $\V$. As volume-contractibility is hard to compute, we use homology as an approximate proxy, which is far more efficient to compute. The process can still get stuck in a state where no collapses are possible while there are still faces in the collapsed mesh. Therefore, we also add some further heuristics to avoid this situation as much as possible, although we cannot avoid it completely. Details can be found in Appendix~\ref{app:skeleton-details}.

By keeping track of the collapsed faces, we can easily recover the loop regions of each skeleton node on $\M$. The boundaries between these loop regions are then the loops of the skeleton loop structure. Since we check volume-contractibility only via homology, we still need to certify that the loops are actually volume-contractible in $\V$. We can check volume-contractibility using the DiskScissors algorithm of Hinderink and Campen~\cite{hinderink_diskscissors_2026}. Note that we need to check volume-contractibility of only $g$ loops that form a cut system: the remaining loops are in loop regions that bound ball-like volumes, and hence are trivially volume-contractible. If one of the loops is not volume-contractible, then our skeletonization heuristic fails and we fall back to the exponential-time algorithm described above.

\section{Labeling}
\label{sec:labeling}

In the second step of the pipeline, we adapt the skeleton loop structure $\K$ to become more like a polycube loop structure $\LS$. Specifically, we label each loop $\ell$ with an axis $\labeling(\ell) \in \{X, Y, Z\}$ and orientation so that it can be extended to a polycube loop structure, that is, it becomes a subset of a complete polycube loop structure. We refer to such a labeled skeleton loop structure as an \emph{orthogonal skeleton loop structure}, and we use the notation $\OK$.

To turn $\K$ into an orthogonal skeleton loop structure, we compute a labeling of the edges of $S$, where we allow $S$ to be subdivided where needed. We borrow concepts from the orthogonal realizations of graphs in $\mathbb{Z}^3$, which we first review below. 

\mpar{Orthogonal realizations of graphs}
A \emph{three-dimensional orthogonal grid drawing} of a graph places its nodes at distinct points of $\mathbb{Z}^3$, and its edges as non-intersecting sequences of axis-parallel segments~\cite{eades_three-dimensional_2000}. Every node has six \emph{ports}, $\axes$, that correspond to the directions in which an incident edge can leave its node. As such, only graphs with maximum degree $6$ admit such a drawing. The \emph{orthogonal shape} of a drawing prescribes the signed directions of (the segments of) its edges, but not their lengths. Deciding whether a given shape admits a drawing is NP-complete~\cite{patrignani_complexity_2008}. Therefore, in the following, we consider only bendless shapes, where every edge is a single segment~\cite{eppstein_topology_2009}, and we eliminate the requirement that the drawing does not intersect itself.

Let $G = (V, E)$ be a graph. A \emph{labeling} $\labeling$ of $G$ assigns to every edge $e=(u,v)$ an orientation $u\to v$ and an axis $\labeling(e) \in\xyz$; such an edge \emph{occupies} port $+\labeling(e)$ of $u$ and port $-\labeling(e)$ of $v$. An \emph{orthogonal realization} of $G$ is a map $d\colon V(G)\to\mathbb{Z}^3$ such that for every edge $e= u\to v$ with axis $\labeling(e)$, the positions $d(u)$ and $d(v)$ differ only in coordinate~$\labeling(e)$, and the $\labeling(e)$-coordinate of $u$ is strictly smaller than that of $v$. The realization is \emph{locally injective} if the edges incident to the same node intersect only in that node. Unlike a drawing, a realization thus need not be injective globally: distinct nodes may be placed at the same point, and edges that do not share a node may overlap or cross. The labeling $\labeling$ is \emph{valid} if it together with $G$ admits a locally injective orthogonal realization.

Let $E_\alpha$ be the subset of edges $E$ with label $\alpha \in \xyz$, and let $E_{\bar{\alpha}} = E \setminus E_\alpha$. Two nodes $u$ and $v$ of $G$ are \emph{$\alpha$-aligned} if they are connected in $(V, E_{\bar{\alpha}})$. In any orthogonal realization, $\alpha$-aligned nodes have the same $\alpha$-coordinate. We denote the connected component of $u$ in $(V, E_{\bar{\alpha}})$ by $[u]_\alpha$. The \emph{level graph} $G_\alpha$ of $G$ with labeling $\lambda$ is obtained by contracting all edges in $E_{\bar{\alpha}}$. Note that $G_\alpha$ is a directed graph. We prove the following lemma in Appendix~\ref{app:proofs}.

\begin{restatable}{lemma}{realization}\label{lemma:realization}
A labeling $\labeling$ of $G$ is valid if and only if no two edges occupy the same port of a node, and the level graphs $G_X$, $G_Y$, and $G_Z$ are acyclic.
\end{restatable}

To construct a valid orthogonal skeleton loop structure $\OK$, we perform the following three steps: (1) We modify the skeleton $S$ to satisfy necessary conditions of a labeling; (2) We label a spanning tree of the skeleton $S$; (3) We label the remaining edges of $S$ where we allow necessary subdivisions. We measure the quality of a labeling via an \emph{alignment} score, similar to \cite{snoep_robust_2025}. For a directed segment on $\M$ and axis-label $\alpha$, they define a weight $w_\alpha=\text{angle}(d\times n,\alpha)$ where $d$ is the unit tangent vector and $n$ the normal vector on $\M$.
We define the alignment of a label $\alpha$ for a loop $\ell$ as the length-weighted average of $w_\alpha$ over $\ell$.

\begin{figure}[b]
    \centering
    \includegraphics[]{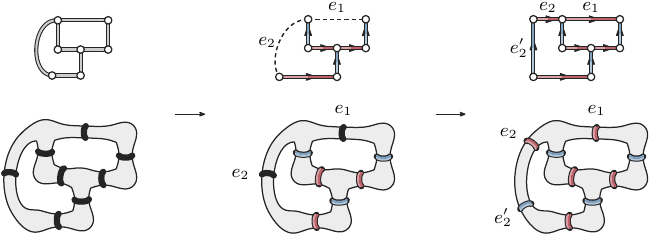}
    \caption{Labeling a spanning tree and closing the cycles}
    \label{fig:labeling-overview}
\end{figure}

\mpar{Modifying the skeleton}
For Lemma~\ref{lemma:realization} to apply, the skeleton $S$ cannot contain self-loops or parallel edges.
We eliminate these edges by subdividing them using a split operation. Specifically, we copy the corresponding loop in $\K$ and slide it slightly along $\M$. Furthermore, as there are only $6$ ports, every graph admitting an orthogonal realization can have degree at most $6$. For any node $v\in S$ with $\deg(v)>6$, we can again apply a split operation by adding a loop in $R_v$ that separates two boundary loops of $R_v$ from the remaining boundary loops (see Figure~\ref{fig:splitting-nodes}). The resulting nodes $u$ and $v'$ in $S$ have degrees $3$ and $\deg(v) - 1$, respectively. The new loop can be computed efficiently by finding a connecting path in $R_v$ between the two boundary loops and tracing a loop around the two boundary loops and the path, sliding it slightly into $R_v$. We can repeat this operation until all nodes in $S$ have degree at most $6$.  

\mpar{Labeling a spanning tree}
We first compute a maximum spanning tree $T$ of $S$, where the weight of an edge is defined as its maximum alignment score over all possible labels. Let $F$ be the set of edges of $S$ not in $T$, which will remain unlabeled in this step. Observe that $|F| = g$ by Lemma~\ref{lemma:cyclerank}. Choose an arbitrary root $r$ of $T$. We construct a labeling $\labeling$ of the edges of $T$ optimally using a simple dynamic program that optimizes the total alignment score of a subtree rooted at a node $v$, where the parent edge of $v$ must use a specific port. The main constraint is that edges incident to the same node must use different ports. Beyond that, every labeling of a tree is valid by Lemma~\ref{lemma:realization}, since the level graphs $T_X$, $T_Y$, and $T_Z$ are also trees, and hence acyclic. Thus, $\lambda$ is a valid labeling of $T$ (see Figure~\ref{fig:labeling-overview}).

\mpar{Closing the cycles}
We consider the edges of $F$ one at a time. Let $S'$ be the set of edges of $S$ that are already labeled. For an edge $e=(u,v)\in F$, we first check if we can assign a label to $e$ such that the resulting labeling of $S' \cup \{e\}$ is valid. If that is possible, we assign the label to $e$ that optimizes the alignment score over all valid candidate labels. Otherwise, we first subdivide $e$ by performing a split operation on $\K$, resulting in a path of two edges between $u$ and $v$. We again try all possible combinations of labels for these two edges to determine if a valid labeling exists, and choose the option that optimizes the total alignment score if such a combination exists. We repeatedly add further subdivisions until we find a combination of labels that is valid for $S' \cup \pi(u, v)$, where $\pi(u, v)$ is the sequence of edges between $u$ and $v$. Note that the maximum degree of $S$ does not increase by this process. We can show that we can always replace $e$ by a path of at most $5$ edges via the following lemma.

\begin{restatable}{lemma}{cycleclosing}\label{lemma:cycleclosing}
    Let $G$ be a graph with a valid labeling $\labeling$, and let $u \neq v$ be nodes of $G$ with degree at most~$5$. Then we can add a path $\pi(u, v)$ of at most five edges between $u$ and $v$, whose interior nodes are new, with labels such that $\labeling$ extends to a valid labeling of $G \cup \pi(u, v)$.
\end{restatable}

Finally we obtain a labeling $\lambda$ of $\K$ forming the orthogonal skeleton loop structure $\OK$. We further improve the quality and reduce the complexity of $\OK$ by performing a large neighborhood search. Specifically, we find chains of loops and replace them by a subset of the loops with locally optimal labels (see \cref{app:chainopt}).

\section{Completion}
\label{sec:completion}
\begin{figure}[b]
    \centering
    \begin{subfigure}[t]{0.24\textwidth}
        \centering
        {\small $\OK$}\\[4pt]
        \includegraphics[width=\linewidth]{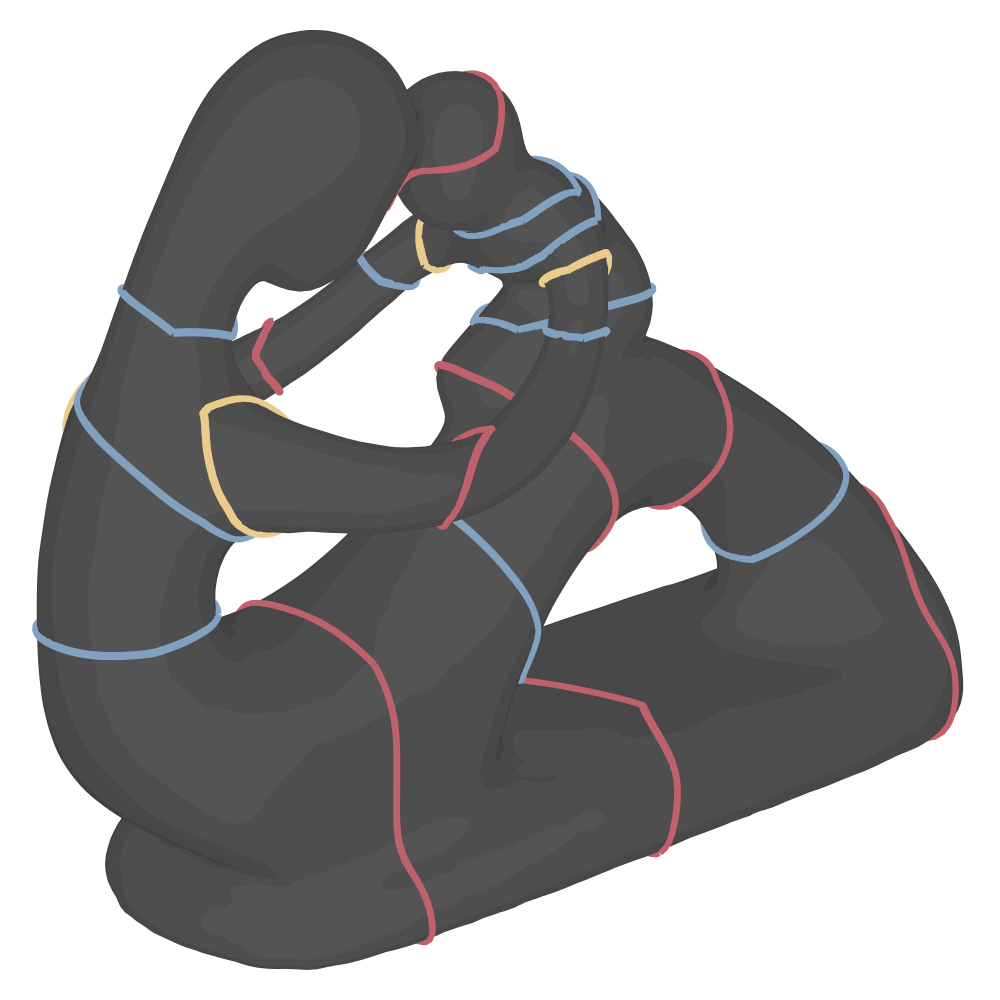}
    \end{subfigure}\hfill
    \begin{subfigure}[t]{0.24\textwidth}
        \centering
        {\small $\OK$ on $\Q$}\\[4pt]
        \includegraphics[width=\linewidth]{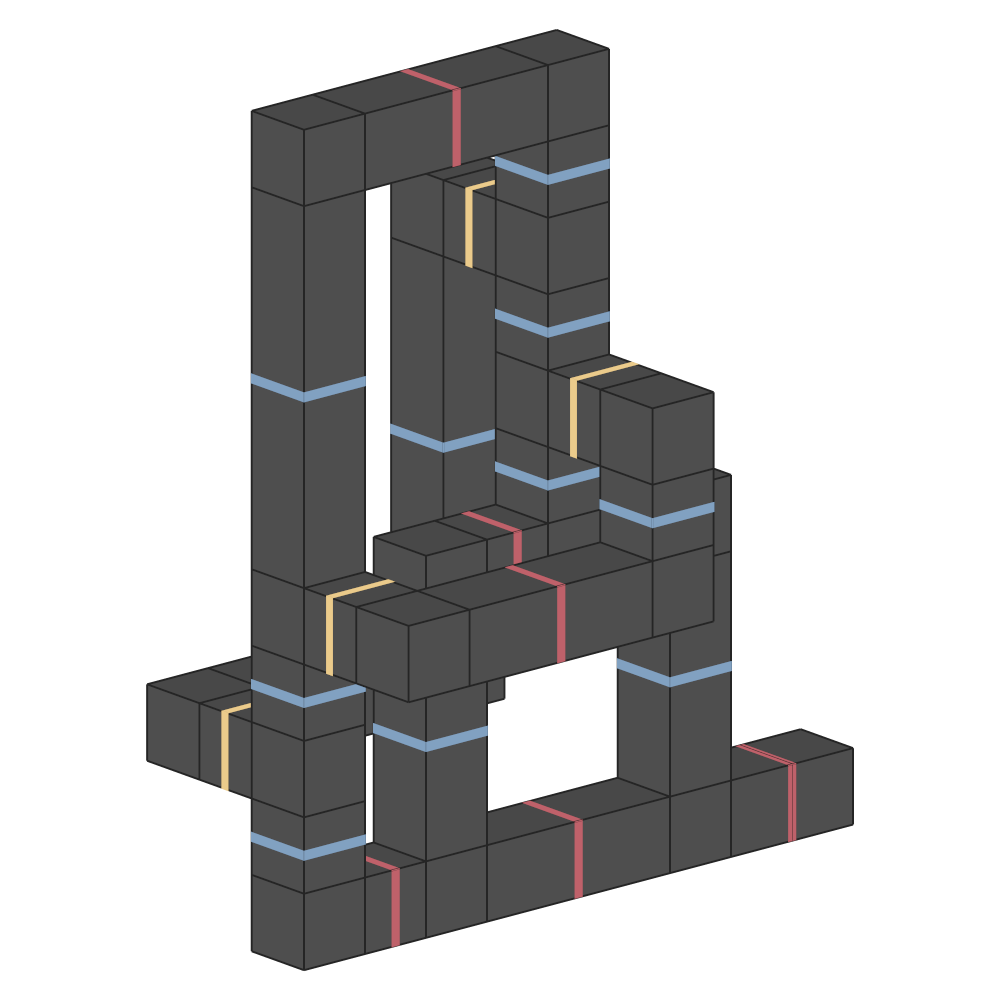}
    \end{subfigure}\hfill
    \begin{subfigure}[t]{0.24\textwidth}
        \centering
        {\small $\LS_\Q$}\\[4pt]
        \includegraphics[width=\linewidth]{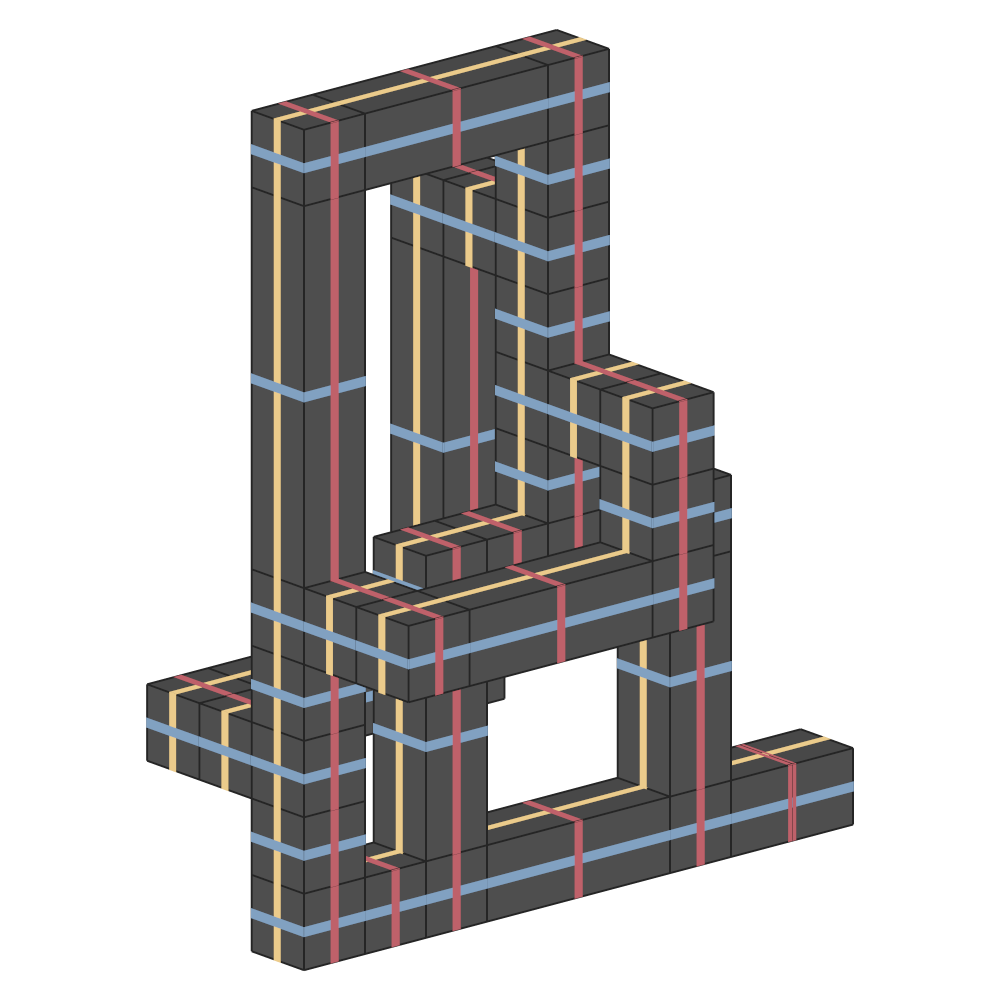}
    \end{subfigure}\hfill
    \begin{subfigure}[t]{0.24\textwidth}
        \centering
        {\small $\LS_\M$}\\[4pt]
        \includegraphics[width=\linewidth]{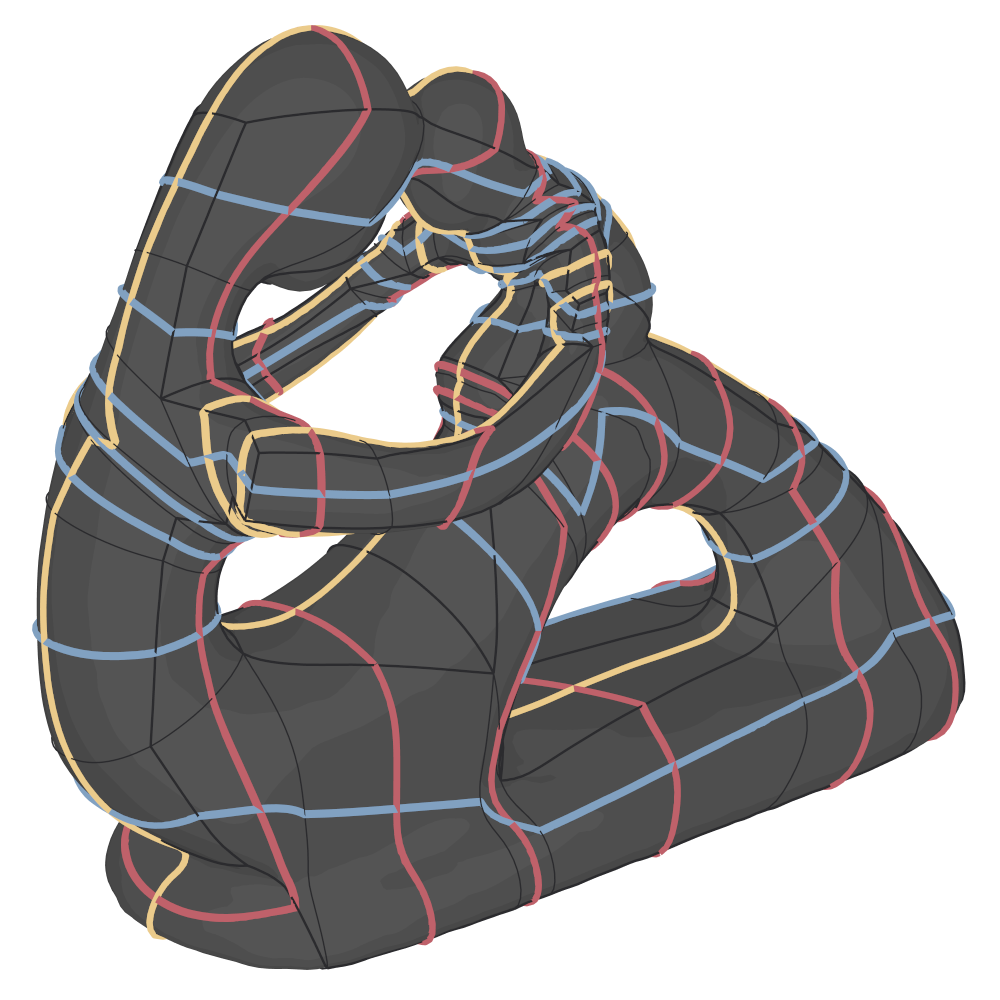}
    \end{subfigure}
    \caption{The completion steps}
    \label{fig:polycubing-overview}
\end{figure}

In the last step of the pipeline, we extend the orthogonal skeleton loop structure $\OK$ to a valid polycube loop structure $\LS_\M$ on $\M$ (Figure~\ref{fig:polycubing-overview}). To that end, we construct a polycube $\Q$ based on an orthogonal realization of $S$.

We say that an orthogonal loop structure $\LS_\M$ on $\M$ is \emph{compatible} with $\LS_\Q$ if there exists an injective mapping preserving orientations and labels from loops in $\LS_\M$ to loops in $\LS_\Q$, which can be extended to a homeomorphism between $\M$ and $\Q$. We call a loop in $\LS_\Q$ \emph{matched} if it has a loop in $\LS_\M$ mapping to it, and \emph{unmatched} otherwise. 

\begin{figure}[t]
    \centering
    \begin{subfigure}[t]{0.24\textwidth}
        \centering
        {\small orthogonal realization}\\[4pt]
        \includegraphics[width=\linewidth]{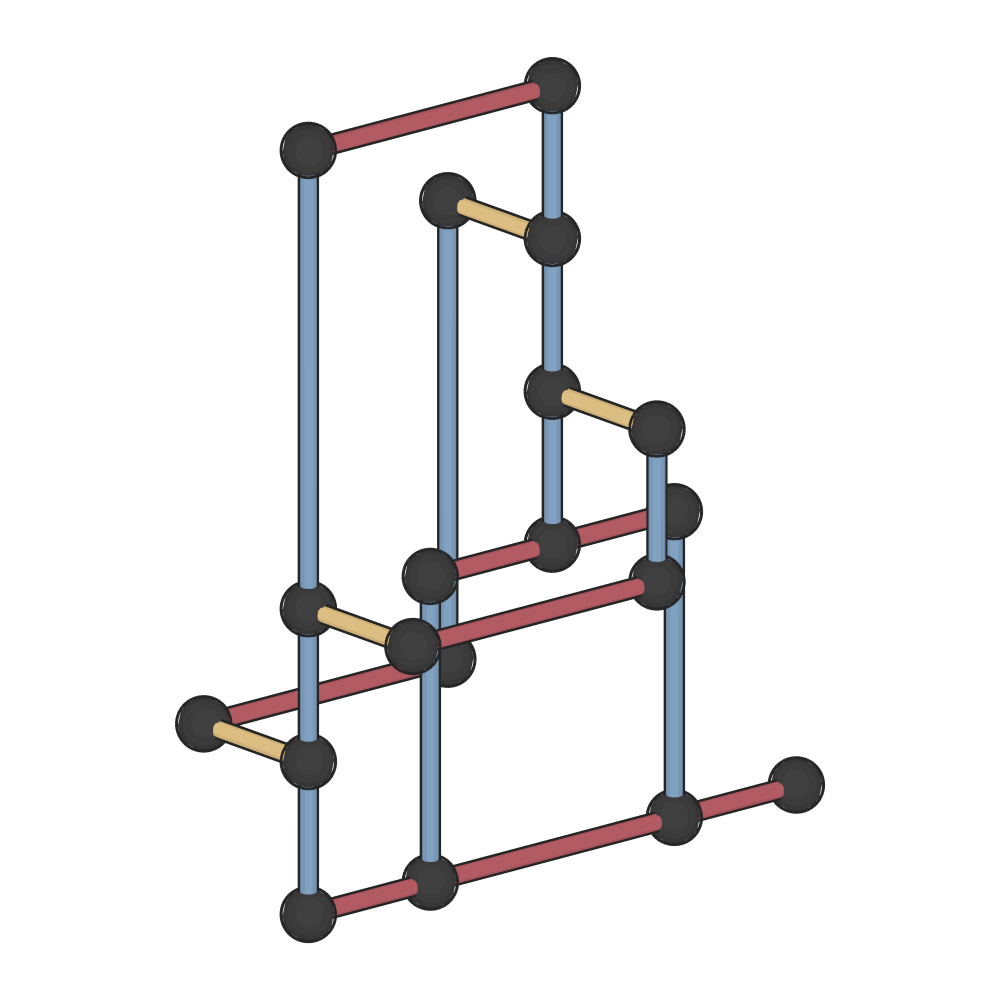}
    \end{subfigure}\hfill
    \begin{subfigure}[t]{0.24\textwidth}
        \centering
        {\small cubes}\\[4pt]
        \includegraphics[width=\linewidth]{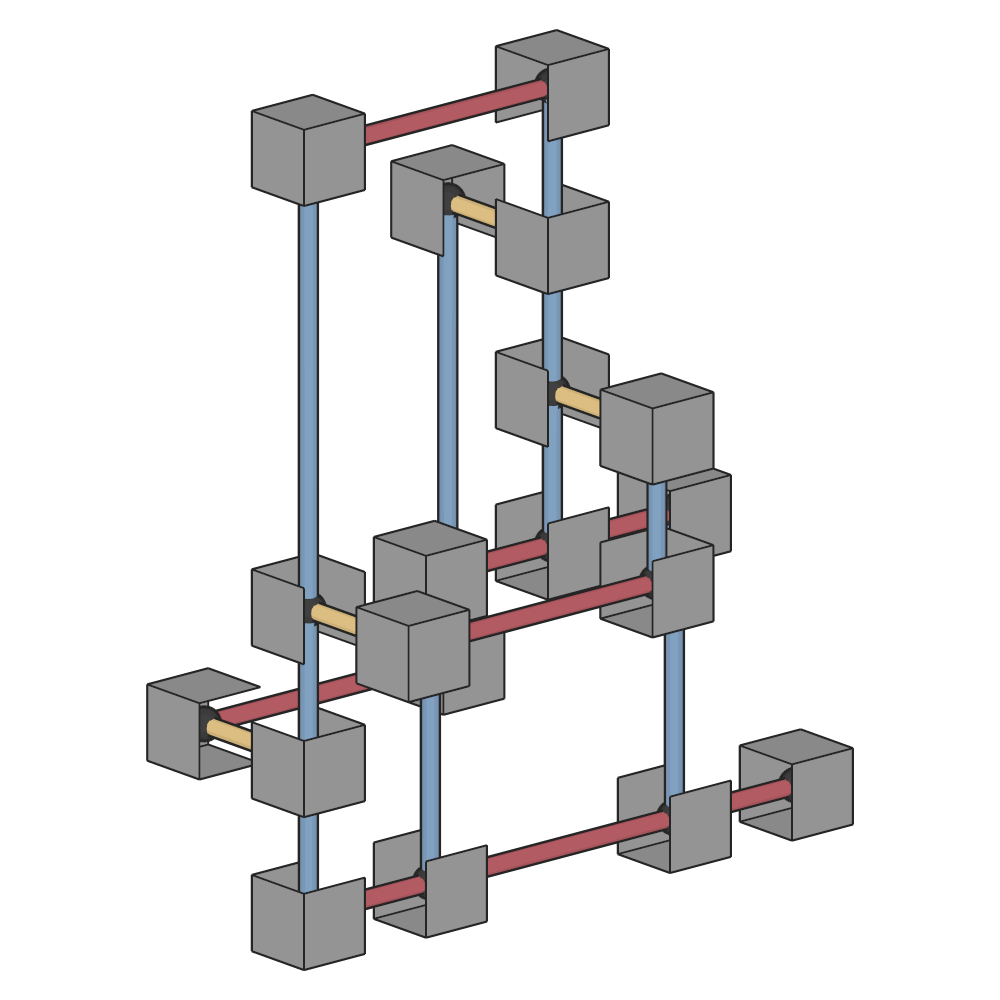}
    \end{subfigure}\hfill
    \begin{subfigure}[t]{0.24\textwidth}
        \centering
        {\small cubes and tubes}\\[4pt]
        \includegraphics[width=\linewidth]{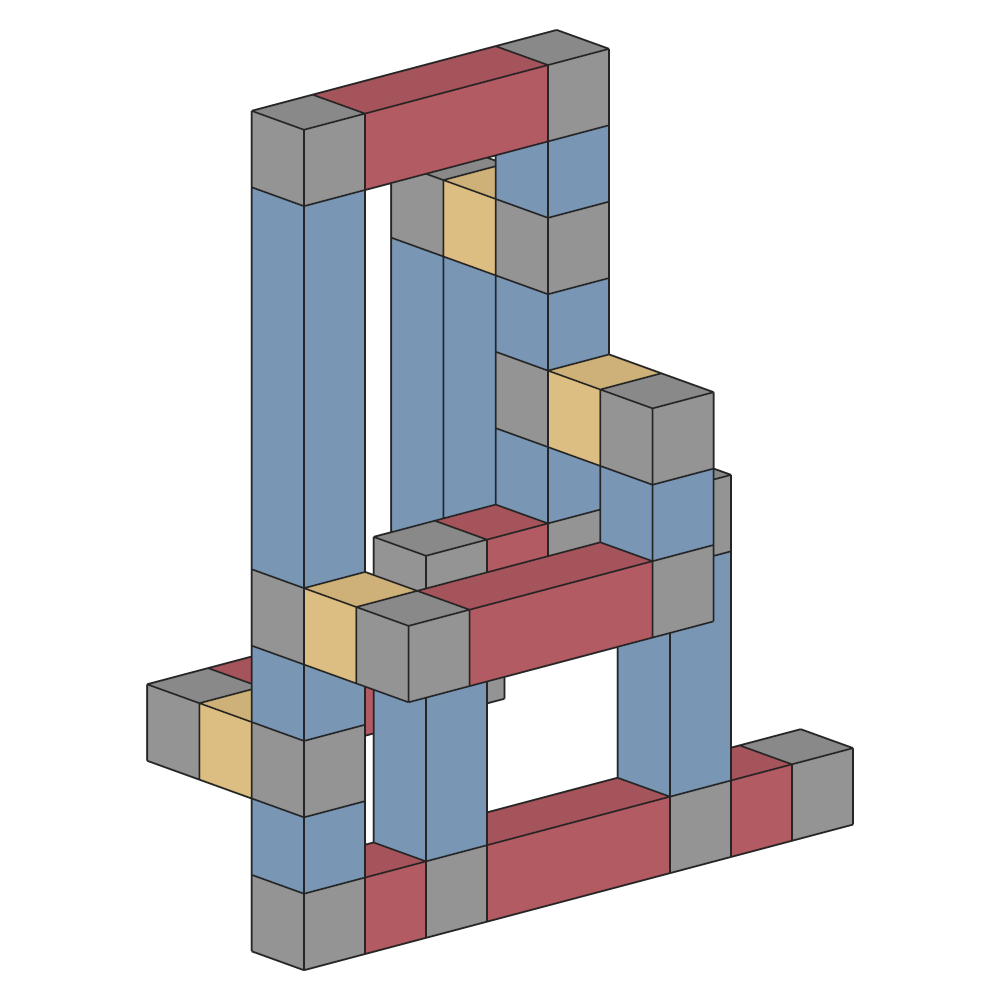}
    \end{subfigure}\hfill
    \begin{subfigure}[t]{0.24\textwidth}
        \centering
        {\small dual polycube}\\[4pt]
        \includegraphics[width=\linewidth]{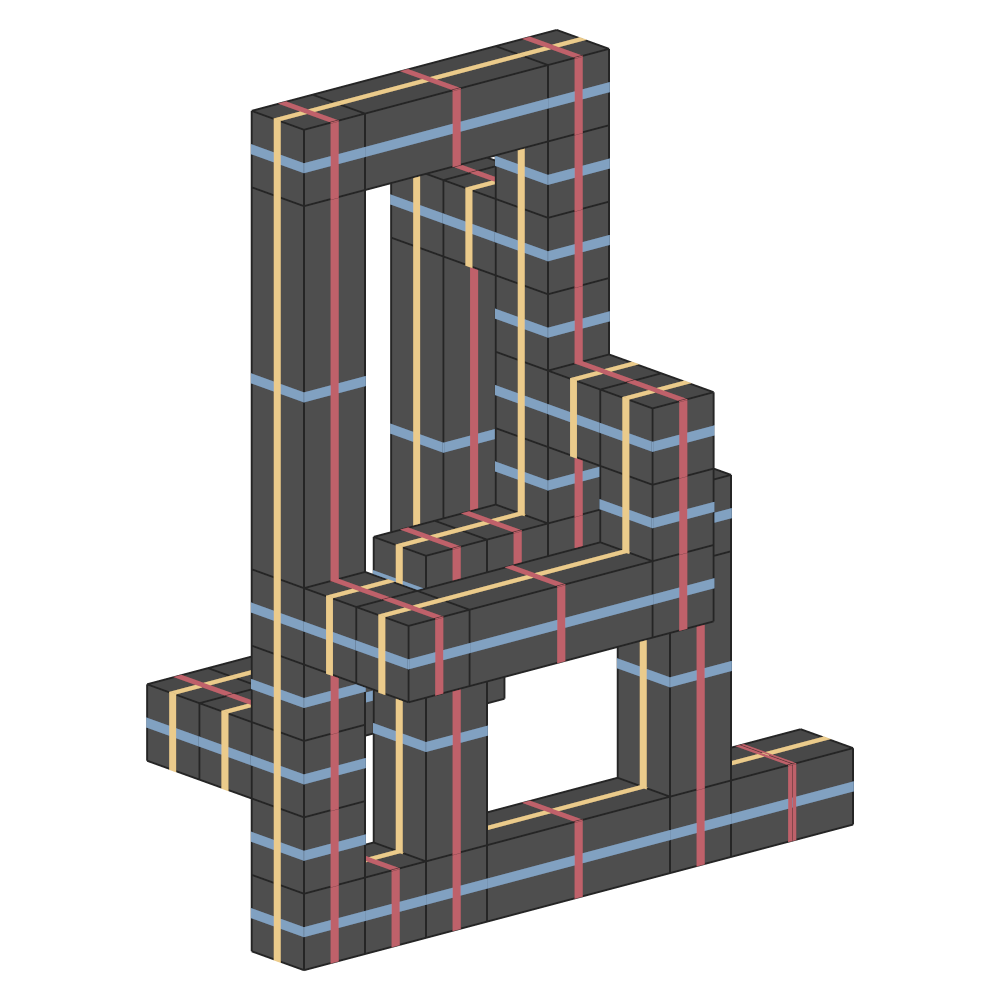}
    \end{subfigure}
    \caption{Constructing a polycube from an orthogonal realization}
    \label{fig:cube-placement-overview}
\end{figure}

\mpar{Constructing the polycube}
Since $\OK$ is an orthogonal skeleton loop structure with valid labeling $\labeling$, its skeleton $S$ admits an orthogonal realization by Lemma~\ref{lemma:realization}. We can easily compute an orthogonal realization $d\colon V(S) \rightarrow \mathbb{Z}^3$ via a topological sort on the level graphs of $S$. We construct polycube $\Q$ in two steps (see Figure~\ref{fig:cube-placement-overview}): (1) For each node $v$ of $S$, we place a $2 \times 2\times 2$ cube $\cube_v$ centered at position $3 d(v)$ in $\Reals^3$; (2) For each oriented edge $e = u \rightarrow v$ in $S$, we remove the $+\labeling(e)$ face of $\cube_u$ and the $-\labeling(e)$ face of $\cube_v$ and connect $\cube_u$ and $\cube_v$ via a tube $\tube_e$ of $4$ quads. Note that, since $u \rightarrow v$ has axis label $\alpha$, it must hold that $d(u)$ and $d(v)$ differ only in the $\alpha$-coordinate. Hence, the resulting quad mesh is a valid polycube $\Q$.

The dual loops of $\Q$ trivially form a polycube loop structure $\LS_\Q$ on $\Q$~\cite{snoep_polycubes_2025}, where the axis label of a loop corresponds to the fixed coordinate of that loop. Each oriented edge $e$ is represented by a tube $\tube_e$ in $\Q$ and, by construction of $\Q$, the dual loop of $\tube_e$ must have the same label and orientation as $\ell_e$ in $\OK$. Furthermore, a loop region $R_v$ of $\OK$ corresponds to the cube $\cube_v$ in $\Q$ connected to the halves of tubes $\tube_e$ for all edges $e$ incident to $v$. Thus, $R_v$ indeed corresponds to a planar subsurface of $\Q$ with $\deg(v)$ boundaries. As a result, the loops in $\OK$ injectively map to the loops in $\LS_\Q$, and this mapping extends to a homeomorphism between $\M$ and $\Q$: $\OK$ is compatible with $\LS_\Q$.

\mpar{Extending the loop structure}
We initialize $\LS_\M = \OK$ and add loops one at a time, maintaining the invariant that $\LS_\M$ is compatible with $\LS_\Q$. Since the intersection graph of loops in a polycube loop structure is connected, as long as $\LS_\Q$ has unmatched loops, at least one of them intersects a matched loop; we choose the one with the most such intersections.

\begin{restatable}{lemma}{loopaddition}\label{lemma:loopaddition}
    Let $\LS_\M \supseteq \OK$ and $\LS_\Q$ be compatible orthogonal loop structures on a mesh $\M$ and a polycube $\Q$. If $\ell_\Q$ is an unmatched loop of $\LS_\Q$ that intersects at least one matched loop, then we can construct a loop $\ell_\M$ on $\M$ such that $\LS_\M \cup \{\ell_\M\}$ is compatible with $\LS_\Q$.
\end{restatable}

By repeatedly applying Lemma~\ref{lemma:loopaddition}, we route all remaining loops. Once every loop of $\LS_\Q$ is matched, the loops of $\LS_\M$ map bijectively onto those of $\LS_\Q$ under a homeomorphism, so $\LS_\M$ is a valid polycube loop structure. Although any loop $\ell_\M$ that is routed in this way is structurally valid, we should still take care to avoid long, spiraling loops, as they may degrade the quality of the final polycube segmentation. Therefore, we use the weighted graphs of \cite{snoep_robust_2025} to route the loop segments, which favor loop segments that go around the respective axis of the loop. Furthermore, we choose the endpoints of loop segments in such a way that the surface normals of $\M$ closely match the corresponding normals on $\Q$.

We obtain a polycube segmentation of $\M$ by primalizing its polycube loop structure using the algorithm in \cite{snoep_robust_2025}. The constructed polycube $\Q$ certifies the segmentation, and the mapping between $\LS_\M$ and $\LS_\Q$ extends to the corresponding polycube map.

\section{Experimental evaluation}
\label{sec:results}

We implemented all steps of our pipeline; for skeletonization we use only the heuristic approach and omitted the exponential-time method for cut systems. Our experiments show that this fallback is rarely needed. The code is written in Rust and is available at \href{https://github.com/tue-alga/DualCube/}{https://github.com/tue-alga/DualCube/}. We ran all experiments on an AMD Ryzen 7 9800X3D CPU with 32 GB RAM. Our dataset consists of $336$ higher-genus meshes ($g > 0$) from the meshing literature collected by Snoep, which are publicly available at (\href{https://github.com/tue-alga/meshes/tree/v4.0.0}{github.com/tue-alga/meshes/tree/v4.0.0}). All meshes are connected, watertight, manifold, embedded, and bound a handlebody. They have $22$ to $281{,}281$ vertices and genus $1$ to $176$.

Our pipeline computes a polycube loop structure $\LS_\M$ which we primalize into a polycube segmentation using the publicly available implementation of \DualCube (\href{https://github.com/tue-alga/DualCube}{github.com/tue-alga/DualCube}).
We compare our pipeline against the state-of-the-art; we include all methods that handle meshes of higher genus and have publicly available implementations: PolyCut~\cite{livesu_polycut_2013}, which labels the surface by a graph cut; the method by Fu, Bai, and Liu~\cite{fu_efficient_2016} (FBL), which deforms a tetrahedral mesh of the input towards a polycube; EvoCube~\cite{dumery_evocube_2022}, which optimizes a labeling with a genetic algorithm; and the method by Mestrallet, Bourcier, and Ledoux~\cite{mestrallet_validity-first_2025} (MBL), which attempts to locally establish necessary conditions for validity. We also include a naive labeling, which labels each triangle with the signed axis closest to its normal. Our pipeline, PolyCut, and FBL require a tetrahedral mesh as input which we compute with TetGen~\cite{tetgen}. 
For our experiments we use the default parameters for all methods. 

The goal of our paper is to establish a pipeline that is guaranteed to produce a valid polycube segmentation for any mesh. Our experiments hence focus on successful runs and validity checks. However, we also showcase a range of models and assess their quality using established metrics. For our pipeline, we compare both the polycube segmentation as returned by the pipeline and a version that has been improved by \DualCube. We run \DualCube until it improves no further and note the time that was used for the improvement step.

\begin{figure}[b]
    \centering
    \hfill
    \includegraphics[scale=0.25]{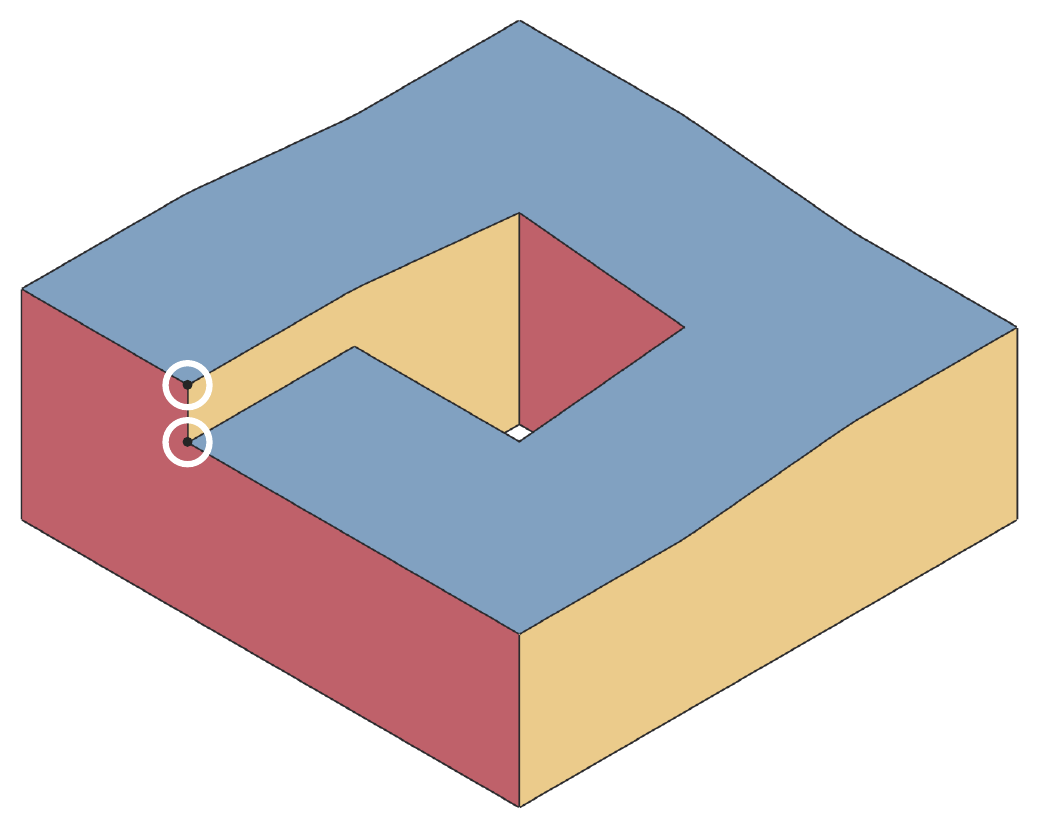}
    \hfill
    \includegraphics[scale=0.25]{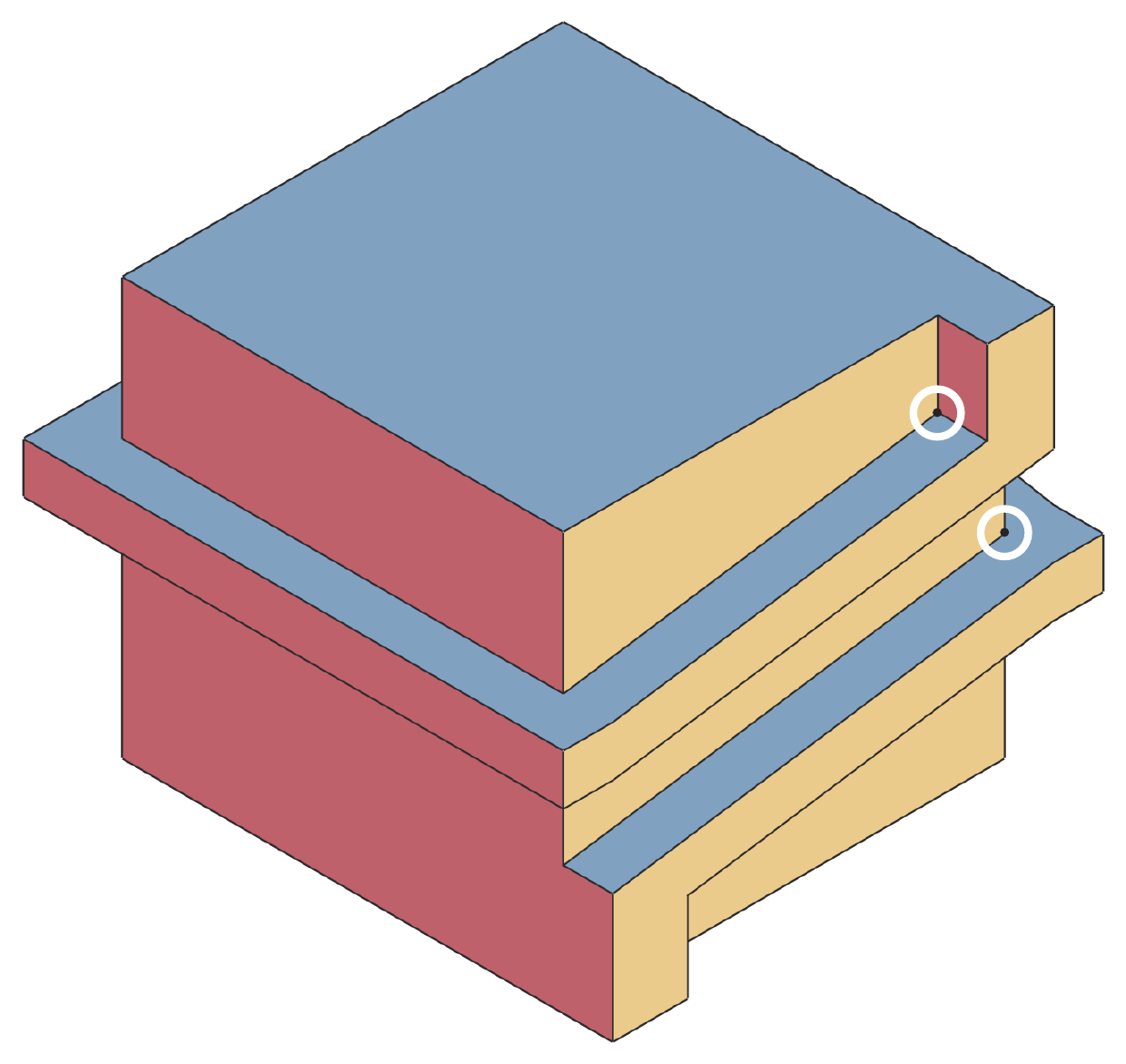}
    \hfill\hfill
    \caption{Two invalid segmentations: the marked vertices must have the same $z$-coordinate and hence parts of the corresponding polycube collapse.}
    \label{fig:invalid-segmentation}
\end{figure}

\mpar{Necessary conditions for validity} As discussed in the introduction, there is no complete characterization of polycubes with rectilinear faces. While there are polycube segmentation methods that use quad meshes like we do, the ones we compare against all have rectilinear faces. 
In principle one could subdivide these rectilinear faces into quadrilaterals and use our characterization. However, it is not clear how to do so while retaining the validity status. We hence cannot establish if the segmentations we compare against are valid. Instead, we test two necessary conditions for validity. The first check counts the number $\delta$ of neighbors for each patch of the segmentation. In any valid polycube segmentation $\delta \geq 4$. The second check considers vertices that have the same coordinate. A patch that is labeled $\alpha \in \xyz$ maps to a face in the polycube that lies in a plane of constant $\alpha$-coordinate. Hence all vertices of that face share this coordinate (see the marked vertices in Figure~\ref{fig:invalid-segmentation}, the blue face induces the $z$-coordinates). In such situations the polycube collapses. We check explicitly for the left situation where an edge $e$ of the polycube has vertices that share two coordinates; in this case $|e|=0$.

\mpar{Results}
Table~\ref{tab:validity} summarizes the results per method and Figure~\ref{fig:failure-chart} gives a visual impression of the distribution of data sets and results. Our method succeeds in producing a valid polycube segmentation for $95.5\%$ of the models; this value is more than $20\%$ better than the next method. Since we are only testing necessary conditions for validity, the actual gap might be even larger. On $9$ of our $15$ failures all other methods fail as well, and on $56$ of the $65$ models where all existing methods fail, our pipeline succeeds. A further investigation of our timeouts showed that the skeletonization is the bottleneck.

\begin{table}[t]
    \centering
    \small
    \setlength{\tabcolsep}{2.25pt}
    \renewcommand{\arraystretch}{1.3}
    \setlength{\aboverulesep}{0pt}
    \setlength{\belowrulesep}{0pt}
    \newcolumntype{V}{@{\hspace{8pt}{\color{black!25}\vrule width 0.4pt}\hspace{8pt}}}
    \begin{tabular}{l r r V c V r r r V c r}
    & \multicolumn{2}{c V}{failed runs} & & \multicolumn{3}{c V}{validity} & & \\
    \cmidrule(r{8.4pt}){2-3} \cmidrule(l{-8pt}r{8.4pt}){5-7}
    Method & error & timeout & completed & $\delta \geq 4$ & $|e| > 0$ & both & success & time \\
    \midrule
    Our pipeline & $^*$1 & 14 & 321 & 321 & 321 & 321 & 95.5\% & 7.6 \\
    MBL~\cite{mestrallet_validity-first_2025} (2025) & 4     & 42 & 290 & 260 & 243 & 243 & 72.3\% & 14.1 \\
    EvoCube~\cite{dumery_evocube_2022} (2022)                & 0  & 13  & 323 & 237 & 203 & 202 & 60.1\% & 10.6 \\
    FBL~\cite{fu_efficient_2016} (2016)                      & 41 & 4   & 291 & 182 & 171 & 170 & 50.6\% & 3.8  \\
    PolyCut~\cite{livesu_polycut_2013} (2013)                & 75 & 26  & 235 & 229 & 212 & 212 & 63.1\% & 14.8 \\
    Naive (closest axis)                                     & 0  & 0   & 336 & 83  & 89  & 79  & 23.5\% & 0.0  \\
    \bottomrule
    \end{tabular}
    \bigskip
    \caption{Results for $336$ models and a time limit of $20$ min. The $^*1$ error in our pipeline requires the exact fallback. We tested the necessary conditions for validity on the completed runs and list the number of models passing. The success rate is computed as a percentage of all models over completed runs that pass both tests. The total running time is measured in hours.}
    \label{tab:validity}
\end{table}

\definecolor{legGrey}{HTML}{BEC2C8}
\definecolor{legYellowFill}{HTML}{FCC712}\definecolor{legYellowEdge}{HTML}{977708}
\definecolor{legOrangeFill}{HTML}{EE7A1E}\definecolor{legOrangeEdge}{HTML}{9A4A0A}
\definecolor{legRedFill}{HTML}{B0505A}\definecolor{legRedEdge}{HTML}{6E2A31}
\newcommand{\legdot}[3][0.7pt]{\tikz[baseline=-0.6ex]\draw[line width=#1, fill=#2, draw=#3, opacity=0.8] (0,0) circle (2pt);}
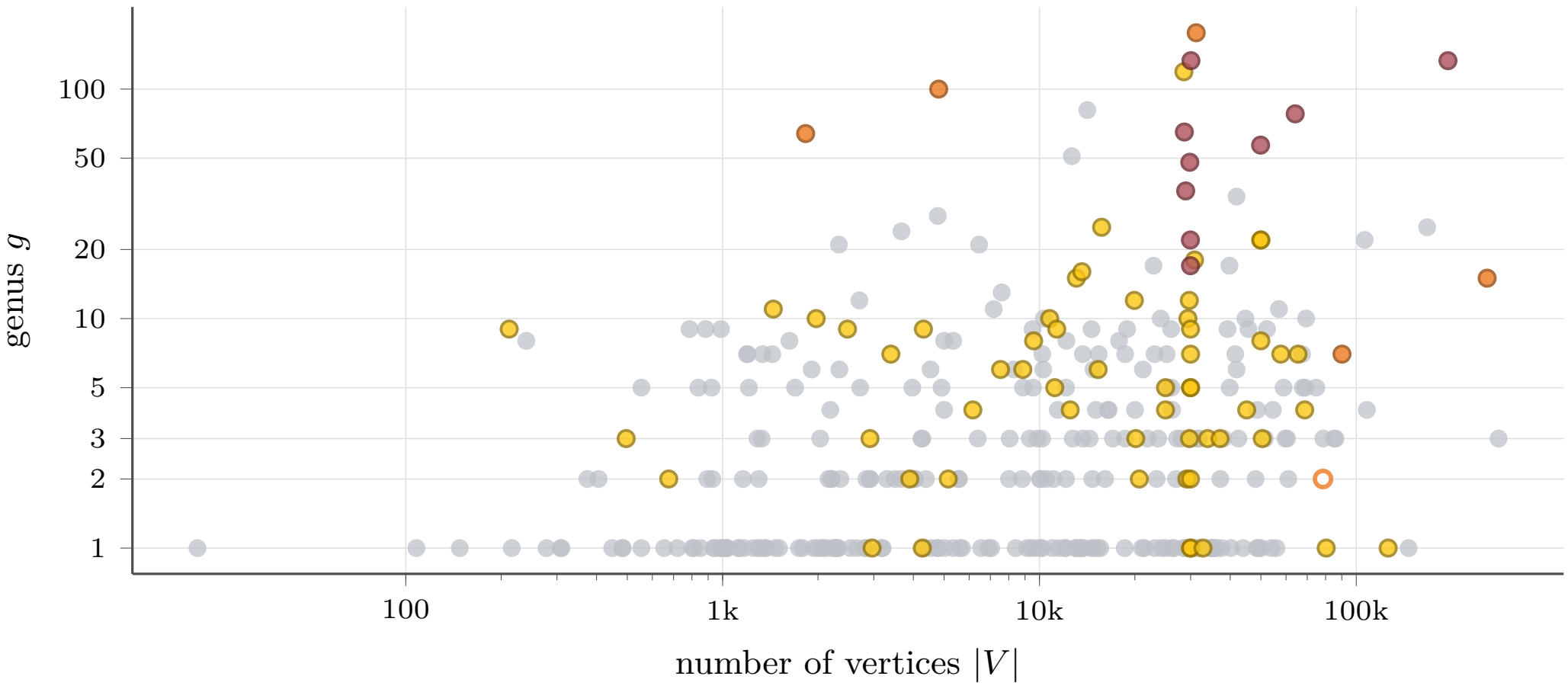
\begin{figure}[b!]
    \centering
    \begin{tikzpicture}[trim axis left]
\definecolor{dsSucceeded}{HTML}{BEC2C8}
\definecolor{dsOnlyWeFill}{HTML}{FCC712}
\definecolor{dsOnlyWeEdge}{HTML}{977708}
\definecolor{dsTimeoutFill}{HTML}{EE7A1E}
\definecolor{dsTimeoutEdge}{HTML}{9A4A0A}
\definecolor{dsAllFailFill}{HTML}{B0505A}
\definecolor{dsAllFailEdge}{HTML}{6E2A31}
\tikzset{
  dataset succeeded/.style={fill=dsSucceeded, draw=dsSucceeded, opacity=0.75},
  dataset onlywe/.style={line width=0.7pt, fill=dsOnlyWeFill, draw=dsOnlyWeEdge, opacity=0.8},
  dataset timeout/.style={line width=0.7pt, fill=dsTimeoutFill, draw=dsTimeoutEdge, opacity=0.8},
  dataset allfail/.style={line width=0.7pt, fill=dsAllFailFill, draw=dsAllFailEdge, opacity=0.8},
  dataset fallback/.style={line width=1.1pt, fill=white, draw=dsTimeoutFill, opacity=0.8},
}
\begin{axis}[
  width=\linewidth, height=6.5cm,
  xmode=log, ymode=log,
  xmin=13.7116, xmax=451311, ymin=0.77219, ymax=227.923,
  xtick={100,1000,10000,100000}, xticklabels={100,1k,10k,100k},
  ytick={1,2,3,5,10,20,50,100}, yticklabels={1,2,3,5,10,20,50,100}, yminorticks=false,
  axis x line*=bottom, axis y line*=left, axis line style={-, line width=0.6pt, draw=black!70},
  tick align=outside, major tick length=3pt, minor tick length=1.6pt, tick style={draw=black!70},
  tick label style={font=\scriptsize}, label style={font=\footnotesize},
  grid=major, major grid style={line width=0.3pt, draw=black!12},
  xlabel={number of vertices $|V|$}, ylabel={genus $g$},
  clip=false,
]
\addplot[only marks, mark=*, mark size=2pt, mark options={dataset succeeded}] coordinates {
  (1368,1)
  (1995,1)
  (2651,1)
  (2922,2)
  (3178,1)
  (3200,1)
  (4312,1)
  (5612,1)
  (6544,1)
  (9388,1)
  (10090,2)
  (10192,3)
  (10495,2)
  (12048,1)
  (12127,5)
  (12128,2)
  (12163,8)
  (12738,3)
  (12997,1)
  (13689,3)
  (14595,1)
  (14832,1)
  (16418,4)
  (17832,8)
  (21042,1)
  (23081,7)
  (23114,1)
  (23687,3)
  (24998,1)
  (26176,1)
  (26222,4)
  (28052,3)
  (29995,3)
  (30248,1)
  (30561,1)
  (31680,1)
  (34546,1)
  (38084,3)
  (40177,1)
  (43912,1)
  (55957,1)
};
\addplot[only marks, mark=*, mark size=2pt, mark options={dataset succeeded}] coordinates {
  (22,1)
  (148,1)
  (240,8)
  (278,1)
  (406,2)
  (654,1)
  (720,1)
  (786,9)
  (813,1)
  (884,9)
  (928,2)
  (988,9)
  (1194,7)
  (1198,7)
  (1210,5)
  (1288,3)
  (1298,1)
  (1300,2)
  (1336,7)
  (1434,7)
  (1464,1)
  (1625,8)
  (1788,1)
  (1910,6)
  (2065,1)
  (2159,2)
  (2328,21)
  (2336,6)
  (2715,5)
  (2843,2)
  (3298,2)
  (3668,24)
  (3970,5)
  (4241,3)
  (4268,3)
  (4530,6)
  (4776,28)
  (5000,8)
  (6388,3)
  (7045,1)
  (7171,11)
  (9136,1)
  (9640,1)
  (10019,2)
  (10274,6)
  (10318,10)
  (12097,1)
  (12653,51)
  (13063,1)
  (13533,1)
  (13775,1)
  (14156,81)
  (14596,9)
  (14806,6)
  (15070,4)
  (15387,7)
  (16543,4)
  (17056,3)
  (18641,7)
  (18908,9)
  (20018,4)
  (21211,6)
  (24243,1)
  (26034,9)
  (26100,5)
  (26980,2)
  (27186,3)
  (28577,1)
  (28806,2)
  (31591,1)
  (31644,3)
  (31868,3)
  (34921,1)
  (35242,1)
  (35363,1)
  (35625,1)
  (37574,1)
  (39233,9)
  (39785,17)
  (39852,5)
  (41888,6)
  (44657,10)
  (45674,9)
  (48104,2)
  (48514,1)
  (48668,4)
  (48998,1)
  (50000,1)
  (58952,5)
  (59706,3)
  (61013,2)
  (67436,7)
  (67770,5)
  (68976,5)
  (74796,5)
  (78708,3)
  (106281,22)
  (107960,4)
  (146305,1)
  (167330,25)
  (281281,3)
};
\addplot[only marks, mark=*, mark size=2pt, mark options={rotate=45, dataset succeeded}] coordinates {
  (448,1)
  (53939,1)
};
\addplot[only marks, mark=*, mark size=2pt, mark options={dataset succeeded}] coordinates {
  (308,1)
  (2080,1)
  (2304,1)
  (2353,2)
  (2915,2)
  (4358,1)
  (4800,1)
  (5344,1)
  (5544,2)
  (9847,3)
  (10183,1)
  (11421,4)
  (13464,1)
  (14396,3)
  (15279,1)
  (15564,1)
  (18578,1)
};
\addplot[only marks, mark=*, mark size=2pt, mark options={dataset succeeded}] coordinates {
  (108,1)
  (216,1)
  (310,1)
  (374,2)
  (482,1)
  (484,1)
  (554,1)
  (554,5)
  (802,1)
  (838,5)
  (852,1)
  (894,2)
  (923,5)
  (936,1)
  (944,1)
  (984,1)
  (990,1)
  (1016,1)
  (1024,1)
  (1030,1)
  (1034,1)
  (1122,1)
  (1128,1)
  (1159,2)
  (1169,1)
  (1251,1)
  (1317,1)
  (1328,3)
  (1364,1)
  (1506,1)
  (1693,5)
  (1741,1)
  (1941,1)
  (2032,3)
  (2161,1)
  (2187,4)
  (2202,2)
  (2210,2)
  (2248,1)
  (2265,1)
  (2268,1)
  (2320,1)
  (2534,1)
  (2702,12)
  (2820,1)
  (2820,1)
  (3495,2)
  (3669,2)
  (4026,2)
  (4028,2)
  (4045,2)
  (4381,2)
  (4545,1)
  (4752,1)
  (4907,5)
  (5000,4)
  (5024,1)
  (5341,8)
  (5574,2)
  (5695,1)
  (6450,21)
  (6908,1)
  (7600,13)
  (8014,2)
  (8052,3)
  (8301,6)
  (8413,1)
  (8814,2)
  (8868,5)
  (9317,3)
  (9513,9)
  (9544,5)
  (10044,1)
  (10211,7)
  (10976,1)
  (11061,2)
  (11524,1)
  (13704,7)
  (14682,2)
  (16110,2)
  (18664,3)
  (21439,1)
  (21918,3)
  (22900,17)
  (23428,2)
  (24141,10)
  (25207,7)
  (25417,5)
  (26656,1)
  (28712,1)
  (30639,1)
  (36315,1)
  (37229,2)
  (41492,7)
  (41888,34)
  (42465,3)
  (51472,3)
  (52248,9)
  (54507,4)
  (57000,11)
  (60440,3)
  (69446,10)
  (85084,3)
  (85962,3)
};
\addplot[only marks, mark=*, mark size=2pt, mark options={dataset onlywe}] coordinates {
  (496,3)
  (2963,1)
  (3396,7)
  (3897,2)
  (5154,2)
  (6162,4)
  (7538,6)
  (8860,6)
  (9585,8)
  (10771,10)
  (11176,5)
  (11339,9)
  (12501,4)
  (15319,6)
  (19931,12)
  (20133,3)
  (20659,2)
  (24992,5)
  (24994,4)
  (29211,2)
  (29419,10)
  (29715,12)
  (29750,3)
  (29965,1)
  (29966,2)
  (29973,9)
  (29981,5)
  (29991,1)
  (29991,5)
  (33952,3)
  (37159,3)
  (45095,4)
  (49957,22)
  (49986,8)
  (50484,3)
  (68742,4)
};
\addplot[only marks, mark=*, mark size=2pt, mark options={dataset onlywe}] coordinates {
  (212,9)
  (676,2)
  (1445,11)
  (1974,10)
  (2478,9)
  (2918,3)
  (4303,9)
  (13077,15)
  (13607,16)
  (15711,25)
  (29988,7)
  (30868,18)
  (32818,1)
  (49958,22)
  (57780,7)
  (65466,7)
  (126068,1)
};
\addplot[only marks, mark=*, mark size=2pt, mark options={rotate=45, dataset onlywe}] coordinates {
  (4268,1)
  (28564,119)
  (80371,1)
};
\addplot[only marks, mark=*, mark size=2pt, mark options={dataset timeout}] coordinates {
  (1828,64)
  (4808,100)
  (31240,176)
  (258863,15)
};
\addplot[only marks, mark=*, mark size=2pt, mark options={rotate=45, dataset timeout}] coordinates {
  (90136,7)
};
\addplot[only marks, mark=*, mark size=2pt, mark options={dataset allfail}] coordinates {
  (28664,65)
  (28940,36)
  (29822,48)
  (29957,22)
  (29968,17)
  (49888,57)
};
\addplot[only marks, mark=*, mark size=2pt, mark options={dataset allfail}] coordinates {
  (30062,133)
  (64149,78)
  (194722,133)
};
\addplot[only marks, mark=*, mark size=2pt, mark options={rotate=45, dataset fallback}] coordinates {
  (78524,2)
};
\end{axis}
\end{tikzpicture}
    \caption{All $336$ models by vertex count and genus, log-scale axes. Colors encode status after $20$ minutes:
        \legdot{legGrey}{legGrey}~we and at least one other method succeed,
        \legdot{legYellowFill}{legYellowEdge}~only we succeed,
        \legdot{legOrangeFill}{legOrangeEdge}~we time out and another method succeeds,
        \legdot[1.1pt]{white}{legOrangeFill}~we need the fallback and another method succeeds,
        \legdot{legRedFill}{legRedEdge}~all methods fail.}
    \label{fig:failure-chart}
\end{figure}

\begin{figure}[p]
    \centering
    \includegraphics[width=\textwidth]{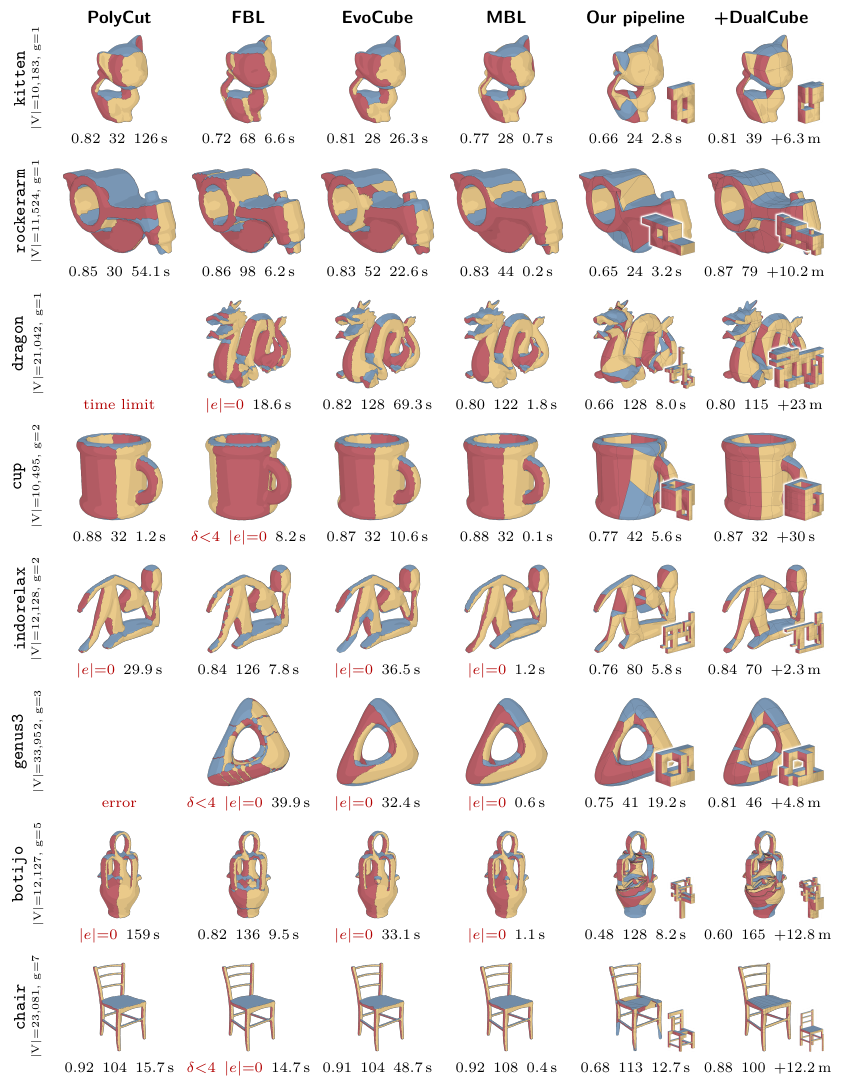}
    \caption{Polycube segmentations of representative models. Left: number of vertices~$|V|$ and genus~$g$. Under each model the fidelity, number of corners, and running time; the first two are replaced if the necessary conditions $\delta \geq 4$ and $|e| > 0$ fail. We show both the direct results of our pipeline and the result after improvement by \DualCube.}
    \label{fig:showcase}
\end{figure}

In Figure~\ref{fig:showcase} we show 8 different models of genus 1 up to 7 and their segmentations as computed by all methods, except for the naive one. For our method we also show the improvement via \DualCube. We assess the quality of the segmentations via two established metrics, namely \emph{fidelity} (the area-weighted average dot product between a triangle's normal and the axis of its label) and \emph{complexity} (the number of corners). We can observe that the results of our pipeline tend to have lower fidelity than those of the other methods. This is not surprising, given the minimalistic completion step in our pipeline. But since our solution is valid, we can use \DualCube for improvements. After these improvements our results in most cases are competitive with or even outperform the state-of-the-art. An exception in this showcase is \texttt{botijo}, a mesh on which only one other method succeeds. The loops computed by our method spiral too much for \DualCube to make any meaningful difference.

\section{Conclusion}\label{sec:conclusion}

We presented the first pipeline that is guaranteed to produce a valid polycube segmentation for meshes of arbitrary genus. Our adapted curve-skeleton algorithm usually finds a valid skeleton loop structure; we found one case where the (unimplemented) exponential-time fallback method is needed to guarantee a valid output. Nonetheless, our pipeline succeeds on far more meshes than existing methods, with comparable running time, and after improvement by \DualCube~\cite{snoep_robust_2025} its quality on some meshes is comparable and sometimes better.

\begin{figure}[H]
    \vspace{\baselineskip}
    \centering
    \newcommand{\hardcell}[4]{%
        \begin{subfigure}[t]{\dimexpr0.5\textwidth-0.5em}
            \parbox[c]{2.2em}{\centering\rotatebox{90}{\shortstack{\footnotesize\texttt{#2}\\\tiny $|V| = #3$, $g = #4$}}}%
            \parbox[c]{\dimexpr\linewidth-2.2em}{\includegraphics[width=\linewidth]{figures/failure/#1}}
        \end{subfigure}}
    \hardcell{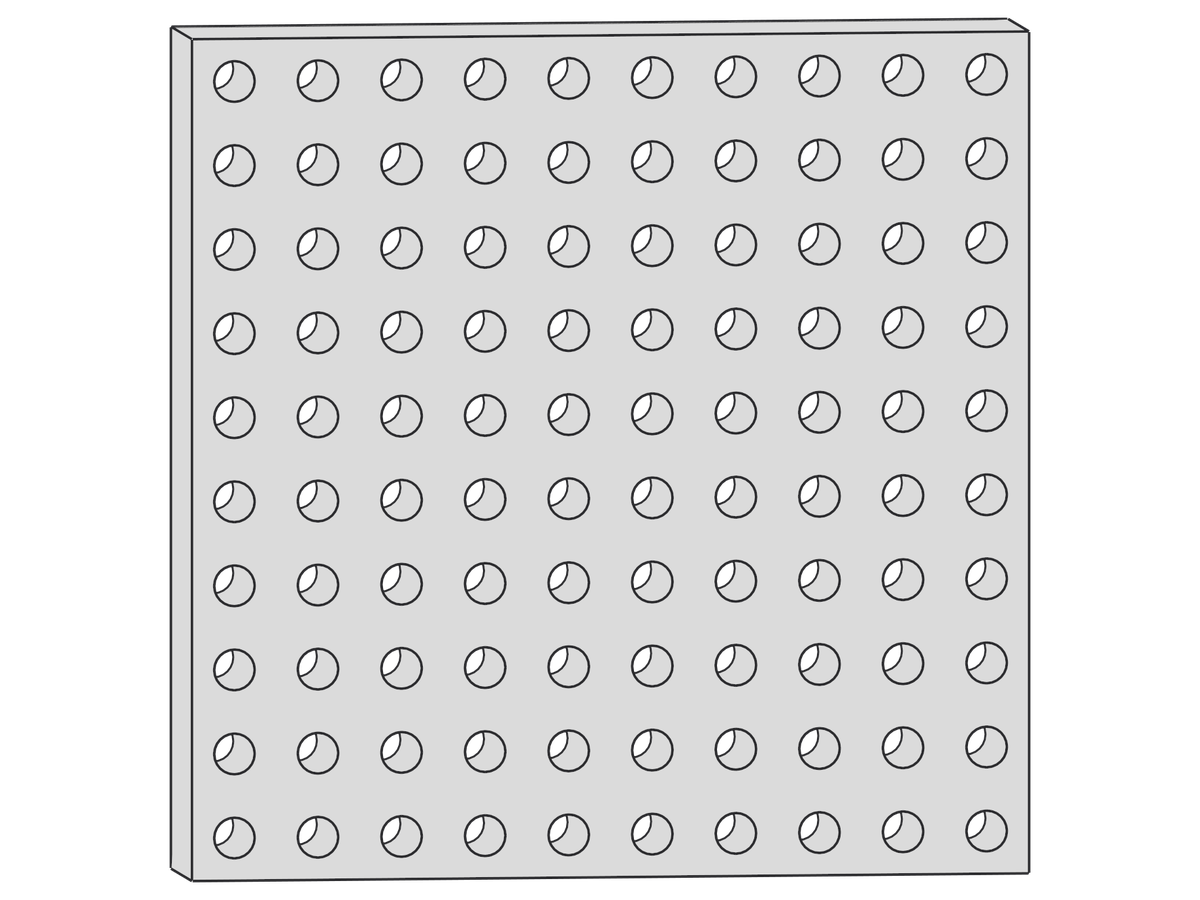}{holes10}{4{,}808}{100}\hfill
    \hardcell{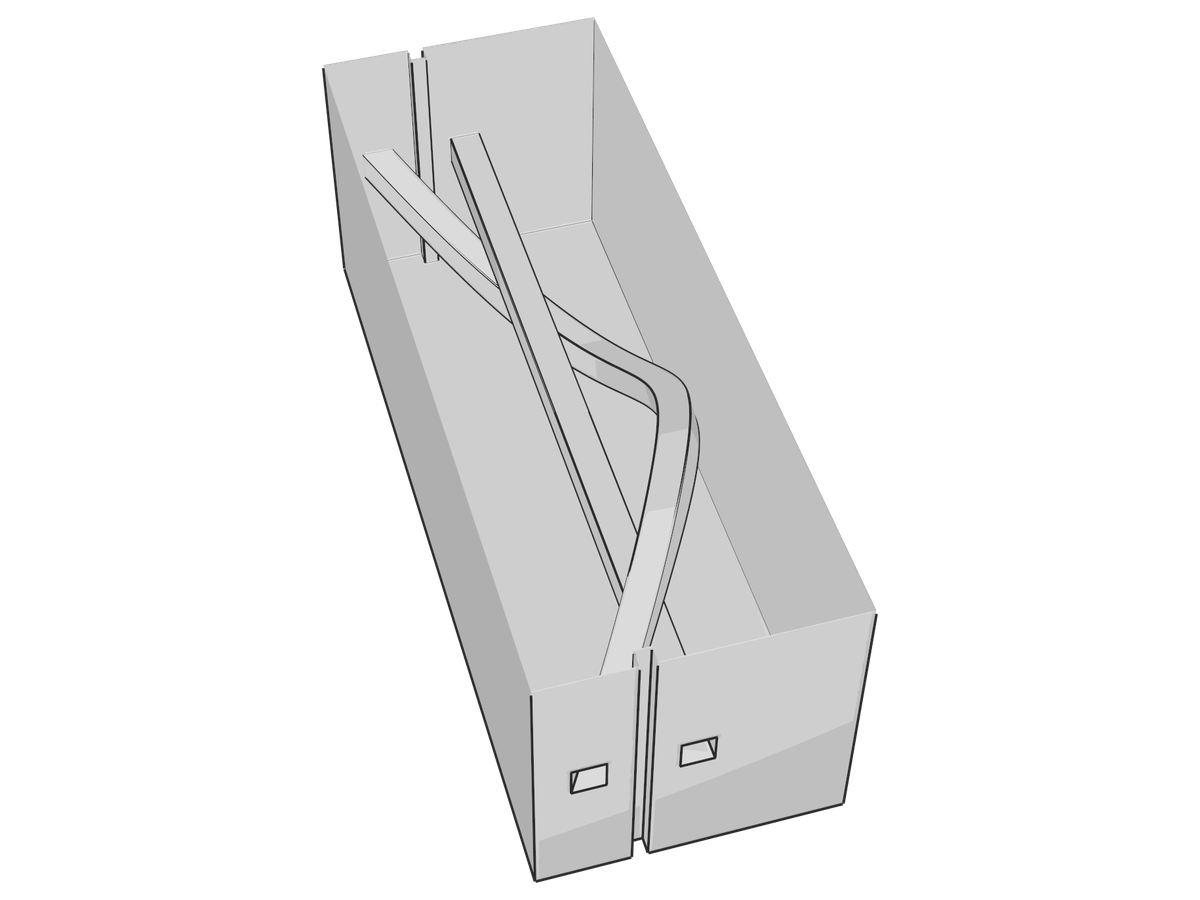}{twist}{78{,}524}{2}
    \caption{We reach the time limit on the left model, while all other methods succeed within $20$ minutes. The right model requires the exact fallback.}
    \label{fig:failure-hard}
\end{figure}

The skeletonization step of the pipeline is arguably the most crucial step: it is computationally the most expensive step, resulting in the most timeouts, and the computed skeleton loop structure has a strong influence on the quality of the final polycube loop structure. For the present pipeline we simply adapted an off-the-shelf curve-skeleton algorithm to compute skeleton loop structures. Although the algorithm works sufficiently well for most meshes, it sometimes cannot find geometrically meaningful loops or fails to find a cut system altogether. The algorithm fails on some meshes with complex geometric structure (e.g., \texttt{twist} in \cref{fig:failure-hard}), requiring long winding loops that the mesh contraction step failed to expose. Other methods succeed on this mesh, although we suspect that the polycube segmentations are invalid, despite passing our basic validity checks. However, our algorithm also fails on meshes with high genus that admit a relatively simple cut system (e.g., \texttt{holes10} in \cref{fig:failure-hard}). To improve the entire pipeline, it might therefore be worthwhile to devote significant effort to engineering a dedicated algorithm for the skeletonization step.

In some cases we also encounter problems in later steps of the pipeline. Specifically, the completion step can cause spiraling and twisting in the final polycube segmentation, making it hard for DualCube to untangle it in post-processing (\texttt{botijo} in \cref{fig:showcase}). We suspect that such problems are already created earlier in the pipeline, and may be alleviated by using more geometric information when finding the initial skeleton loops. 

\newpage

\bibliography{references}

@inproceedings{snoep_polycubes_2025,
  title     = {Polycubes via Dual Loops},
  booktitle = {Proceedings of the 2025 {SIAM} International Meshing Roundtable ({IMR})},
  publisher = {Society for Industrial and Applied Mathematics},
  author    = {Snoep, Maxim and Speckmann, Bettina and Verbeek, Kevin},
  pages     = {72--84},
  year      = {2025},
  doi       = {10.1137/1.9781611978575.7}
}

@article{snoep_robust_2025,
  title   = {Robust construction of polycube segmentations via dual loops},
  journal = {Computer Graphics Forum},
  author  = {Snoep, Maxim and Speckmann, Bettina and Verbeek, Kevin},
  volume  = {44},
  number  = {5},
  pages   = {e70195},
  year    = {2025},
  doi     = {10.1111/cgf.70195}
}

@inproceedings{snoep_multi-block_2026,
  title     = {Multi-block grids via polycubes},
  booktitle = {Research Notes of the {SIAM} International Meshing Roundtable Workshop ({IMR} 2026)},
  author    = {Snoep, Maxim and Janssen, Stevie-Ray and Speckmann, Bettina and Verbeek, Kevin},
  year      = {2026}
}

@article{au_skeleton_2008,
  title   = {Skeleton extraction by mesh contraction},
  journal = {ACM Transactions on Graphics},
  author  = {Au, Oscar Kin-Chung and Tai, Chiew-Lan and Chu, Hung-Kuo and Cohen-Or, Daniel and Lee, Tong-Yee},
  volume  = {27},
  number  = {3},
  pages   = {44:1--44:10},
  year    = {2008},
  doi     = {10.1145/1360612.1360643}
}

@article{jaco_algorithms_1995,
  title   = {Algorithms for the complete decomposition of a closed {$3$}-manifold},
  journal = {Illinois Journal of Mathematics},
  author  = {Jaco, William and Tollefson, Jeffrey L.},
  volume  = {39},
  number  = {3},
  pages   = {358--406},
  year    = {1995},
  doi     = {10.1215/ijm/1255986385}
}

@article{tetgen,
  title   = {{TetGen}, a {Delaunay}-based quality tetrahedral mesh generator},
  journal = {ACM Transactions on Mathematical Software},
  author  = {Si, Hang},
  volume  = {41},
  number  = {2},
  pages   = {11:1--11:36},
  year    = {2015},
  doi     = {10.1145/2629697}
}

@article{chazelle_triangulating_1990,
  title   = {Triangulating a nonconvex polytope},
  journal = {Discrete \& Computational Geometry},
  author  = {Chazelle, Bernard and Palios, Leonidas},
  volume  = {5},
  number  = {5},
  pages   = {505--526},
  year    = {1990},
  doi     = {10.1007/BF02187807}
}

@article{chambers_algorithms_2023,
  title   = {Algorithms for Contractibility of Compressed Curves on 3-Manifold Boundaries},
  journal = {Discrete \& Computational Geometry},
  author  = {Chambers, Erin Wolf and Lazarus, Francis and de Mesmay, Arnaud and Parsa, Salman},
  volume  = {70},
  number  = {2},
  pages   = {323--354},
  year    = {2023},
  doi     = {10.1007/s00454-022-00411-x}
}

@article{hass_size_2003,
  title   = {The size of spanning disks for polygonal curves},
  journal = {Discrete \& Computational Geometry},
  author  = {Hass, Joel and Snoeyink, Jack and Thurston, William P.},
  volume  = {29},
  number  = {1},
  pages   = {1--17},
  year    = {2003},
  doi     = {10.1007/s00454-002-2707-6}
}

@article{hass_computational_1999,
  title   = {The computational complexity of knot and link problems},
  journal = {Journal of the ACM},
  author  = {Hass, Joel and Lagarias, Jeffrey C. and Pippenger, Nicholas},
  volume  = {46},
  number  = {2},
  pages   = {185--211},
  year    = {1999},
  doi     = {10.1145/301970.301971}
}

@article{lackenby_efficient_2021,
  title   = {The efficient certification of knottedness and {Thurston} norm},
  journal = {Advances in Mathematics},
  author  = {Lackenby, Marc},
  volume  = {387},
  pages   = {107796},
  year    = {2021},
  doi     = {10.1016/j.aim.2021.107796}
}

@article{tarini_polycube-maps_2004,
  title   = {{PolyCube-Maps}},
  journal = {ACM Transactions on Graphics},
  author  = {Tarini, Marco and Hormann, Kai and Cignoni, Paolo and Montani, Claudio},
  volume  = {23},
  number  = {3},
  pages   = {853--860},
  year    = {2004},
  doi     = {10.1145/1015706.1015810}
}

@article{pietroni_hex-mesh_2023,
  title   = {Hex-mesh generation and processing: A survey},
  journal = {ACM Transactions on Graphics},
  author  = {Pietroni, Nico and Campen, Marcel and Sheffer, Alla and Cherchi, Gianmarco and Bommes, David and Gao, Xifeng and Scateni, Riccardo and Ledoux, Franck and Remacle, Jean-Fran{\c{c}}ois and Livesu, Marco},
  volume  = {42},
  number  = {2},
  pages   = {16:1--16:44},
  year    = {2023},
  doi     = {10.1145/3554920}
}

@inproceedings{eppstein_steinitz_2010,
  title     = {{Steinitz} theorems for orthogonal polyhedra},
  booktitle = {Proceedings of the 26th Annual Symposium on Computational Geometry ({SoCG})},
  author    = {Eppstein, David and Mumford, Elena},
  pages     = {429--438},
  year      = {2010},
  doi       = {10.1145/1810959.1811030}
}

@techreport{sokolov_fixing_2015,
  title       = {Fixing normal constraints for generation of polycubes},
  institution = {{LORIA}},
  author      = {Sokolov, Dmitry and Ray, Nicolas},
  year        = {2015},
  url         = {https://inria.hal.science/hal-01211408}
}

@inproceedings{mestrallet_limits_2023,
  title     = {Limits and prospects of polycube labelings},
  booktitle = {Research Notes of the {SIAM} International Meshing Roundtable Workshop ({IMR} 2023)},
  author    = {Mestrallet, S{\'e}bastien and Protais, Fran{\c{c}}ois and Bourcier, Christophe and Ledoux, Franck},
  year      = {2023},
}

@inproceedings{biedl_when_2004,
  title     = {When can a graph form an orthogonal polyhedron?},
  booktitle = {Proceedings of the 16th Canadian Conference on Computational Geometry ({CCCG})},
  author    = {Biedl, Therese and Gen{\c{c}}, Burkay},
  pages     = {53--56},
  year      = {2004}
}

@article{baumeister_how_2023,
  title   = {How close is a quad mesh to a polycube?},
  journal = {Computational Geometry},
  author  = {Baumeister, Markus and Kobbelt, Leif},
  volume  = {111},
  pages   = {101978},
  year    = {2023},
  doi     = {10.1016/j.comgeo.2022.101978}
}

@incollection{barequet_polyominoes_2017,
  title     = {Polyominoes},
  booktitle = {Handbook of Discrete and Computational Geometry},
  edition   = {3},
  publisher = {CRC Press},
  address   = {Boca Raton, FL},
  author    = {Barequet, Gill and Golomb, Solomon W. and Klarner, David A.},
  editor    = {Goodman, Jacob E. and O'Rourke, Joseph and T{\'o}th, Csaba D.},
  year      = {2017},
  chapter   = {14}
}

@article{dumery_evocube_2022,
  title   = {{Evocube}: A genetic labelling framework for polycube-maps},
  journal = {Computer Graphics Forum},
  author  = {Dumery, Corentin and Protais, Fran{\c{c}}ois and Mestrallet, S{\'e}bastien and Bourcier, Christophe and Ledoux, Franck},
  volume  = {41},
  number  = {6},
  pages   = {467--479},
  year    = {2022},
  doi     = {10.1111/cgf.14649}
}

@article{livesu_polycut_2013,
  title   = {{PolyCut}: Monotone graph-cuts for polycube base-complex construction},
  journal = {ACM Transactions on Graphics},
  author  = {Livesu, Marco and Vining, Nicholas and Sheffer, Alla and Gregson, James and Scateni, Riccardo},
  volume  = {32},
  number  = {6},
  pages   = {171:1--171:12},
  year    = {2013},
  doi     = {10.1145/2508363.2508388}
}

@inproceedings{mestrallet_validity-first_2025,
  title     = {Validity-first automatic polycube labeling for {CAD} models},
  booktitle = {Proceedings of the 2025 {SIAM} International Meshing Roundtable ({IMR})},
  author    = {Mestrallet, S{\'e}bastien and Bourcier, Christophe and Ledoux, Franck},
  pages     = {85--98},
  year      = {2025},
  doi       = {10.1137/1.9781611978575.8}
}

@article{fu_efficient_2016,
  title   = {Efficient volumetric {PolyCube}-map construction},
  journal = {Computer Graphics Forum},
  author  = {Fu, Xiao-Ming and Bai, Chong-Yang and Liu, Yang},
  volume  = {35},
  number  = {7},
  pages   = {97--106},
  year    = {2016},
  doi     = {10.1111/cgf.13007}
}

@article{patrignani_complexity_2008,
  title   = {Complexity results for three-dimensional orthogonal graph drawing},
  journal = {Journal of Discrete Algorithms},
  author  = {Patrignani, Maurizio},
  volume  = {6},
  number  = {1},
  pages   = {140--161},
  year    = {2008},
  doi     = {10.1016/j.jda.2006.06.002}
}

@article{eades_three-dimensional_2000,
  title   = {Three-dimensional orthogonal graph drawing algorithms},
  journal = {Discrete Applied Mathematics},
  author  = {Eades, Peter and Symvonis, Antonios and Whitesides, Sue},
  volume  = {103},
  number  = {1--3},
  pages   = {55--87},
  year    = {2000},
  doi     = {10.1016/S0166-218X(00)00172-4}
}

@inproceedings{eppstein_topology_2009,
  title     = {The topology of bendless three-dimensional orthogonal graph drawing},
  booktitle = {Graph Drawing (GD 2008)},
  series    = {Lecture Notes in Computer Science},
  volume    = {5417},
  publisher = {Springer},
  author    = {Eppstein, David},
  pages     = {78--89},
  year      = {2009},
  doi       = {10.1007/978-3-642-00219-9_9}
}

@article{hinderink_diskscissors_2026,
  title   = {{DiskScissors}: Cutting Arbitrary-Topology Solids for Bijective Mapping},
  journal = {Computer Graphics Forum},
  author  = {Hinderink, Steffen and Campen, Marcel},
  volume  = {45},
  number  = {2},
  pages   = {e70379},
  year    = {2026},
  doi     = {10.1111/cgf.70379}
}

@article{cornea_curve-skeleton_2007,
  title   = {Curve-skeleton properties, applications, and algorithms},
  journal = {IEEE Transactions on Visualization and Computer Graphics},
  author  = {Cornea, Nicu D. and Silver, Deborah and Min, Patrick},
  volume  = {13},
  number  = {3},
  pages   = {530--548},
  year    = {2007},
  doi     = {10.1109/TVCG.2007.1002}
}

@article{tagliasacchi_3d_2016,
  title   = {{3D} skeletons: A state-of-the-art report},
  journal = {Computer Graphics Forum},
  author  = {Tagliasacchi, Andrea and Delame, Thomas and Spagnuolo, Michela and Amenta, Nina and Telea, Alexandru},
  volume  = {35},
  number  = {2},
  pages   = {573--597},
  year    = {2016},
  doi     = {10.1111/cgf.12865}
}

@inproceedings{lin_automatic_2008,
  author    = {Lin, Juncong and Jin, Xiaogang and Fan, Zhengwen and Wang, Charlie C. L.},
  title     = {Automatic {PolyCube}-Maps},
  booktitle = {Advances in Geometric Modeling and Processing (GMP)},
  series    = {Lecture Notes in Computer Science},
  volume    = {4975},
  publisher = {Springer},
  pages     = {3--16},
  year      = {2008},
  doi       = {10.1007/978-3-540-79246-8_1}
}

@article{he_divide-and-conquer_2009,
  author  = {He, Ying and Wang, Hongyu and Fu, Chi-Wing and Qin, Hong},
  title   = {A Divide-and-Conquer Approach for Automatic Polycube Map Construction},
  journal = {Computers \& Graphics},
  volume  = {33},
  number  = {3},
  pages   = {369--380},
  year    = {2009},
  doi     = {10.1016/j.cag.2009.03.024}
}

@article{gregson_all-hex_2011,
  author  = {Gregson, James and Sheffer, Alla and Zhang, Eugene},
  title   = {All-Hex Mesh Generation via Volumetric {PolyCube} Deformation},
  journal = {Computer Graphics Forum},
  volume  = {30},
  number  = {5},
  pages   = {1407--1416},
  year    = {2011},
  doi     = {10.1111/j.1467-8659.2011.02015.x}
}

@article{huang_l1-based_2014,
  author  = {Huang, Jin and Jiang, Tengfei and Shi, Zeyun and Tong, Yiying and Bao, Hujun and Desbrun, Mathieu},
  title   = {$\ell_1$-Based Construction of Polycube Maps from Complex Shapes},
  journal = {ACM Transactions on Graphics},
  volume  = {33},
  number  = {3},
  pages   = {25:1--25:11},
  year    = {2014},
  doi     = {10.1145/2602141}
}

@article{yu_optimizing_2014,
  author  = {Yu, Wuyi and Zhang, Kang and Wan, Shenghua and Li, Xin},
  title   = {Optimizing Polycube Domain Construction for Hexahedral Remeshing},
  journal = {Computer-Aided Design},
  volume  = {46},
  pages   = {58--68},
  year    = {2014},
  doi     = {10.1016/j.cad.2013.08.018}
}

@article{yang_computing_2019,
  author  = {Yang, Yang and Fu, Xiao-Ming and Liu, Ligang},
  title   = {Computing Surface {PolyCube}-Maps by Constrained Voxelization},
  journal = {Computer Graphics Forum},
  volume  = {38},
  number  = {7},
  pages   = {299--309},
  year    = {2019},
  doi     = {10.1111/cgf.13838}
}

@article{dey_topology_1998,
  title   = {Topology preserving edge contraction},
  journal = {Publications de l'Institut Math{\'e}matique (Beograd) (N.S.)},
  author  = {Dey, Tamal K. and Edelsbrunner, Herbert and Guha, Sumanta and Nekhayev, Dmitry V.},
  volume  = {66(80)},
  pages   = {23--45},
  year    = {1999}
}

@inproceedings{biedl_cauchys_2009,
  title     = {{Cauchy's} theorem for orthogonal polyhedra of genus 0},
  booktitle = {Proceedings of the 17th European Symposium on Algorithms ({ESA})},
  series    = {Lecture Notes in Computer Science},
  volume    = {5757},
  publisher = {Springer},
  author    = {Biedl, Therese and Gen{\c{c}}, Burkay},
  pages     = {71--82},
  year      = {2009},
  doi       = {10.1007/978-3-642-04128-0_7}
}

@article{he_high-connectivity_2026,
  title   = {High-connectivity polycube-maps: Solvable space expansion through validity-augmented topological conditions},
  journal = {Computer-Aided Design},
  author  = {He, Lu and Lei, Na and Wang, Ziliang and Wang, Chen and Zheng, Xiaopeng and Luo, Zhongxuan},
  volume  = {191},
  pages   = {103972},
  year    = {2026},
  doi     = {10.1016/j.cad.2025.103972}
}

@article{zhao_polycube_2019,
  title   = {Polycube shape space},
  journal = {Computer Graphics Forum},
  author  = {Zhao, Hui and Li, Xuan and Wang, Wencheng and Wang, Xiaoling and Wang, Shaodong and Lei, Na and Gu, Xianfeng},
  volume  = {38},
  number  = {7},
  pages   = {311--322},
  year    = {2019},
  doi     = {10.1111/cgf.13839}
}

@article{orourke_computational_1988,
  title   = {The Computational Geometry Column \#4},
  author  = {O'Rourke, Joseph},
  journal = {ACM SIGGRAPH Computer Graphics},
  volume  = {22},
  number  = {2},
  pages   = {111--112},
  year    = {1988},
  doi     = {10.1145/47824.996895}
}

\section*{AI statement}
All theoretical results were constructed and proven by the authors without assistance by AI. Furthermore, the paper was written in its entirety by the authors without assistance by AI. The implementation was assisted by Claude Opus 5.5 and Claude Fable 5.1. 

\newpage
\appendix

\section{Omitted proofs}\label{app:proofs}

\cyclerank*
\begin{proof}
First, although the skeleton loops may not follow the edges of $\M$, we can easily add edges to $\M$ and triangulate the result to ensure that all skeleton loops follow the edges of $\M$. This refinement does not change the genus of $\M$ or the structure of $S$. As a result, every loop region $R_v$ is a proper triangular mesh (with boundary). 
Note that a skeleton $S$ of $\M$ must be connected, since $\M$ is connected: as there is a path between any two points on $\M$, they must be in the same loop region, or the path must cross a sequence of skeleton loops corresponding to edges of $S$.
We can apply the inclusion-exclusion principle of the Euler characteristic to the partitioning of $\M$ to obtain: $\chi(\M)=\sum_{v\in V(S)}\chi(R_v)-\sum_{e\in E(S)}\chi(\ell_e)$. Each region $R_v$ is genus 0 by definition, so its Euler characteristic is $\chi(R_v)=2-\deg(v)$. Furthermore, each loop is topologically equivalent to a circle, so we get that $\chi(\ell_e)=0$. Thus, we obtain via the handshake lemma that 
\[
\chi(\M)=2-2g=\sum_{v\in V(S)}(2-\deg(v))=2|V(S)| - 2|E(S)|.
\]
Simplifying further, this gives us $g = |E(S)| - |V(S)| + 1$. As the latter is equal to the cycle rank of a connected graph, this completes the proof.
\end{proof}

\begin{restatable}{lemma}{split}\label{lemma:split}
    Let $\K$ be a skeleton loop structure on $\M$ bounding some handlebody $\V$, and let $\ell$ be a loop in the interior of a loop region $R_v$, disjoint from $\K$. Then $\K\cup\{\ell\}$ is also a skeleton loop structure on $\M$.
\end{restatable}
\begin{proof}
As $R_v$ is a planar surface, $\ell$ separates it into two planar surfaces. Furthermore, by construction of $\K$, we can complete $R_v$ to a sphere by adding disjoint disks in $\V$ corresponding to the skeleton loops bounding $R_v$. This sphere bounds a ball in $\V$, and since $\ell$ is on the boundary of this ball, it is volume-contractible in $\V$.
\end{proof}

\begin{restatable}{lemma}{merge}\label{lemma:merge}
    Let $\K$ be a skeleton loop structure on $\M$ with corresponding skeleton $S$, and let $\ell_e\in\K$. Then $\K\setminus\{\ell_e\}$ is also a skeleton loop structure on $\M$ iff $e$ is not a self-loop in $S$.
\end{restatable}
\begin{proof}
First assume that $e$ is not a self-loop, and let $R_u$ and $R_v$ be the loop regions on either side of $\ell_e$. We only need to show that the resulting loop region $R_w$ (obtained by merging $R_u$ and $R_v$) is a planar surface, as all other properties of a skeleton loop structure clearly still hold. Since $w$ is the contraction of $u$ and $v$, we have that $\deg(w) = (\deg(u) - 1) + (\deg(v) - 1)$. Using the inclusion-exclusion principle of the Euler characteristic, we get that 
\[
\chi(R_w) = \chi(R_u) + \chi(R_v) - \chi(\ell_e) = (2 - \deg(u)) + (2 - \deg(v)) = 2 - \deg(w).
\]
Thus, $R_w$ must be a planar surface. 

If $e$ is a self-loop, then the same loop region $R_v$ is on both sides of $\ell_e$. Let $R_w$ be the loop region after removing $\ell_e$. Then $\deg(w) = \deg(v) - 2$ and $\chi(R_w) = \chi(R_v)$, which implies that $\chi(R_w) = 2 - \deg(v) = -\deg(w)$. But that means that the genus of $R_w$ is $1$.
\end{proof}

\realization*
\begin{proof}
    In every orthogonal realization $d$, an edge $e = u \to v$ with axis $\alpha$ is a segment that leaves $u$ in direction $+\alpha$ and $v$ in direction $-\alpha$, that is, in the direction of the port it occupies. Two axis-parallel segments that share an endpoint meet only in that endpoint if and only if they leave it in different directions. Hence $d$ is locally injective if and only if no two edges occupy the same port of a node, and it remains to show that an orthogonal realization exists if and only if the level graphs are acyclic.

    Let $d$ be such a map. For any axis $\alpha \in \xyz$, all nodes in one class of $G_\alpha$ are $\alpha$-aligned, and hence have the same $\alpha$-coordinate, and an arc from $[u]_\alpha$ to $[v]_\alpha$ implies $d_\alpha(u)<d_\alpha(v)$. Hence, $G_\alpha$ is acyclic.

    Conversely, assume the level graphs are acyclic. For every axis $\alpha$, take a topological order of $G_\alpha$, and assign to all nodes in $[v]_\alpha$ the index of $[v]_\alpha$ in this order as their $\alpha$-coordinate. An edge $u\to v$ with axis $\alpha$ is an arc of $G_\alpha$, so $d_\alpha(u)<d_\alpha(v)$, and $u$ and $v$ are $\beta$-aligned for every other axis $\beta$, so $d_\beta(u)=d_\beta(v)$.
\end{proof}

\cycleclosing*
\begin{proof}
Let $G_X, G_Y, G_Z$ be the level graphs of $G$ with labeling $\labeling$; they are acyclic by Lemma~\ref{lemma:realization}. We add a path $\pi(u, v)$ of $k \leq 5$ edges with labels $\Delta_1, \dots, \Delta_k \in \axes$, where $\Delta_i$ is the label of the $i$-th edge read from $u$ to $v$, and whose interior nodes are new. Let $G_\alpha'$ be the level graph for axis $\alpha$ after adding $\pi(u, v)$.

The first edge takes port $\Delta_1$ at $u$ and the last edge takes port $-\Delta_k$ at $v$. An interior node takes ports $-\Delta_i$ and $\Delta_{i+1}$, which differ if consecutive labels lie on different axes; we always choose them so. As $u$ and $v$ have degree at most~$5$, they have free ports $p_u$ and $p_v$. We take $\Delta_1 = p_u$ and $\Delta_k = -p_v$, and show how to choose the labels in between.

Consider an axis $\alpha \in \xyz$. For two $\alpha$-classes, we write $[x]_\alpha < [y]_\alpha$ if $G_\alpha$ has a directed path from $[x]_\alpha$ to $[y]_\alpha$. As $G_\alpha$ is acyclic, exactly one of $[u]_\alpha < [v]_\alpha$, $[u]_\alpha > [v]_\alpha$ and $[u]_\alpha = [v]_\alpha$ holds, or none of them, in which case $[u]_\alpha$ and $[v]_\alpha$ are \emph{incomparable}.

Read from $u$ to $v$, an edge of $\pi(u, v)$ from $x$ to $y$ labeled $+\alpha$ adds the arc $[x]_\alpha \to [y]_\alpha$ to $G_\alpha$, one labeled $-\alpha$ adds the arc $[y]_\alpha \to [x]_\alpha$, and an edge with another label merges $[x]_\alpha$ and $[y]_\alpha$. So if all $\alpha$-edges of $\pi(u, v)$ are labeled $+\alpha$, their arcs form a directed path from $[u]_\alpha$ to $[v]_\alpha$, and $\pi(u, v)$ adds $[u]_\alpha < [v]_\alpha$. If they are all labeled $-\alpha$, it adds $[u]_\alpha > [v]_\alpha$. If there are none, it merges $[u]_\alpha$ and $[v]_\alpha$, so it adds $[u]_\alpha = [v]_\alpha$. If there are edges of both signs, the arcs change direction along the path, and as the nodes in between are new, $\pi(u, v)$ adds no relation between $[u]_\alpha$ and $[v]_\alpha$. The level graph $G_\alpha'$ is acyclic exactly if the added relation does not contradict the one $G_\alpha$ already has. This gives four cases:

\begin{description}
    \item[Case 1:] $[u]_\alpha < [v]_\alpha$. We can add only $+\alpha$-edges, or edges of both signs.
    \item[Case 2:] $[u]_\alpha > [v]_\alpha$. We can add only $-\alpha$-edges, or edges of both signs.
    \item[Case 3:] $[u]_\alpha$ and $[v]_\alpha$ are incomparable. We can add zero $\alpha$-edges, add only $+\alpha$-edges, only $-\alpha$-edges, or edges of both signs.
    \item[Case 4:] $[u]_\alpha = [v]_\alpha$. We can add zero $\alpha$-edges, or edges of both signs.
\end{description}

In all cases, $\alpha$-edges of both signs are allowed. So a path that contains both signs of every axis always works, but it may need up to seven edges. To find a path of at most five edges, we fix one sign per axis. For an axis $\alpha$, let $\alpha_{uv} = +\alpha$ in Case~1, $\alpha_{uv} = -\alpha$ in Case~2, and $\alpha_{uv} = +\alpha$ in Case~3 ($-\alpha$ would also work). In Case~4, we add either no $\alpha$-edges or $\alpha$-edges of both signs. We now choose the labels in between, depending on the axes of the free ports:

\begin{description}
    \item[Ports on different axes.] Let $\beta$ be the axis of $p_u$, $\gamma$ the axis of $p_v$, and $\alpha$ the third axis. We use the labels $p_u, p_v, \alpha_{uv}, -p_u, -p_v$ in this order, where $\alpha_{uv}$ is omitted if $\alpha$ is in Case~4. This gives five or four edges, and consecutive labels lie on different axes. Axes $\beta$ and $\gamma$ get edges of both signs, and axis $\alpha$ gets a single $\alpha_{uv}$-edge, or no edges in Case~4. So the path is allowed for all three axes.

    \item[Ports on the same axis.] Let $\alpha$ be the axis of $p_u$ and $p_v$, and $\beta, \gamma$ the other two axes. We use the labels $p_u, \Delta_2, -p_u, \Delta_4, -p_v$ in this order, with $\Delta_2, \Delta_4 \in \{\pm\beta, \pm\gamma\}$, so consecutive labels lie on different axes and $\alpha$ gets edges of both signs. We choose $\Delta_2, \Delta_4$ as follows:
    \begin{itemize}
        \item $\beta$ and $\gamma$ both not in Case~4: $\Delta_2 = \beta_{uv}$ and $\Delta_4 = \gamma_{uv}$;
        \item only $\beta$ in Case~4: $\Delta_2 = \Delta_4 = \gamma_{uv}$, so $\beta$ gets no edges;
        \item only $\gamma$ in Case~4: $\Delta_2 = \Delta_4 = \beta_{uv}$, so $\gamma$ gets no edges;
        \item $\beta$ and $\gamma$ both in Case~4: $\Delta_2 = -\beta$ and $\Delta_4 = +\beta$, so $\beta$ gets both signs and $\gamma$ no edges.
    \end{itemize}
\end{description}

\noindent
In each choice, an axis outside Case~4 gets only edges labeled $\beta_{uv}$ or $\gamma_{uv}$, and an axis in Case~4 gets no edges or edges of both signs. So the path is allowed for all three axes. In both cases, the ports are respected and all level graphs $G_X', G_Y', G_Z'$ are acyclic, so the extended labeling is valid by Lemma~\ref{lemma:realization}. The path has at most five edges.

The bound of five edges is tight. Let $G$ consist of an edge from $u$ to $v$ labeled $+Z$, and connect $u$ to four new nodes of degree~$1$ by edges labeled $-X, \pm Y, -Z$, and $v$ to four new nodes of degree~$1$ by edges labeled $\pm X, -Y, +Z$. This labeling is valid, $u$ has only the free port $+X$ and $v$ only the free port $+Y$, and $[u]_X = [v]_X$, $[u]_Y = [v]_Y$ and $[u]_Z < [v]_Z$. So $\pi(u, v)$ starts with $+X$ and ends with $-Y$. As $X$ and $Y$ are in Case~4, the path also needs $-X$ and $+Y$, and as $Z$ is in Case~1, it needs a $+Z$-edge. Hence $\pi(u, v)$ has at least five edges.
\end{proof}

\loopaddition*
\begin{proof}

To construct the corresponding loop $\ell_\M$ on $\M$, we add loop segments one at a time, matching the endpoints of the loop segments. We show that the mapping between the constructed loop segments and their counterparts in $\LS_\Q$ can still be extended to a homeomorphism, and hence that $\LS_\M \cup \{\ell_\M\}$ is again compatible with $\LS_\Q$.

Now assume that we want to route a loop segment $s_\M$ inside some loop region $R_\M$ on $\M$ (of $\LS_\M$ together with the loop segments routed so far) to match a loop segment $s_\Q$. Let $R_\Q$ be the corresponding region on $\Q$ homeomorphic to $R_\M$. We assume that the endpoints of $s_\Q$ lie on the boundary of $R_\Q$, so $s_\Q$ may actually consist of multiple consecutive loop segments of $\ell_\Q$ in $\LS_\Q$. Thus, these boundary segments containing the endpoints must also correspond to boundary segments of $R_\M$.
Assume that the endpoints $a$ and $b$ of $s_\M$ are already prescribed; otherwise, we can choose any point on the respective boundary segments. As $R_\M$ is a connected subsurface of a loop region of $\OK \subseteq \LS_\M$, it is a planar surface with $k$ boundary components. If $R_\M$ is a disk ($k = 1$), then we can simply route $s_\M$ along any path from $a$ to $b$ in $R_\M$. We can adapt the homeomorphism between $R_\M$ and $R_\Q$ to map $s_\M$ to $s_\Q$. By construction, the boundary segments of $R_\M$ left of $s_\M$ must match the boundary segments of $R_\Q$ left of $s_\Q$ and the same holds for the right sides of $s_\M$ and $s_\Q$. Thus, adding the loop segment $s_\M$ does not break compatibility.

If $R_\M$ has multiple boundary components ($k > 1$), then we distinguish two cases. If $a$ and $b$ lie on different boundary components of $R_\M$, then we can again route $s_\M$ along any path from $a$ to $b$ in $R_\M$: the segment $s_\M$ does not disconnect $R_\M$, so we preserve compatibility by adapting the homeomorphism between $R_\M$ and $R_\Q$ to map $s_\M$ to $s_\Q$. If $a$ and $b$ are on the same boundary component $B$ of $R_\M$, then adding $s_\M$ will disconnect $R_\M$ into two pieces. We must ensure that each piece of $R_\M$ contains the correct subset of boundary components, as prescribed by $s_\Q$. We can achieve this as follows. Let $\mathcal{B}_l$ and $\mathcal{B}_r$ be the subsets of boundary components of $R_\M$ that must be left and right from $s_\M$, respectively. The two endpoints $a$ and $b$ split the remaining boundary component $B$ into two parts $B_l$ and $B_r$, one on the left and one on the right of $s_\M$. We now compute shortest paths in $R_\M$ that connect the boundary components in $\mathcal{B}_l \cup \{B_l\}$ into a spanning tree. We do the same for $\mathcal{B}_r \cup \{B_r\}$. We compute each connecting path in $R_\M$ cut along the previous ones, so that all connecting paths are pairwise disjoint. As every connecting path joins two different boundary components, cutting $R_\M$ along all of them gives a connected planar surface with a single boundary component, that is, a disk $D$. Its boundary runs from $a$ to $b$ along $B_l$, $\mathcal{B}_l$ and their connecting paths, and back along $B_r$, $\mathcal{B}_r$ and their connecting paths. Finally, we route $s_\M$ along any path from $a$ to $b$ in $D$, that is, in $R_\M$ without crossing any of the connecting paths. Observe that any path in $R_\M$ between $a$ and $b$ that would put one of the boundary components on the wrong side of it would have to cross one of the connecting paths. Thus, using the same arguments as above, adding the loop segment $s_\M$ does not break compatibility. 
\end{proof}

\section{Skeletonization details}\label{app:skeleton-details}

We briefly explain the curve-skeleton method of Au et al.~\cite{au_skeleton_2008}, show why it fails for our purpose, and describe our modifications. The method has two main steps (see \cref{fig:au-skeletons}):

\begin{description}
    \item[Contraction] The mesh is iteratively shrunk by Laplacian smoothing: every vertex is pulled toward the center of its neighbors. We adopt this step unchanged.

    \item[Surgery] The contracted mesh is reduced by edge collapses until no face is left, which results in a graph. A condition on each collapse maintains the topological correspondence with the input surface. This condition is sufficient but not necessary, and it is so strict that the surgery gets \emph{stuck} on every mesh of genus $g \geq 1$.
\end{description}

\subsection{Original surgery}

Surgery collapses edges of the contracted mesh until no face is left. A collapse merges the two endpoints of an edge, so each vertex of the \emph{current} mesh represents the set of original vertices merged into it. We call the corresponding region of the vertex on~$\M$ its \emph{patch}. During surgery, if two vertices are edge-adjacent, it means their patches share a boundary. Any face is triangular, and a face $(u,v,w)$ means that the patches of $u$, $v$, and $w$ meet in a point. When no faces are left, no three patches meet, which means all boundaries are disjoint simple cycles.

To maintain topological correspondence, the cycle rank of the final graph must equal the genus~$g$ of the input mesh, so no collapse may close a tunnel. Therefore, an edge $\{u, v\}$ may only be collapsed if, for every common neighbor~$w$ of $u$ and~$v$, the face $(u, v, w)$ exists in the current mesh.

\mpar{Why surgery always gets stuck}
On a closed triangle mesh other than a tetrahedron, the condition is equivalent to the link condition of Dey et al.~\cite{dey_topology_1998}, which holds exactly for the collapses that preserve the surface up to homeomorphism. In particular, it forbids every collapse that degenerates the surface, which is needed to reduce it to a graph. Hence, on a mesh of genus $g \geq 1$, the surgery ends in an \emph{irreducible} triangulation of the same surface, which still has faces~\cite{dey_topology_1998}: it gets stuck. On genus~$0$, the only irreducible triangulation is the tetrahedron, on which the condition does allow collapses. The tetrahedron collapses to a triangle, with surgery ending in a single edge, which oversimplifies the skeleton.

\subsection{Adapted surgery}
We adapt the surgery such that yields valid skeleton loop structure. We keep the contraction step and the order of the collapses, but change three things. First, we represent patches by their boundaries instead of their vertex sets, which allows finer control over which boundaries are removed in a merge. Second, we replace the collapse condition with a more permissive one that directly forbids closing a tunnel, instead of preserving the whole surface. Third, since the adapted surgery can still get stuck, we add a rescue step based on edge flips.

\mpar{Representation}
The original surgery represents each patch by its vertex set, so the current mesh has at most one edge between two patches. Two patches that share several boundaries must therefore remove all of them at once when they merge. Merging along two boundaries creates a new loop around a handle, which is why the original condition must be so strict. Instead, we explicitly track each boundary segment, and leave vertex ownership implicit. The current mesh then becomes a multigraph: every boundary segment is an edge, so two patches that share several boundaries are joined by parallel edges, and a patch that meets itself along a boundary has a self-loop.

\mpar{Invariant}
We try to maintain the invariant that every loop in every patch is volume-contractible. Initially, every patch is a disk, so this holds. Collapsing an edge between two distinct patches $P$ and $Q$ glues them along a single connected boundary~$s$. Any loop~$\ell$ in $P \cup Q$ crosses~$s$ finitely often, and between consecutive crossings it lies in $P$ or in~$Q$. Since $s$ is connected, we can close each such piece by a path along~$s$ back to its start. Then $\ell$ can be deformed into these closed loops traversed one after another, since each added path along~$s$ is traversed once in each direction. Each of these loops lies in $P$ or in~$Q$. So if all loops in $P$ and $Q$ are volume-contractible, we can shrink them to a point in~$\V$ one by one, and $\ell$ is volume-contractible too. Hence, such collapses maintain the invariant and are allowed.

Collapsing a self-loop makes a patch meet itself and creates a new loop. If the patch wraps around the tube of a handle, this loop is volume-contractible, but if it wraps around a tunnel, it is not. We allow a self-loop collapse only if the new loop is volume-contractible. Deciding whether a loop~$\ell$ is volume-contractible, i.e., null-homotopic in~$\V$, is difficult~\cite{chambers_algorithms_2023}. Instead, we check whether $\ell$ is null-homologous in~$\V$, i.e., whether it bounds some surface in~$\V$. This takes polynomial time using integer homology. Every volume-contractible loop is null-homologous, but not conversely, so the method may result in loops that are not volume-contractible, and the invariant may break. We therefore certify all loops afterwards.

\mpar{Why surgery still (sometimes) gets stuck}
Unfortunately, the surgery can reach a state where there are still faces left, but no collapse is allowed per our conditions. In our experiments, this happens on $39$ of the total $336$ meshes. With the edge flips described below, only $1$ model remains stuck.

When stuck, the current mesh has a single vertex, all edges are self-loops, and at least two faces are left, as every face has three sides and every edge two. We then flip an edge shared by two faces, replacing it by the other diagonal of their quadrilateral. On~$\M$, a flip changes the patch only inside a small disk, so it maintains the invariant, but it changes which collapses are allowed. We run a breadth-first search over the states reachable by flips, up to a maximum depth, until a collapse is allowed; this may fail, in particular when the homology check of the previous step has already let the invariant fail.

\mpar{Certification}
Once we have collapsed to no more faces, we still certify that all loops in our loop structure are volume-contractible. We pick a loop that does not separate the current surface and use DiskScissors~\cite{hinderink_diskscissors_2026} to find a disk in the current volume bounded by it. If it finds one, the loop is volume-contractible. We cut the volume along the disk, which turns the surface into a closed surface of genus one less, and repeat. If this succeeds for $g$ loops, the remaining surface is a sphere. Every other loop lies on this sphere, so every other loop must be volume-contractible. Furthermore, every patch must be planar too. Hence, the output is a skeleton loop structure, and by \cref{lemma:cyclerank} its skeleton has cycle rank~$g$. 

If DiskScissors fails to find a disk, or takes too long, a loop may not be volume-contractible. In our experiments, certification took longer than $4$ hours on only $8$ of the $336$ models.

\section{Optimizing labeling via chain replacement}\label{app:chainopt}
\label{sec:optimization}

A \emph{chain} in $\OK$ is a maximal sequence $\ell_1, \ldots, \ell_k$ of $k$ loops corresponding to a path $\pi(u, v)$ in $S$, where each internal node of $\pi(u, v)$ has degree $2$. We allow $u = v$, so that $\pi(u, v)$ forms a closed cycle in $S$. A \emph{replacement} of $\pi(u, v)$ keeps a subset of these loops and relabels them. Every loop that is not kept by the replacement is eliminated using the merge operation. If either $u$ or $v$ is a leaf (but not both), then all loops can be eliminated. Otherwise, at least one loop must be kept, and if $u = v$, at least four loops must be kept. The quality of a replacement is again computed using the total alignment score.

A replacement must keep the labeling valid: by the case analysis in the proof of \cref{lemma:cycleclosing}, this depends only on the free ports of $u$ and $v$ and on which of the six signed labels the kept loops use. To compute the optimal replacement, we use a dynamic program similar to the one for the spanning tree, which can now also eliminate a loop instead of only relabeling it, and which keeps track of the signed labels used so far.

\mpar{Large neighborhood search}
We execute a first-improvement local search where we evaluate the optimal replacement of each chain in $\OK$. If a replacement of a chain results in a better total alignment score, we directly apply it. This replacement may change the occupied ports and the level graphs. Hence, we reconsider all chains in $\OK$ after each replacement and continue until no chain can be improved via replacement. 

\begin{figure}[H]
    \centering
    \includegraphics[]{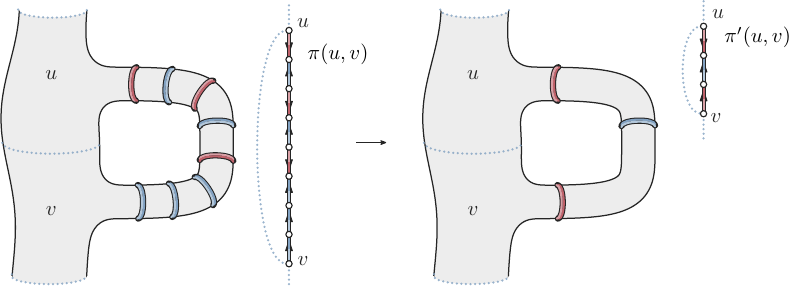}
    \caption{Chain replacement applied to $\pi(u,v)$ to obtain $\pi'(u,v)$.}
    \label{fig:path-replacement}
\end{figure}

\end{document}